\documentclass[11pt,a4paper]{article}
\usepackage{jheppub}
\usepackage[T1]{fontenc}
\usepackage{lmodern}
\usepackage{mathtools,bm,booktabs,array,microtype}
\usepackage{comment}
\usepackage{tikz}
\usepackage{dsfont}
\hypersetup{
 pdfkeywords={boundary conformal field theory, supersymmetry, localization, holography}
}

\numberwithin{equation}{section}
\newcommand{\cD}{C_D}
\newcommand{\cDDD}{C_{DDD}}

\newcommand{\lads}{L_{\textnormal{AdS}}}

\newcommand{\cB}{\mathcal{B}}
\newcommand{\cT}{\mathcal{T}}

\newcommand{\cO}{\mathcal{O}}

\allowdisplaybreaks[2]
\renewcommand{\afterTocRuleSpace}{\clearpage}
\title{Displacement correlators from boundary free energy in ${\cal N}=4$ supersymmetric Yang-Mills theory}

\preprint{CERN-TH-2026-334}

\author{Chris Waddell}
\affiliation{Theoretical Physics Department, CERN, CH-1211 Geneva 23, Switzerland}
\emailAdd{christopher.neil.h.waddell@cern.ch}

\abstract{
We derive exact relations between displacement operator correlators and the boundary free energy in four-dimensional $\mathcal{N}=4$ supersymmetric Yang-Mills theory with gauge group $U(N)$ and the half-BPS boundary conditions classified by Gaiotto and Witten.
In particular, we show that the displacement two-point coefficient is determined by the second derivative of the boundary free energy $F_{\partial}$ with respect to $s = \log g_{\text{YM}}^{2}$, via the relation $\cD = \frac{60}{\pi^{4}}(c - \partial_{s}^{2} F_{\partial})$. By computing the displacement three-point coefficient, we also establish the universal relation $b_{1} = b_{2} - 8c/3$ between the boundary Weyl anomaly coefficients, where $c$ is the bulk central charge. We establish both results at finite $N$ and arbitrary Yang-Mills coupling, working at vanishing theta angle. 
Our derivations combine the Ward identity for broken normal translations, protected superconformal crossing, the algebraic structure of protected boundary operators, and supersymmetric localization on the hemisphere.
Our two-point coefficient relation also allows us to use reflection positivity to derive a new constraint on the coupling dependence of the boundary free energy, $\partial_{s}^{2} F_{\partial} + |\partial_{s} F_{\partial}| \leq c$. 
We obtain exact expressions for the displacement correlator coefficients for ``D5-like'' and ``NS5-like'' boundary conditions, and test our results in Abelian theories with charged boundary hypermultiplets against existing one-loop results and an independent large-flavour calculation.
For mixed boundary conditions corresponding to one stack of D5-branes and one stack of NS5-branes, we find agreement between the prediction for the displacement two-point coefficient from the holographic boundary free energy and a direct supergravity calculation of the response to a boundary shape deformation.
}

\begin{document}
\maketitle
\flushbottom
\section{Introduction}
\label{sec:intro}

A source of richness in the physics of boundary conformal field theories is the local data supported by the boundary, which are not fixed by the ambient CFT. Among the operators present at a conformal boundary, the displacement operator $D$ has a distinguished geometric meaning: it generates deformations of the boundary and measures the failure of momentum conservation in the normal direction, via the Ward identity
\begin{equation} \label{eq:intro_Ward}
    \partial_{\mu} T^{\mu y} = \delta(y) D \: ,
\end{equation}
with $y$ the normal direction. Its two-point function determines the leading non-local response of the Euclidean QFT generating functional to a change of boundary shape. Relatedly, in four dimensions, its two and three-point coefficients determine the boundary Weyl anomaly coefficients $b_{2}$ and $b_{1}$, respectively \cite{Herzog:2017xha, Herzog:2017kkj}.\footnote{A natural question is to what extent these coefficients are constrained by general principles. In \cite{Herzog:2021spv}, a sum rule was derived relating the two boundary anomaly coefficients to additional boundary operator data, and the possibility of obtaining stronger relations in the presence of extended supersymmetry was discussed. Our results will provide a concrete realization of such a relation in the context of half-BPS boundary conditions for $\mathcal{N}=4$ SYM.}

Computing displacement correlators away from weak coupling is a basic problem in boundary and defect conformal field theory. For supersymmetric defects of higher codimension, supersymmetry and localization have proved particularly powerful in this context. A notable example is the half-BPS Wilson line in $\mathcal{N} = 4$ super Yang-Mills theory, for which the displacement two-point coefficient is related to a coupling derivative of the circular Wilson loop expectation value \cite{Correa:2012at}. More generally, localization has been used to obtain exact defect operator data by exploiting the structure of protected sectors \cite{Giombi:2018qox}. Here, we will investigate how similar ideas can be used to determine displacement correlators in the presence of a supersymmetric boundary.

We focus on four-dimensional $\mathcal{N}=4$ super Yang-Mills theory with gauge group $U(N)$ and half-BPS boundary conditions. As described by Gaiotto and Witten, such boundary conditions may generally be specified in terms of Nahm pole data, a boundary gauge subgroup, and a three-dimensional $\mathcal{N}=4$ theory coupled to the bulk fields \cite{Gaiotto:2008sa, Gaiotto:2008ak}.
They also admit a brane realization in terms of supersymmetric configurations of D3-branes ending on stacks of D5-branes and NS5-branes \cite{Hanany:1996ie}. These boundary conditions preserve the superconformal algebra $\mathfrak{osp}(4|4)$, which is also the superconformal algebra of three-dimensional $\mathcal{N} = 4$ theories.\footnote{Throughout, we restrict to the embedding of this algebra into the bulk superconformal algebra used in the general construction of section 2.5 of \cite{Gaiotto:2008sa}, corresponding to the supersymmetry preserved by the standard D3/D5/NS5 brane configurations.} This makes available a number of powerful tools for studying protected operator data, including protected superconformal crossing relations and the description of protected operators in terms of associative algebras \cite{Liendo:2016ymz, Dedushenko:2020vgd}. Moreover, supersymmetric localization on the hemisphere allows for explicit calculations of the boundary free energy and protected bulk one-point functions \cite{Dedushenko:2020vgd, Bason:2023bin, Raamsdonk:2020tin, He:2025due}.\footnote{A closely related application of supersymmetric localization to the determination of the ambient Lagrangian one-point function in this class of theories was recently given in \cite{He:2026qnv}.}

In this paper, we combine these tools with the Ward identity for broken normal translations to determine displacement correlators. Our first main result is an exact relation between the displacement two-point coefficient and the coupling dependence of the boundary free energy $F_{\partial}$. For the $U(N)$ theory, define
\begin{equation}
    F_{\partial} = - \log |Z_{HS^{4}}| + \frac{1}{2} \log Z_{S^{4}} \: , \qquad s = \log g_{\text{YM}}^{2} \: .
\end{equation}
Here, $Z_{HS^{4}}$ is the hemisphere partition function for the chosen boundary condition, and $Z_{S^{4}}$ is the sphere partition function of the parent theory. 
With the normalization $\langle D(\mathbf x) D(0) \rangle = \cD / |\mathbf x|^{8}$, we obtain
\begin{equation} \label{eq:main}
    \boxed{ \cD = \frac{60}{\pi^4} \left( c - F_{\partial} '' \right) \: , \qquad b_{2} = 8 \left( c - F_{\partial} '' \right)} \: ,
\end{equation}
where primes denote derivatives with respect to $s$, $c = N^{2}/4$ is the bulk central charge, and the expression for $b_{2}$ follows from its relation to $\cD$ \cite{Herzog:2017kkj}. 
These relations hold at finite $N$ and arbitrary positive $g_{\text{YM}}^{2}$. Throughout this paper, we work at vanishing theta angle, and coupling derivatives are taken with the boundary data held fixed.

To derive this result, we first relate the displacement operator to the boundary operator expansion of the bulk stress tensor multiplet. In general, the displacement operator is a linear combination of the scalar top components of boundary half-BPS multiplets of types $(B, +)_{2}$ and $(B, -)_{2}$ \cite{Liendo:2016ymz}. Let $\mu_{\pm A}$ denote the coefficients with which the unit-normalized superconformal primaries of these boundary multiplets appear in the boundary operator expansion of the unit-normalized bulk stress tensor multiplet primary, with $A$ labelling the different copies of each type of multiplet. Defining $\rho_{\pm} = \sum_{A} |\mu_{\pm A}|^{2}$, we show that supersymmetry together with the normal translation Ward identity fixes
\begin{equation} \label{eq:introward}
    \cD = \frac{15c}{\pi^{4}}(\rho_{+} + \rho_{-}) \: .
\end{equation}
Protected crossing then relates $\rho_{\pm}$ to protected bulk one-point functions, which we compute using hemisphere localization to obtain
\begin{equation} \label{eq:introrho}
    \rho_{\pm} = 2 - \frac{2}{c} \left( F_{\partial} '' \pm F_{\partial} ' \right) \: .
\end{equation}
Combining \eqref{eq:introward} and \eqref{eq:introrho} gives our result \eqref{eq:main}.

The separate non-negativity conditions $\rho_{+} \geq 0$ and $\rho_{-} \geq 0$ implied by reflection positivity lead to a stronger constraint than that obtained from the non-negativity of $\cD$ alone. In particular, we obtain
\begin{equation}\label{eq:introbound}
    F_{\partial} '' + | F_{\partial}' | \leq c \: , \qquad \cD \geq \frac{60}{\pi^{4}} | F_{\partial}' | \: .
\end{equation}
The gap in these inequalities is proportional to the smaller of $\rho_{+}$ and $\rho_{-}$. Saturation therefore occurs precisely when the bulk-boundary couplings to all multiplets of one of the two types $(B,\pm)_{2}$ vanish.
Concretely, we find that the Nahm pole or ``D5-like'' families of boundary conditions saturate the bound, as do their ``NS5-like'' S-duals. 
On the other hand, Abelian theories with charged boundary hypermultiplets obey a strict inequality at every finite positive coupling.

Holography provides an independent check of our two-point function identity \eqref{eq:main}. For boundary conditions realized by configurations involving one stack of D5-branes and one stack of NS5-branes, we compute $\cD$ from the coupling dependence of the holographic boundary free energy obtained in \cite{Raamsdonk:2020tin}. We then calculate the same coefficient directly from the response of the dual geometry to a boundary shape deformation, finding exact agreement between the two calculations within classical supergravity.

We also determine the displacement three-point function, which fixes the boundary Weyl anomaly coefficient $b_{1}$. Superconformal symmetry relates the three-point functions of the scalar top components of the $(B,\pm)_{2}$ multiplets, which we identified earlier as the operators contributing to $D$, to those of their superconformal primaries, which admit a description in terms of the protected boundary algebras of \cite{Dedushenko:2020vgd}. The linear combinations of boundary primaries relevant to the displacement correlator are identified by mapping the bulk stress tensor multiplet primary into these algebras and subtracting its identity contribution in each sector. The corresponding three-point coefficients are then given by traces in the protected boundary algebras, which we evaluate in terms of coupling derivatives of the hemisphere partition function using supersymmetric localization and S-duality.
We thus obtain the exact relation
\begin{equation}
    \boxed{ b_{1} = b_{2} - \frac{8c}{3} } \: .
    \label{eq:introcubic}
\end{equation}
In particular, within our class of half-BPS boundary conditions, the difference between the two boundary Weyl anomaly coefficients is fixed entirely by the bulk central charge, independently of the boundary condition and Yang-Mills coupling.
This establishes, for our class of half-BPS boundary conditions, the coupling independence of $b_{1} - b_{2}$ suggested by the one-loop calculation in the maximally supersymmetric graphene model of \cite{Herzog:2018lqz}. We derive this result in section \ref{sec:cubic}, and test our predictions for both anomaly coefficients against existing perturbative results and an independent large-flavour calculation.

The paper is organized as follows. After introducing our conventions in section \ref{sec:conventions}, we relate the displacement operator to the top components of $(B,\pm)_{2}$ multiplets in section \ref{sec:ward}. In section \ref{sec:localization}, we combine protected crossing and supersymmetric localization to derive the identity \eqref{eq:main}, and in section \ref{sec:positivity} we explore its consequences for the coupling dependence of the boundary free energy. Section \ref{sec:cubic} extends our analysis to the displacement three-point function, yielding the relation \eqref{eq:introcubic} between the boundary Weyl anomaly coefficients. In section \ref{sec:examples}, we apply our results to D5-like and NS5-like boundary conditions and to Abelian theories coupled to boundary matter. Section \ref{sec:holography} provides an independent holographic check of the displacement two-point identity. We conclude with a discussion in section \ref{sec:discussion}.

\subsection{Conventions}
\label{sec:conventions}

In the following, we use Cartesian coordinates $X = (y,\bm x)$ for four-dimensional Euclidean flat space, with $y$ normal to the boundary and $\bm x$ tangential. We work on the half-space $y \geq 0$. 
The normal translation Ward identity fixes the orientation of $D$, via
\begin{equation}
    \partial_{\mu} T^{\mu y} = \delta(y) D \: .
\label{eq:wardconventions}
\end{equation}
Here, $T_{\mu \nu}$ represents the full distributional stress tensor, including boundary-localized pieces in addition to the bulk stress tensor contribution $T_{\mu \nu}^{\text{bulk}}$. 
Our conventions for the stress tensor and displacement two-point function coefficients are
\begin{equation}
    \langle T_{\mu\nu}(X) T_{\rho\sigma}(0) \rangle_{\rm parent} = \frac{C_{T}}{|X|^8} \mathcal{I}_{\mu\nu , \rho\sigma}(X) \: , \qquad \langle D(\bm x) D(0) \rangle = \frac{\cD}{|\bm x|^8} \: ,
\end{equation}
where $\mathcal{I}_{\mu\nu , \rho\sigma}$ is the standard tensor structure
\begin{equation}
    \mathcal{I}_{\mu\nu , \rho\sigma}(X) = \frac{1}{2} \left( I_{\mu\rho} I_{\nu\sigma} + I_{\mu\sigma} I_{\nu\rho} \right) -\frac{1}{4} \delta_{\mu\nu} \delta_{\rho\sigma} \: , \qquad I_{\mu\nu}(X) = \delta_{\mu\nu} - \frac{2 X_{\mu} X_{\nu}}{|X|^2} \: .
\end{equation}
Here, the subscript ``parent'' refers to the bulk theory without a boundary. In these conventions,
\begin{equation}\label{eq:cTb2}
    C_{T} = \frac{40c}{\pi^{4}} \: , \qquad b_{2} = \frac{2\pi^{4}}{15} \cD \: .
\end{equation}
For the cubic displacement coefficient we use
\begin{equation}
    \langle D(\bm x_{1}) D(\bm x_{2}) D(\bm x_{3}) \rangle = \frac{\cDDD}{ | \bm x_{12} |^{4}| \bm x_{23}|^{4} | \bm x_{31} |^{4}} \: , \qquad b_{1} =  \frac{2\pi^{6}}{35} \cDDD \: ,
\label{eq:anomalies}
\end{equation}
in agreement with \cite{Herzog:2017kkj}.
Here, $\bm x_{ij} = \bm x_{i} - \bm x_{j}$.

For notational simplicity, we abbreviate $F_{\partial}$ to $F$, and use various reparametrizations of the Yang-Mills coupling
\begin{equation}
    h = g_{\text{YM}}^{2} \: , \qquad g = \frac{h}{4\pi} \: , \qquad \beta = \frac{4\pi^{2}}{h} = \frac{\pi}{g} \: .
\label{eq:couplings}
\end{equation}
Note that $\partial_{s} = - \beta \partial_{\beta}$.

\section{The displacement operator and the BOE}
\label{sec:ward}

As a first step toward relating the displacement two-point coefficient $\cD$ to the boundary free energy, we establish its connection to protected boundary operator expansion (BOE) coefficients. Using supersymmetry and the normal translation Ward identity \eqref{eq:intro_Ward}, we will derive a relation of the schematic form
\begin{equation}
    D \propto \sum_{i} \mu_{i} \hat{d}_{i} \: ,
\end{equation}
where $\mu_{i}$ are BOE coefficients of the bulk stress tensor multiplet primary, and $\hat{d}_{i}$ are dimension-four scalar top components of short boundary supermultiplets. Taking the two-point function of this relation then determines $\cD$ in terms of the protected BOE coefficients, which we will compute using crossing and supersymmetric localization in the following section.

\subsection{BOE for the stress tensor multiplet primary} \label{sec:BOE_stress_primary}

We will start by clarifying the structure of the BOE for the scalar primary in the bulk stress tensor multiplet, which will be a pre-requisite for our analysis of the displacement operator. 

Recall that the elementary field content of $\mathcal{N}=4$ super Yang-Mills includes the six scalars $\Phi^{I}$, with $I \in \{1, \ldots, 6\}$ a fundamental index for the $SO(6)$ R-symmetry. 
From these, one can construct the symmetric traceless tensor (transforming in the $\mathbf{20'}$ of R-symmetry)
\begin{equation}
    \cO_{2}^{IJ} \equiv \mathcal{N}_{2}
    \left[
        \text{tr} \left(\Phi^{I} \Phi^{J} \right)
        -\frac{\delta^{IJ}}{6} \sum_{K} \text{tr} \left(\Phi^{K} \Phi^{K} \right)
    \right] \: ,
    \label{eq:cO2IJ_def}
\end{equation}
which is the scalar superconformal primary of the bulk stress tensor multiplet. 
It is convenient to contract this tensor against a (complex) null polarization vector, defining the operators
\begin{equation}
    \cO_{2}(Y) \equiv Y_{I} Y_{J} \cO_{2}^{IJ} \: , \qquad \delta^{IJ} Y_{I} Y_{J} = 0 \: .
\end{equation}
Restoring the spacetime coordinates $X=(y, \bm x)$, we denote these operators by $\cO_{2}(X, Y)$. The positive normalization factor $\mathcal{N}_{2}$ is fixed by requiring the two-point function
\begin{equation} \label{eq:cO2_norm}
    \langle \cO_{2}(X, Y_{1}) \cO_{2}(0, Y_{2}) \rangle_{\textnormal{parent}}
    = \frac{(Y_{1} \cdot Y_{2})^{2}}{|X|^{4}}
\end{equation}
in the parent theory without boundary.

The introduction of a half-BPS boundary breaks the R-symmetry algebra \cite{Gaiotto:2008sa}
\begin{equation}
    \mathfrak{so}(6) \longrightarrow \mathfrak{so}(3)_{+} \oplus \mathfrak{so}(3)_{-} \cong \mathfrak{su}(2)_{+} \oplus \mathfrak{su}(2)_{-} \: ,
\end{equation}
and correspondingly, the symmetric traceless tensor $\cO_{2}^{IJ}$ decomposes as
\begin{equation}
    \mathbf{20'} \longrightarrow (\mathbf{5}, \mathbf{1}) \oplus (\mathbf{1}, \mathbf{5}) \oplus (\mathbf{3}, \mathbf{3}) \oplus (\mathbf{1}, \mathbf{1}) \: .
\end{equation}
Explicitly, the $(\mathbf{5}, \mathbf{1})$ and $(\mathbf{1}, \mathbf{5})$ representations can be isolated by
\begin{equation} \label{eq:pol_cO2}
    \cO_{2, +}(X, u) \equiv \cO_{2}(X, (u, \vec{0})) \: , \quad \cO_{2, -}(X, u) = \cO_{2}(X, (\vec{0}, u)) \: , 
\end{equation}
where $u \in \mathbb{C}^{3}$ satisfies $u \cdot u = 0$.

We are interested in the boundary operator expansion of these operators, which generically takes the form
\begin{equation}
    \cO_{2, \sigma} \left( (y, \bm x), u \right) = \sum_{a} b_{\sigma a} y^{\hat{\Delta}_{a} - 2} \mathcal{D}_{\hat{\Delta}_{a}}(y, \nabla_{\bm x}) \hat{\cO}_{\sigma a}(\bm x, u) \: , \qquad \sigma = \pm \: ,
\end{equation}
with $\hat{\cO}_{\sigma a}$ boundary scalar conformal primaries in the appropriate R-symmetry representation for the corresponding $\sigma$. Here, $\mathcal{D}_{\hat{\Delta}} = 1 + O(y^{2} \nabla_{\bm x}^{2})$ accounts for the contributions from boundary conformal descendants. 
It is straightforward to show that the BOE receives contributions only from $\hat{\Delta}\geq 2$, and that the contributions from $\hat{\Delta} = 2$ belong to protected half-BPS multiplets; we explain this in appendix \ref{app:protected_scalar_BOE} for completeness. We may in particular write 
\begin{equation} \label{eq:BOE}
    \cO_{2, \sigma} \left( (y, \bm x), u \right) = \sum_{A} \mu_{\sigma A} \mathcal{D}_{2}(y, \nabla_{\bm x}) \hat{\cB}_{\sigma A}(\bm x, u) 
    + \sum_{\hat{\Delta}_{a} > 2} b_{\sigma a} y^{\hat{\Delta}_{a} - 2} \mathcal{D}_{\hat{\Delta}_{a}}(y, \nabla_{\bm x}) \hat{\cO}_{\sigma a}(\bm x, u) \: .
\end{equation}
Here, $\hat{\cB}_{\sigma A}$ denote superconformal primaries in half-BPS multiplets of type $(B, \sigma)_{2}$, in the notation of \cite{Liendo:2016ymz}, with $A$ labelling independent copies of this multiplet. The conformal primaries contained in these multiplets are listed in table \ref{tab:multiplet}, following equation (2.5) of \cite{Beem:2016cbd}. More generally, $(B, +)_{k}$ and $(B, -)_{k}$ denote half-BPS multiplets whose scalar superconformal primaries have R-symmetry spins $(k, 0)$ and $(0, k)$, respectively, and scaling dimension $\hat{\Delta} = k$ as fixed by the shortening condition.

\begin{table}[tb]
\centering
\begin{tabular}{cccc}
\toprule
$Q$-level & Dimension & Lorentz spin & R-symmetry spins\\
\midrule
$0$ & $2$ & $0$ & $(2,0)$ \\
$1$ & $5/2$ & $1/2$ & $(3/2,1/2)$ \\
$2$ & $3$ & $1$ & $(1,0)$ \\
$2$ & $3$ & $0$ & $(1,1)$ \\
$3$ & $7/2$ & $1/2$ & $(1/2,1/2)$ \\
$4$ & $4$ & $0$ & $(0,0)$ \\
\bottomrule
\end{tabular}
\caption{Conformal primaries in the $(B, +)_{2}$ multiplet. The content of the $(B, -)_{2}$ multiplet is obtained by exchanging the two R-symmetry spins.}
\label{tab:multiplet}
\end{table}

We choose an orthonormal basis of boundary superconformal primaries whose unpolarized tensor components are Hermitian. In this basis, the BOE coefficients $\mu_{\sigma A}$ are real, and the boundary and mixed bulk-boundary two-point functions take the form
\begin{equation}
    \begin{split}
        \langle \hat{\cB}_{\sigma A}(\bm x,u) \hat{\cB}_{\tau B}(0,v)\rangle
        & = \delta_{\sigma \tau} \delta_{AB}\frac{(u\cdot v)^2}{|\bm x|^4} \: , \\
        \langle\cO_{2,\sigma}(y, \bm x ; u) \hat{\cB}_{\tau A}(0,v)\rangle
        & = \delta_{\sigma \tau} \mu_{\sigma A}\frac{(u\cdot v)^2}{(\bm x^2+y^2)^2} \: .
    \end{split}
\label{eq:mu}
\end{equation}
It is convenient to define
\begin{equation}
 \rho_\sigma=\sum_A|\mu_{\sigma A}|^2 \: .
 \label{eq:rhonorm}
\end{equation}
Notably, this is precisely the two-point function coefficient for $\cO_{2, \sigma}$ at separated points in the boundary limit $y \rightarrow 0$; in this limit, contributions with $\hat{\Delta} > 2$ and descendants of the $\hat{\Delta} = 2$ operators drop out of the BOE in \eqref{eq:BOE}, 
\begin{equation} \label{eq:cO_bdylimit}
    \lim_{y \rightarrow 0} \cO_{2, \sigma}((y, \bm x), u) = \sum_{A} \mu_{\sigma A} \hat{\cB}_{\sigma A}(\bm x, u) \: ,
\end{equation}
and our normalization then implies
\begin{equation}
    \lim_{y \rightarrow 0} \langle \cO_{2, \sigma}((y, \bm x_{1}), u_{1}) \cO_{2, \sigma}((y, \bm x_{2}), u_{2}) \rangle = \rho_{\sigma} \frac{(u_{1} \cdot u_{2})^{2}}{|\bm x_{1} - \bm x_{2}|^{4}} \: .
\end{equation}

The displacement operator is a dimension-four scalar conformal primary and R-symmetry singlet, whose variation under every preserved Poincar{\'e} supercharge is a tangential total derivative \cite{Liendo:2016ymz}. These requirements restrict its supermultiplet content to the half-BPS representations $(B,+)_{2}$ and $(B,-)_{2}$; we review this argument in appendix \ref{app:disp}. For each superconformal primary $\hat{\cB}_{\sigma A}$, let $\hat d_{\sigma A}$ denote its unit-normalized scalar R-singlet descendant at $Q$-level four. These descendants are conformal primaries of dimension four, and their two-point functions may be chosen as
\begin{equation} \label{eq:d_ortho}
    \langle \hat{d}_{\sigma A}(\bm x) \hat{d}_{\tau B}(0) \rangle = \frac{\delta_{\sigma\tau} \delta_{AB}}{|\bm x|^{8}} \: .
\end{equation}
Consequently, the physical displacement takes the form
\begin{equation}
    D(\bm x) = \sum_{\sigma = \pm} \sum_A \gamma_{\sigma A} \hat{d}_{\sigma A}(\bm x) \: .
\end{equation}
Here, we allow arbitrary multiplicities, extending $A$ if necessary to include copies with vanishing bulk-boundary coefficients $\mu_{\sigma A}$. 
The representation-theoretic constraints determine the allowed operators; in the next subsection, we use the stress tensor Ward identity to determine the coefficients $\gamma_{\sigma A}$ in terms of $\mu_{\sigma A}$.

\subsection{Applying the stress tensor Ward identity}
\label{sec:stward}

The preceding subsection has identified two ingredients of the desired relation between $\cD$ and the BOE coefficients $\mu_{\sigma A}$. First, the scalar primary of the bulk stress tensor multiplet couples to the boundary primaries $\hat{\cB}_{\sigma A}$ with coefficients $\mu_{\sigma A}$. Second, the displacement operator is a linear combination of the dimension-four scalar top components $\hat{d}_{\sigma A}$ of the corresponding short multiplets. We now use the fact that the bulk stress tensor $T_{\mu\nu}$ and $\cO_{2}$ belong to the same supermultiplet to determine the coefficients of this linear combination.

Our key input is the uniqueness of the superconformal structure of the mixed two-point function between a bulk half-BPS multiplet and a boundary half-BPS multiplet, whenever such a correlator is allowed by the selection rules. For the two types of boundary multiplet $(B, +)_{k}$ and $(B, -)_{k}$, the corresponding supercorrelators are given explicitly in equations (2.32) and (2.33) of \cite{Liendo:2016ymz}, respectively. 
In the notation of that reference, the relevant half-BPS superfields are $\mathcal{W}_{p}$, a bulk superfield whose superconformal primary has dimension $p$ and $SU(4)_{R}$ Dynkin labels $[0, p, 0]$, and $\hat{\varphi}_{\sigma k}$, a boundary superfield whose scalar superconformal primary has dimension $k$ and R-symmetry spins $(k, 0)$ or $(0, k)$ for $\sigma = \pm$. We are interested in the case with bottom components $\cO_{2}$, $\hat{\cB}_{\sigma A}$, and therefore $p = k = 2$. 
We normalize these superfields so that their scalar bottom components agree with the operators normalized in \eqref{eq:mu}. Restoring the copy index $A$, the uniqueness of the superconformal structure then gives
\begin{equation}
    \langle \mathcal{W}_{2}(Z_{1}) \hat{\varphi}_{\sigma 2 A}(Z_{2}) \rangle
    = \mu_{\sigma A} \mathcal{I}_{\sigma}(Z_{1}, Z_{2}) \: .
    \label{eq:ward-supercorrelator}
\end{equation}
Here, $Z_{1}, Z_{2}$ collectively denote the superspace coordinates and R-symmetry polarizations. The structure $\mathcal{I}_{\sigma}$ is fixed by superconformal covariance and shortening. With the bulk polarization chosen as in \eqref{eq:pol_cO2}, its bottom component is normalized to $(u \cdot v)^{2}/(X^{2})^{2}$, so that the coefficient of the supercorrelator is precisely the BOE coefficient $\mu_{\sigma A}$ defined in \eqref{eq:mu}.

In the following, the bulk stress tensor insertions are at $y>0$, where the full stress tensor agrees with $T_{\mu\nu}^{\text{bulk}}$. We therefore suppress the superscript ``bulk'' until taking the boundary limit. 
Let us now consider the possible spacetime dependence of the top component correlator $\langle T_{\mu\nu}(X) \hat{d}_{\sigma A}(0) \rangle$.
Letting $X=(y, \bm x)$, $X^{2} = |\bm x|^{2} + y^{2}$, and denoting the unit normal to the plane by $n_\mu=\delta_{\mu y}$, we define
\begin{equation}
    V_{\mu}(X) = n_{\mu} - \frac{2 y X_{\mu}}{X^{2}} \: ,
\label{eq:ward-V}
\end{equation}
satisfying $V_{\mu} V^{\mu} = 1$.
Since $\hat{d}_{\sigma A}$ is a boundary scalar, boundary conformal symmetry requires our two-point correlator to have the symmetric, traceless rank-two tensor structure $V_{\mu} V_{\nu} - \delta_{\mu \nu} / 4$ \cite{Billo:2016cpy}.
Moreover, both operators have scaling dimension four, which fixes the power of $X^{2}$ in the correlator. We may therefore write 
\begin{equation}
    \langle T_{\mu\nu}(X) \hat{d}_{\sigma A}(0) \rangle = \frac{C_{\sigma A}}{(X^{2})^{4}}
    \left( V_{\mu} V_{\nu} - \frac{1}{4} \delta_{\mu\nu} \right) \: ,
\label{eq:ward-mixed-general}
\end{equation}
with coefficients $C_{\sigma A}$ undetermined a priori. 
The expression is manifestly traceless and is conserved for $y>0$.

The uniqueness of the superconformal structure, which fixes relative coefficients between top component and bottom component correlators, now relates the undetermined coefficient in \eqref{eq:ward-mixed-general} to the bottom component BOE coefficient. 
To make this explicit, let $\mathcal{D}_{\mu \nu}^{T}$ and $\mathcal{D}_{\sigma}^{d}$ denote the component operations that extract $T_{\mu\nu} / \sqrt{C_{T}}$ and the unit normalized $\hat d_{\sigma A}$ from the two superfields in \eqref{eq:ward-supercorrelator}.\footnote{The factor of $\sqrt{C_{T}}$ accounts for the normalization of the physical stress tensor, while $\hat{d}_{\sigma A}$ has unit-normalized two-point function.}
These operations are fixed by the representations and the normalizations of their bottom components. 
Applying the operations to the unique mixed supercorrelator gives
\begin{equation}
    \begin{split}
        \langle T_{\mu\nu} (X) \hat{d}_{\sigma A}(0) \rangle
        & = \sqrt{C_{T}} \mu_{\sigma A}
        \mathcal{D}^{T}_{\mu\nu} \mathcal{D}^{d}_{\sigma} 
        \mathcal I_{\sigma} \\
        &=\sqrt{C_T}\,\kappa_\sigma\mu_{\sigma A}
        \left( \frac{V_\mu V_\nu-\delta_{\mu\nu}/4}{(X^2)^4} \right) \: ,
    \end{split}
\end{equation}
where $\kappa_{\sigma}$ is the coefficient obtained by acting on the fixed normalized structure $\mathcal{I}_{\sigma}$.
Comparing with \eqref{eq:ward-mixed-general}, we have
\begin{equation}
    C_{\sigma A} = \sqrt{C_{T}} \kappa_{\sigma} \mu_{\sigma A} \: .
    \label{eq:ward-mixed-susy}
\end{equation}
We emphasize that $\kappa_{\sigma}$ is a universal numerical constant determined by the superconformal structure and the normalizations of the component operators. In particular, it is independent of the dynamical data of the BCFT, including the Yang-Mills coupling and the choice of half-BPS boundary condition.

The two-point normalization of $\hat{d}_{\sigma A}$ leaves an overall sign ambiguity in the definition of the top components in each sector. We choose these signs so that $\kappa_\sigma$ is non-negative. In the following subsection, we will determine $\kappa_+$ and $\kappa_-$ independently using two half-BPS boundary conditions of the free $U(1)$ theory.

We can now identify the physical displacement operator, recalling the identity
\begin{equation}
    D(\bm x) = \lim_{y \rightarrow 0^{+}} T_{yy}^{\text{bulk}}(y, \bm x) \: .
\label{eq:disp-stress-bdy}
\end{equation}
This is understood as an operator equation, i.e. holding in renormalized correlation functions at separated points, as discussed in appendix \ref{app:disp}.
From \eqref{eq:ward-V}, $V_{y} \rightarrow 1$ and $V_{i} \rightarrow 0$ as $y \rightarrow 0^{+}$ at fixed $\bm x \neq 0$. Consequently, \eqref{eq:ward-mixed-general} and \eqref{eq:ward-mixed-susy} give
\begin{equation}
    \langle D(\bm x) \hat{d}_{\sigma A}(0) \rangle = \frac{3}{4} \sqrt{C_{T}} \kappa_{\sigma} \mu_{\sigma A} \frac{1}{|\bm x|^{8}} \: .
    \label{eq:ward-D-top-corr}
\end{equation}
Here, we recall that the top components $\hat{d}_{\sigma A}$ were chosen to have orthonormal two-point functions. Comparing \eqref{eq:ward-D-top-corr} with the expansion of $D$ in these operators therefore fixes its coefficients,
\begin{equation}
    D(\bm x) = \frac{3}{4} \sqrt{C_{T}} \sum_{\sigma = \pm} \sum_{A} \kappa_{\sigma} \mu_{\sigma A} \hat{d}_{\sigma A}(\bm x) \: .
    \label{eq:ward-D-map-pre}
\end{equation}

\subsection{Fixing \texorpdfstring{$\kappa_{\sigma}$}{} in the free \texorpdfstring{$U(1)$}{} theory} \label{sec:fixkappa}

It remains to determine the universal constants $\kappa_{\sigma}$. Rather than extracting them by explicitly acting with the supercharges on the superspace correlators, we can fix them in convenient free theories. First, consider free $U(1)$ $\mathcal{N} = 4$ SYM with the half-BPS Neumann boundary condition, for which the scalar triplet $\varphi$ in the $(\bm 3, \bm 1)$ of R-symmetry obeys Neumann boundary conditions and the triplet $\chi$ in the $(\bm 1, \bm 3)$ obeys Dirichlet boundary conditions. For canonically normalized bulk scalars, the full-space propagator coefficient is $k_0=1/(4\pi^2)$, and the method of images gives (see e.g. \cite{Herzog:2018lqz})
\begin{equation}
    \begin{split}
        \langle \varphi^{I}(X) \varphi^{J}_{\partial}(0) \rangle
        & = \delta^{IJ} \frac{2k_{0}}{X^{2}} \: , \\
        \langle \varphi^{I}_{\partial}(\bm x) \varphi^{J}_{\partial}(0) \rangle
        & = \delta^{IJ} \frac{2k_{0}}{|\bm x|^{2}} \: ,
    \end{split}
\label{eq:ward-free-prop}
\end{equation}
where $\varphi_{\partial}(\bm x) \equiv \lim_{y \rightarrow 0^{+}} \varphi(y, \bm x)$.
(The factor of two comes from adding the direct and reflected full-space propagators.)
As per the definition \eqref{eq:cO2IJ_def}, the relevant unit-normalized scalar primaries are
\begin{equation}
    \cO_{2,+}(X,u) = \frac{: (u \cdot \varphi(X))^{2} :}{\sqrt{2} k_{0}} \: , \qquad
    \hat{\cB}_{+}(\bm x, u) 
    = \frac{: (u \cdot \varphi_{\partial}(\bm x))^{2} :}{2 \sqrt{2} k_{0}} \: .
    \label{eq:ward-free-primaries}
\end{equation}
Using the mixed propagator in \eqref{eq:ward-free-prop}, Wick's theorem gives
\begin{equation}
    \langle \cO_{2,+}(X,u) \hat{\cB}_{+}(0,v) \rangle = \frac{2(2k_{0})^{2}}{(\sqrt{2} k_{0})(2 \sqrt{2} k_{0})} \frac{(u \cdot v)^{2}}{(X^{2})^{2}} = 2 \frac{(u \cdot v)^{2}}{(X^{2})^{2}} \: .
\label{eq:ward-free-mu}
\end{equation}
Thus, $\mu_{+} = 2$, or equivalently, $\rho_{+} = 4$, in the conventions of section \ref{sec:BOE_stress_primary}.
For the Dirichlet triplet $\chi$, the boundary value vanishes and the leading BOE contribution is $\chi(y, \bm x) \sim y \partial_{y} \chi(0, \bm x)$.
Its quadratic therefore starts with $y^2$ times a dimension-four boundary operator and has no dimension two boundary contribution, meaning $\rho_{-} = 0$ in this reference theory.

Meanwhile, the stress tensor contractions give \cite{Herzog:2018lqz}
\begin{equation}
    \cD^{\text{free}} = \frac{6 (1/2) + 4(3/2) + 6}{\pi^{4}}
    = \frac{15}{\pi^{4}} \: , \qquad
    C_{T}^{\text{free}} = \frac{10}{\pi^{4}} \: .
    \label{eq:ward-free-norms}
\end{equation}
The three terms in $\cD^{\text{free}}$ arise from the six real scalars, four Majorana fermions and the Maxwell field, respectively. 
The value of $C_{T}^{\text{free}}$ follows from the standard parent theory free field result. 
Taking the two-point function of the displacement in \eqref{eq:ward-D-map-pre}, and using that only the $+$ sector contributes in this reference theory, yields
\begin{equation}
    \cD^{\text{free}} = \frac{9}{16} C_{T}^{\text{free}} \kappa_{+}^{2} \mu_{+}^{2} \: ,
    \label{eq:ward-kappa}
\end{equation}
and thus $\kappa_{+}^{2} = \frac{2}{3}$.

To determine $\kappa_{-}$, we instead consider the half-BPS Dirichlet boundary condition of the free $U(1)$ theory. The roles of the two scalar triplets are now exchanged, so the same Wick contractions give $\mu_{-} = 2$ and $\rho_{+} = 0$. Meanwhile, the displacement two-point coefficient $\cD^{\text{free}}$ is the same for the half-BPS Neumann and Dirichlet boundary conditions, as follows from the free-field results of \cite{Herzog:2018lqz}. Applying \eqref{eq:ward-D-map-pre} to this reference theory therefore gives
\begin{equation}
    \cD^{\text{free}}
    = \frac{9}{16} C_{T}^{\text{free}} \kappa_{-}^{2} \mu_{-}^{2}
    \: ,
\end{equation}
and hence $\kappa_{-}^{2} = 2/3$. With the sign convention established in the preceding subsection, we thus have
\begin{equation}
    \kappa_{+} = \kappa_{-} = \sqrt{\frac{2}{3}} \: .
\end{equation}

Substituting these universal constants and $C_{T} = 40 c / \pi^{4}$ into \eqref{eq:ward-D-map-pre}, we obtain
\begin{equation}
    D(\bm x) = \frac{\sqrt{15c}}{\pi^{2}}
    \sum_{\sigma = \pm} \sum_{A} \mu_{\sigma A} \hat{d}_{\sigma A}(\bm x) \: ,
    \label{eq:ward-D-map}
\end{equation}
and hence, by orthonormality,
\begin{equation}
    \cD = \frac{15c}{\pi^{4}}( \rho_{+} + \rho_{-} ) \: , \qquad
    b_{2} = 2c(\rho_{+} + \rho_{-}) \: .
  \label{eq:ward-CD}
\end{equation}
This is the desired relation between the displacement two-point coefficient and the protected bulk-boundary couplings.

While only one of the two short multiplet sectors contributes to the displacement operator in each of the free reference theories considered above, both sectors can contribute for more general boundary conditions. This possibility is realized, for example, by Neumann $U(1)$ SYM coupled to $n \geq 1$ charged boundary hypermultiplets. The $(B, +)_{2}$ contribution is already present in the free Neumann theory, while coupling to the boundary matter also allows the $(B, -)_{2}$ sector to contribute. We will demonstrate explicitly in section \ref{sec:positivity} that both $\rho_{+}$ and $\rho_{-}$ are strictly positive at every finite positive coupling in this theory.
\section{Protected boundary data from crossing and localization} \label{sec:localization}

In the previous section, we reduced the calculation of the displacement two-point coefficient to determining the protected coefficients $\rho_{\pm}$. A protected crossing relation expresses these coefficients in terms of bulk one-point functions and OPE coefficients. We first establish our conventions for the quantities entering this relation, before computing the required one-point functions using hemisphere localization.

Let us first define the bulk one-point coefficients entering this relation. The boundary preserves $SO(3)_{+} \times SO(3)_{-}$ rather than the full bulk $SO(6)$ R-symmetry, so a bulk half-BPS scalar can acquire a non-zero one-point function.\footnote{Such a one-point function is forbidden by $SO(6)$-invariance, since this would require $\langle \cO_{2}^{IJ} \rangle = A \delta^{IJ}$ and tracelessness would demand $A=0$.} 
Choose the invariant matrix
\begin{equation}
    M = \text{diag}(+1, +1, +1, -1, -1, -1) \: .
    \label{eq:crossing-M}
\end{equation}
Prior to the introduction of a boundary, scalar half-BPS superconformal primaries of dimension $p$ transform in the $[0,p,0]$ representation of the bulk $SO(6)$ R-symmetry, corresponding to symmetric traceless rank-$p$ tensors. As we have done for $\mathcal O_2$ in section \ref{sec:BOE_stress_primary}, we may encode their R-symmetry indices using a null polarization vector $Y^{I}$, writing
\begin{equation}
    \cO_{p,A}(X,Y)
    =Y_{I_1}\cdots Y_{I_p}
      \cO_{p,A}^{I_1\cdots I_p}(X),
\end{equation}
where the additional label $A$ distinguishes independent primaries, including multi-trace operators.
For a unit-normalized bulk half-BPS primary of dimension $2n$, we may thus define its one-point coefficient $a_{2n, A}$ by
\begin{equation}
    \langle \cO_{2n, A}(X,Y) \rangle = a_{2n, A} \frac{(Y \cdot M \cdot Y)^{n}}{(2y)^{2n}} \: .
    \label{eq:crossing-one-point}
\end{equation}
The power of $y$ follows from conformal invariance, while the polarization dependence is fixed by the preserved R-symmetry.
For the stress multiplet primary we write the coefficient simply as $a_{2}$. 
We have chosen a convention for the signs in \eqref{eq:crossing-M} so that $a_{2}$ is positive in the free Neumann reference theory considered in section \ref{sec:fixkappa}.

The other bulk data entering the crossing relation come from the OPE of two copies of $\cO_{2}$. The relevant exchanges are the identity, $\cO_{2}$ itself, and dimension-four half-BPS primaries in the $[0, 4, 0]$ representation of the bulk R-symmetry. There can be several independent operators with these latter quantum numbers, including both single-trace and multi-trace primaries.
For an orthonormal basis $\{\cO_{4,A}\}$ of the independent primaries in this representation, let $C_{22A}$ denote the bulk OPE coefficient of $\cO_2\times \cO_2$ with $\cO_{4,A}$, i.e.
\begin{equation}
    \langle \cO_2(X_{1}, Y_{1}) \cO_2(X_{2}, Y_{2}) \cO_{4, A}(X_{3}, Y_{3}) \rangle = C_{22A} \frac{(Y_{1} \cdot Y_{3})^{2} (Y_{2} \cdot Y_{3})^{2}}{|X_{13}|^{4} | X_{23}|^{4}} \: ,
\end{equation}
and let $a_{4, A}$ denote its one-point coefficient in the convention of \eqref{eq:crossing-one-point}.

The crossing relation we need equates the bulk OPE and BOE expansions of the half-space two-point function $\langle \cO_{2}(X_{1} , Y_{1}) \cO_{2}(X_{2}, Y_{2})\rangle$.
Restricting this equality to either of the two protected cohomological sectors described in
\cite{Liendo:2016ymz} removes the long and 1/4-BPS exchanges, leaving a finite relation among half-BPS data (and identity contributions). 
In our conventions, the resulting relation
(see equation (4.20) of \cite{Liendo:2016ymz}) reads
\begin{equation}
    \rho_{\pm} = 1 \pm C_{222} a_{2} + \Lambda_{4} -a_{2}^{2} \: , \qquad 
    C_{222} = \sqrt{2 / c} \: , \qquad \Lambda_{4} = \sum_{A} C_{22A} a_{4,A} \: .
    \label{eq:crossing-rho}
\end{equation}
Here, $C_{222}$ is the bulk OPE coefficient of three $\cO_{2}$. 
Its value follows from free field Wick contractions and is protected against changes in the Yang-Mills coupling.\footnote{Writing $q= \dim \mathfrak{u}(N) = N^{2} = 4c$, the two-point and connected three-point Wick contractions of the total quadratic invariant have factors $2q$ and $8q$ respectively. Unit-normalization therefore gives $C_{222} = 8q / (2q)^{3/2} = \sqrt{2/c}$.}

Each term in \eqref{eq:crossing-rho} has a simple origin. 
On the bulk OPE side of the crossing equation, the identity contributes $1$, the stress multiplet contributes $\pm C_{222} a_{2}$, and the dimension-four primaries contribute $\Lambda_4$. 
On the BOE side, the identity contributes the product $a_{2}^{2}$ of the two bulk one-point coefficients, while the $(B, \pm)_{2}$ boundary primaries contribute their summed squared couplings $\rho_{\pm} = \sum_{A} | \mu_{\pm A}|^{2}$. 
Although $U(N)$ admits additional dimension-two half-BPS primaries, those orthogonal to the stress tensor multiplet primary $\cO_{2}$ have vanishing OPE coefficients with two copies of $\cO_{2}$. This follows from free-field Wick contractions, which reproduce only $\cO_{2}$ in the dimension-two half-BPS sector of the $\cO_{2} \times \cO_{2}$ OPE, together with the non-renormalization of bulk half-BPS three-point functions.

Thus the problem of finding the displacement coefficient has been reduced to determining the protected bulk one-point data $a_{2}$ and $\Lambda_{4}$. We now explain how the hemisphere partition function, with suitable operator insertions, provides these quantities.

\subsection{Hemisphere localization}
\label{sec:hemisphere-localization}

Supersymmetric localization provides a way to compute the bulk one-point data entering the crossing relation. 
In particular, it is known that derivatives of the hemisphere partition function with respect to couplings for supersymmetric action terms associated to bulk chiral multiplets can compute insertions of the corresponding chiral primaries and their products
\cite{Bason:2023bin}. 
We use this fact to relate the boundary free energy and its derivatives to the one-point functions of interest. 
We will present here the minimal background required to extract the required one-point data; see references \cite{Gava:2016oep, Bason:2023bin} for additional details.

Localization expresses the hemisphere path integral in terms of a finite-dimensional matrix model. The starting point for this reduction is a four-dimensional $\mathcal{N} = 2$ description of the bulk $\mathcal{N} = 4$ theory, in which the field content is organized into a vector multiplet and an adjoint hypermultiplet. The $\mathcal{N} = 2$ subalgebra is chosen compatibly with the boundary conditions and the localizing supercharge. 
We denote by $\phi$ the complex adjoint scalar in the four-dimensional $\mathcal{N} = 2$ vector multiplet. To relate this scalar to our earlier notation, recall that the six real bulk scalars $\Phi^{I}$ decompose into two triplets $\varphi$ and $\chi$ under the R-symmetry $SO(3)_{+} \times SO(3)_{-}$ preserved by the boundary. The decomposition into four-dimensional $\mathcal{N} = 2$ multiplets is distinct from that into multiplets of the preserved three-dimensional $\mathcal{N} = 4$ supersymmetry. In particular, the complex scalar $\phi$ combines one component from each of the two triplets,
\begin{equation}
    \phi \propto e_{+} \cdot \varphi - i e_{-} \cdot \chi \: ,
    \label{eq:localization-complex-scalar}
\end{equation}
where $e_{\pm}$ are real unit vectors in the respective triplets.

For the standard hemisphere localization saddles, the locus is parametrized by a spacetime-independent Lie algebra element $a \in \mathfrak{g}$ \cite{Gava:2016oep, Bason:2023bin}, on which
\begin{equation}
    \phi(X) \Big|_{\text{loc}}
    = - \frac{i}{2} a \: , \qquad X \in HS^{4} \: ,
    \label{eq:hemisphere-scalar-locus}
\end{equation}
in the conventions of \cite{Bason:2023bin}. Using gauge transformations, we may take $a$ to lie in the Cartan subalgebra, so that for gauge group $U(N)$ it can be represented by a diagonal matrix $a=\text{diag}(a_{1},\ldots,a_{N})$. We define
\begin{equation}
    C_{2}(a) = \text{tr}(a^{2}) \: , \qquad
    \beta = \frac{4 \pi^{2}}{g_{\text{YM}}^{2}} \: ,
    \label{eq:hemisphere-quadratic-invariant}
\end{equation}
following the Yang-Mills coupling conventions of section \ref{sec:conventions}.

The complexified Yang-Mills coupling is
\begin{equation}
    \tau = \frac{\theta}{2\pi} + \frac{4 \pi i}{g_{\text{YM}}^2} \: .
\end{equation}
Throughout our calculation, we restrict to the imaginary axis of the coupling plane, where $\theta = 0$ and $\beta = - i \pi \tau$. The classical action evaluated on the localization locus then contributes $e^{-\beta C_{2}(a)}$. In general, additional coupling dependence could arise from one-loop determinants, instanton contributions, or boundary degrees of freedom. We now explain why these factors introduce no further explicit $\beta$ dependence in our case.

The perturbative one-loop determinants arise from quadratic fluctuations around the localization locus. In the standard hemisphere localization formulae, the relevant localizing deformation is $Q$-exact, and the resulting determinants are determined by the localization variable $a$, the background geometry, and the supersymmetric boundary conditions. 
In particular, when expressed in terms of the variable $a$, the vector multiplet and hypermultiplet determinants have no explicit dependence on $\beta$ \cite{Gava:2016oep, Bason:2023bin, Dedushenko:2020vgd}.
In the massless bulk $\mathcal{N} = 4$ theory, there is the further simplification that the instanton contribution to the partition function is equal to one \cite{Okuda:2010ke}.

The boundary contribution requires some additional care. Coupling a fixed three-dimensional theory $\mathcal{B}$ to the bulk introduces its localized $S^{3}$ partition function, in which $a$ appears as a background mass parameter. The boundary partition function and the corresponding supersymmetric gluing measure have no explicit dependence on $\beta$ when the boundary theory and its parameters are held fixed \cite{Dedushenko:2018tgx, Dedushenko:2020vgd}.
Nevertheless, their dependence on $a$ produces non-trivial Yang-Mills coupling dependence after integration over the bulk localization variables.

A potential subtlety arises when the superconformal R-symmetry itself depends on the bulk coupling. 
For boundaries preserving only three-dimensional $\mathcal{N} = 2$ supersymmetry, the $U(1)_{R}$ charge $R$ can be shifted by Abelian flavor charges $F$ to $\tilde{R} = R + t F$, without changing the ordinary supersymmetry algebra.
However, only a particular choice of $t$ gives the R-symmetry of the full superconformal algebra. 
This value of $t$ is determined by extremizing the boundary free energy, and may depend on the bulk coupling. 
As emphasized in \cite{Bason:2023bin}, higher coupling derivatives at fixed $t$ must then be distinguished from total derivatives after substituting their coupling-dependent values. Our half-BPS boundary conditions instead preserve $\mathfrak{osp}(4|4)$, whose $SU(2)_{+} \times SU(2)_{-}$ R-symmetry admits no analogous continuous mixing with flavor symmetries.
For Nahm pole boundary conditions, one of the R-symmetry factors is realized as a diagonal combination of the original R-symmetry and the gauge symmetry associated with the Nahm pole embedding \cite{Dedushenko:2020vgd}. This embedding is part of the fixed boundary data and does not introduce any coupling-dependent mixing.
No coupling-dependent R-symmetry extremization is therefore required.

Combining these properties, the localized hemisphere amplitude takes the form
\begin{equation}
    Z_{H}^{B}(\beta) =
    L_{B} \left[ e^{- \beta C_{2}} \right] \: ,
    \label{eq:hemisphere-functional}
\end{equation}
where $L_{B}$ is a linear functional depending on boundary condition $B$ which incorporates the one-loop and boundary factors, together with the required integrations or evaluations of $a$. 
In the localization prescription described above, and with the boundary data held fixed, this functional is independent of $\beta$. Consequently, coupling derivatives act only on the classical Gaussian, including when multiple derivatives are taken.
This is the property of the localized amplitude that we will use below.

The form of $L_{B}$ can be illustrated by some standard families of half-BPS boundary conditions. For ordinary Dirichlet boundary conditions, $a$ is a fixed boundary parameter rather than an integration variable, and is set to zero in the conformal theory. For Nahm pole boundary conditions, the hemisphere amplitudes instead involve evaluations of the Gaussian at complex values of $a$ determined by the Nahm pole embedding, multiplied by coupling-independent prefactors (see section 5.3.3 of \cite{Dedushenko:2020vgd}). 
For Neumann boundary conditions, the localization variables are instead integrated over. More general boundary conditions can be obtained by coupling a fixed three-dimensional $\mathcal{N} = 4$ theory to the bulk gauge fields, with the resulting integrations described by supersymmetric gluing \cite{Dedushenko:2018tgx}. For example, coupling a boundary theory $B$ to the full bulk $U(N)$ gauge group gives \cite{Dedushenko:2020vgd, Raamsdonk:2020tin}
\begin{equation}
    Z_{H}^{B}(\beta)
    = \frac{1}{N!} \int_{\mathbb{R}^{N}} \prod_{i=1}^{N} da_{i} \:
    e^{- \beta \sum_{i} a_{i}^{2}}
    \prod_{i<j}
    (a_{i} - a_{j}) \times
    2 \sinh \left( \pi(a_{i} - a_{j}) \right)
    \times Z_{S^{3}}^{B}(a) \: .
    \label{eq:hemisphere-neumann-integral}
\end{equation}
Here $Z_{S^{3}}^{B}(a)$ is the localized boundary partition function, with background masses determined by $a$. If the boundary theory has its own dynamical gauge fields, their localization variables are integrated over within $Z_{S^{3}}^{B}(a)$. Mixed D5/NS5 boundary conditions described by boundary quivers are treated similarly; some explicit matrix integrals are given in \cite{He:2024djr}.

\subsection{Protected insertions and bulk one-point coefficients}
\label{eq:dim4prod}

We now identify the localized insertions that compute the bulk one-point coefficients $a_{2}, \Lambda_{4}$ appearing in the protected crossing equation \eqref{eq:crossing-rho}. 
The essential steps are to identify the corresponding flat-space operators, evaluate their chiral representatives on the hemisphere localization locus, and remove the operator mixing induced by curvature.
We carry out these steps together, following the methods of \cite{Gerchkovitz:2016gxx} and their application to hemisphere one-point functions in \cite{Bason:2023bin}.

We begin with the flat-space operators. From \eqref{eq:cO2IJ_def}, the stress tensor multiplet primary contracted with a null R-symmetry polarization $Y$ is
\begin{equation}
    \cO_{2}(X,Y) = \mathcal{N}_{2} \text{tr} \left[(Y \cdot \Phi(X))^{2} \right] \: ,
    \qquad Y \cdot Y = 0 \: .
\end{equation}
Choosing the chiral polarization associated with the $\mathcal{N} = 2$ description used for localization, including the normalization and phase implicit in \eqref{eq:localization-complex-scalar}, we identify $\phi = Y \cdot \Phi$. Thus,
\begin{equation}
    \cO_{2}(X,Y) = \mathcal{N}_{2} \text{tr}\left(\phi^{2}(X)\right) \: .
    \label{eq:quadratic-chiral-component}
\end{equation}

The dimension-four combination entering the crossing equation is obtained from the local product of two such chiral operators. 
Since they have the same null polarization, their product carries the R-symmetry quantum numbers of the highest-weight component of $[0, 4, 0]$. 
The identity and dimension-two contributions to the OPE vanish because their tensor structures contain factors of $Y \cdot Y$. Moreover, all other contributions outside the dimension-four half-BPS sector vanish in the coincident limit. Consequently, the renormalized local product is itself half-BPS,
\begin{equation}
    \cO_{4}^{(22)}(X,Y)
    \equiv \lim_{\epsilon \rightarrow 0}
    \cO_{2}(X + \epsilon v, Y)\cO_{2}(X,Y)
    = \sum_{A} C_{22A} \cO_{4, A}(X,Y) \: .
    \label{eq:protected-quartic-product}
\end{equation}
In our chosen chiral polarization, $\cO_{4}^{(22)}$ is proportional to the renormalized composite $\text{tr}(\phi^{2})^{2}$. Thus, we only need the one-point function of this particular protected combination, rather than the one-point functions of the individual $\cO_{4,A}$. By \eqref{eq:crossing-rho} and \eqref{eq:protected-quartic-product}, 
\begin{equation}
    \langle \cO_{4}^{(22)}(X,Y) \rangle = \Lambda_{4} \frac{(Y \cdot M \cdot Y)^{2}}{(2y)^{4}} \: , \qquad
    \Lambda_{4} = \sum_{A} C_{22A} a_{4,A} \: .
    \label{eq:quartic-product-onepoint}
\end{equation}

We next place these chiral operators at the pole of the round hemisphere. On the localization locus \eqref{eq:hemisphere-scalar-locus}, $\phi = -ia/2$, so we might expect their localization representatives to be
\begin{equation}
    \text{tr} (\phi^{2}) \: \longrightarrow \: - \frac{1}{4} C_{2}(a) \: , \qquad
    \text{tr}(\phi^{2})^{2} \: \longrightarrow \: \frac{1}{16} C_{2}(a)^{2} \: .
    \label{eq:chiral-locus-polynomials}
\end{equation}
However, while these substitutions are valid for computing insertions of $\text{tr}(\phi^{2}), \text{tr}(\phi^{2})^{2}$ on the pole of the hemisphere, there is a non-trivial relationship between these and flat-space primary insertions, and the former need not coincide with the conformal images of the latter. On a curved background, a composite operator can pick up additional curvature-dependent terms involving lower-dimensional operators \cite{Gerchkovitz:2016gxx}.
These terms can be fixed by imposing that correlators of these operators have the appropriate transformation under the conformal mapping from the flat background to the curved background.
In the following, we will be able to fix them by demanding that the full-sphere primary one-point functions vanish, and that the full-sphere two-point function of primary operators with $\Delta_{1} \neq \Delta_{2}$ vanishes. 

The parent $S^{4}$ partition function is Gaussian, with classical factor $e^{- 2 \beta C_{2}(a)}$,
\begin{equation}
    Z_{S}(\beta) \propto \frac{1}{N!} \int_{\mathbb{R}^{N}} \prod_{i=1}^{N} da_{i} \: \prod_{i<j}(a_{i} - a_{j})^{2} 
    e^{-2 \beta \sum_{i} a_{i}^{2}} \propto \beta^{-2c} \: , \qquad c = \frac{N^{2}}{4} \: .
\end{equation}
The last relation follows by rescaling $a_{i} \rightarrow a_{i} / \sqrt{\beta}$. The derivatives of the partition function give the moments $C_{2}$, 
\begin{equation}
    \langle C_{2}^{k} \rangle_{S} =
    \frac{(-1)^{k}}{2^{k} Z_{S}} \partial_{\beta}^{k} Z_{S} =
    \frac{(2c)_{k}}{(2\beta)^{k}} \: ,
    \label{eq:spheremoments}
\end{equation}
where $(x)_{k} \equiv x(x+1) \ldots (x+k-1)$ denotes the rising factorial, with $(x)_{0} = 1$.

To recover the localization representatives of the flat-space primaries, we must subtract the components of $C_{2}$ and $C_{2}^{2}$ along all lower-dimensional operators. 
Explicitly expanding in a basis of generators $a = a^{A} T_{A}$, where $\text{tr}(T_{A} T_{B}) = \delta_{AB}$, we have
\begin{equation}
    C_{2}(a) = \sum_{A=1}^{d}(a^{A})^{2} \: ,
    \qquad d\mu_{S}(a) \propto
    d^{d} a \: e^{-2 \beta C_{2}(a)} \: , \qquad d = N^{2} \: .
\end{equation}
Both the Gaussian measure and the polynomials $C_{2}$ and $C_{2}^{2}$ are invariant under $O(d)$ rotations of the real components $a^{A}$. Their inner products with any lower-degree polynomial therefore depend only on the rotational average of that polynomial. Since the only rotationally-invariant polynomials of degree less than four are linear combinations of $1$ and $C_{2}$, it suffices to impose orthogonality to these two polynomials when constructing the quartic representative, and to the identity when constructing the quadratic representative.

It therefore suffices to take $P_{2} = C_{2} - \alpha$ and $P_{4} = C_{2}^{2} - \gamma C_{2} + \delta$, with coefficients $\alpha, \gamma, \delta$ determined by
\begin{equation}
    \langle P_{2} \rangle_{S} = 0 \: , \qquad
    \langle P_{4} \rangle_{S} = 0 \: , \qquad
    \langle P_{4} P_{2} \rangle_{S} = 0 \: .
    \label{eq:sphere-orthogonality}
\end{equation}
Using \eqref{eq:spheremoments}, we obtain
\begin{equation}
    \begin{split}
        P_{2} & = C_{2} - \frac{c}{\beta} \: , \\
        P_{4} & = C_{2}^{2} - \frac{2c+1}{\beta} C_{2} + \frac{c(2c+1)}{2\beta^{2}} \: .
    \end{split}
\label{eq:normalorder}
\end{equation}
The sphere moments then fix the norms of these representatives; since
\begin{equation}
    \langle P_{2}^{2} \rangle_{S} = \frac{c}{2\beta^{2}} \: , \qquad
    \langle P_{4}^{2} \rangle_{S}
    =\frac{c(2c+1)}{4\beta^{4}} \: ,
    \label{eq:sphere-polynomial-norms}
\end{equation}
we define the unit-normalized polynomials
\begin{equation}
    A_{2} = \beta \sqrt{\frac{2}{c}} P_{2} \: ,
    \qquad
    A_{4} = \frac{2\beta^{2}}{\sqrt{c(2c+1)}} P_{4} \: ,
    \label{eq:A24}
\end{equation}
for which $\langle A_{2}^{2} \rangle_{S} = \langle A_{4}^{2} \rangle_{S} = 1$.

To clarify the normalization of these representatives, consider a scalar half-BPS primary $\cO_{\Delta}$ of even dimension $\Delta$, with unit-normalized flat-space two-point function. Choose the polarization
\begin{equation} \label{eq:y0}
    Y_{0} = \frac{1}{\sqrt{2}}(e_{+} - i e_{-}) \: ,
    \qquad Y_{0} \cdot \bar{Y}_{0} = 1 \: ,
    \qquad Y_{0} \cdot M \cdot Y_{0} = 1 \: ,
\end{equation}
which selects the chiral component up to the overall normalization of $\phi$. On the unit sphere, the two-point function of the corresponding primary insertions at antipodal poles is
\begin{equation}
    \langle \cO_{\Delta}(\text{N}, Y_{0})
    \cO_{\Delta}(\text{S},\bar{Y}_{0}) \rangle_{S^{4}}
    =\frac{1}{2^{2\Delta}} \: ,
\end{equation}
where curvature-induced operator mixing is understood to have been removed. Thus, unit normalization with respect to the sphere matrix integral corresponds to the rescaled pole insertion $2^{\Delta} \cO_{\Delta}(\text{N}, Y_{0})$.

Under stereographic projection from a point on the equator, the unit hemisphere is mapped to the flat half-space, with its pole mapped to $(y, \bm x)=(1, \bm 0)$ and with unit Weyl factor at that point. In the one-point function convention \eqref{eq:crossing-one-point}, we therefore have
\begin{equation}
    \langle \cO_{\Delta}(\text{N}, Y_{0}) \rangle_{HS^{4}}
    = \frac{a_{\Delta}}{2^{\Delta}} \: .
\end{equation}
Consequently, the same rescaling that gives unit normalization in the sphere matrix integral also makes the hemisphere expectation value equal to the flat-space one-point coefficient. This is the normalization convention we adopt below; see also section 3.4 of \cite{Bason:2023bin}.

In this normalization convention, the matrix-model representative of the quadratic primary is $A_{2}$.
Its overall sign is fixed by our convention that $a_{2}$ is positive in the free Neumann reference theory of section \ref{sec:fixkappa}.
The leading term in $A_{2}$ is $\beta \sqrt{2/c} C_{2}$, so the product of two such normalized operators has leading polynomial $(2 \beta^{2} / c) C_{2}^{2}$.
Replacing $C_{2}^{2}$ by its orthogonalized
counterpart $P_{4}$ therefore gives the representative of $\cO_{4}^{(22)}$, 
\begin{equation}
    \mathcal O_{4}^{(22)}
    \quad \longleftrightarrow \quad
    \frac{2\beta^{2}}{c} P_{4} =
    \sqrt{2+\frac{1}{c}} A_{4} \: .
    \label{eq:quartic-product-insertion}
\end{equation}
The resulting product is not unit-normalized: its full-sphere squared norm is $2+1/c$, in agreement with the protected extremal OPE
coefficient in \cite{Liendo:2016ymz}.

Having identified the appropriate hemisphere insertions, we may at last find the corresponding one-point functions.
For any polynomial $P(a)$, define
\begin{equation}
    \langle P \rangle_{H} =
    \frac{ L_{B} \left[ P e^{-\beta C_{2}} \right] }{ Z_{H}^{B}(\beta) } \: .
    \label{eq:hemisphere-polynomial-insertion}
\end{equation}
Since $L_{B}$ is independent of $\beta$, the localized moments are generated by coupling derivatives,
\begin{equation}
    \frac{(-1)^k}{Z_{H}^{B}} \partial_{\beta}^{k} Z_{H}^{B} =
    \langle C_{2}^{k} \rangle_{H} \: .
    \label{eq:hemisphere-derivative-insertions}
\end{equation}
In particular, writing
\begin{equation}
    m_{1} = \langle C_{2} \rangle_{H} \: , \qquad
    m_{2} = \langle C_{2}^{2} \rangle_{H}
    \label{eq:hemisphere-moments}
\end{equation}
for convenience, we have
\begin{equation}
    m_{1} = - \partial_{\beta} \log Z_{H}^{B} \: , \qquad
    m_{2} = \frac{\partial_{\beta}^{2} Z_{H}^{B}}{Z_{H}^{B}} \: .
    \label{eq:hemisphere-moment-identities}
\end{equation}
Taking the hemisphere expectation values of $A_{2}$ and \eqref{eq:quartic-product-insertion} then gives
\begin{equation}
    \boxed{
    \begin{aligned}
        a_{2}
        & = \langle A_{2} \rangle_{H}
          = \beta \sqrt{\frac{2}{c}} \left( m_{1} - \frac{c}{\beta} \right)
          \: , \\
        \Lambda_{4}
        & = \frac{2\beta^{2}}{c} \langle P_{4} \rangle_{H} \\
        & = \frac{2\beta^{2}}{c}
        \left( m_{2} - \frac{2c+1}{\beta} m_{1}
        + \frac{c(2c+1)}{2\beta^{2}} \right) \: .
    \end{aligned}
    }
    \label{eq:protectedmoments}
\end{equation}
Together with \eqref{eq:hemisphere-moment-identities}, these are the required expressions for
the protected bulk one-point data.

\subsection{The displacement two-point coefficient}
\label{sec:displacement-identity}

To complete the derivation of the relationship \eqref{eq:main} between $\cD$ and boundary $F$ advertised in the introduction, we must relate the quantities $m_{1}, m_{2}$ to the latter. 
Doing so requires us to distinguish the complex hemisphere amplitude from its modulus, which is the quantity that enters the boundary free energy. On a connected interval of the coupling, write
\begin{equation}
    Z_{H}^{B}(\beta) = e^{i \varphi_{B}(\beta)} R_{B}(\beta) \: , \qquad
    R_{B}(\beta)=|Z_{H}^{B}(\beta)| > 0 \: .
    \label{eq:hemisphere-phase}
\end{equation}
In our localization prescription, we will argue that the fact that the physical quadratic one-point coefficient is real implies that this phase is constant.

Indeed, the bulk primary $\cO_{2}^{IJ}$ has Hermitian tensor components, and the preserved $SO(3)_{+} \times SO(3)_{-}$ symmetry requires its one-point function to be proportional to the real tensor $M^{IJ}$. For the polarization $Y_{0}$ introduced in the preceding subsection, the corresponding one-point function is
\begin{equation}
    \langle \cO_{2}(X, Y_{0}) \rangle = \frac{a_{2}}{4y^{2}} \: .
\end{equation}
Thus, $a_{2}$ is real. 
It follows from \eqref{eq:hemisphere-moment-identities}
and \eqref{eq:protectedmoments} that
\begin{equation}
    0 = \text{Im}(a_{2}) = - \beta \sqrt{\frac{2}{c}} \partial_{\beta} \varphi_{B} \: .
\end{equation}
Consequently,
\begin{equation}
    \partial_{\beta} \varphi_{B} = 0 \: .
    \label{eq:hemisphere-phase-independence}
\end{equation}
In this prescription, derivatives of $\log Z_{H}^{B}$ therefore agree with derivatives of $\log| Z_{H}^{B} |$.

We can finally express the protected one-point data in terms of derivatives of the normalized boundary free energy,
\begin{equation}
    F = - \log | Z_{H}^{B} | + \frac{1}{2} \log Z_{S} \: .
\end{equation}
Recall that $s= \log g_{\text{YM}}^{2}$, so that $\partial_{s} = - \beta \partial_{\beta}$.
Introducing the connected second moment $\kappa_{2} = m_{2} - m_{1}^{2}$, the moment identities of section \ref{eq:dim4prod}, together with the phase independence \eqref{eq:hemisphere-phase-independence}, give
\begin{equation}
    \partial_{\beta}^{2} \log|Z_{H}^{B}| =
    \frac{\partial_{\beta}^{2}Z_{H}^{B}}{Z_{H}^{B}} -
    \left( \frac{\partial_{\beta} Z_{H}^{B}}{Z_{H}^{B}}\right)^{2} = m_{2} - m_{1}^{2} = \kappa_{2} \: .
    \label{eq:hemisphere-connected-moment}
\end{equation}
The subtraction of $m_{1}^{2}$ removes the disconnected contribution. 
Since $Z_{S} \propto \beta^{-2c}$, differentiating $F$ yields
\begin{equation}
    \begin{split}
        F' & = c - \beta m_{1} \: , \\
        F'' & = \beta m_{1} - \beta^{2} \kappa_{2} \: , \\
        \beta^{2} m_{2} & = (c-F')^{2} + c - F' -F'' \: .
    \end{split}
    \label{eq:Fmoments}
\end{equation}
Here and throughout the paper, primes denote derivatives with respect to $s$.

Substituting these expressions into \eqref{eq:protectedmoments} gives
\begin{equation}
    \boxed{ a_{2} = - \sqrt{\frac{2}{c}} F' \: ,
    \qquad 
    \Lambda_{4} = 1 + \frac{2}{c} \left( (F')^{2} - F'' \right) } \: .
    \label{eq:onepointderivatives}
\end{equation}
Inserting these results into the protected crossing relation \eqref{eq:crossing-rho}, we obtain
\begin{equation}
    \begin{split}
        \rho_{\pm} & = 1 \pm \sqrt{\frac{2}{c}} a_{2} + \Lambda_{4} - a_{2}^{2} \\
        & = 2 - \frac{2}{c} \left( F'' \pm F' \right) \: .
    \end{split}
    \label{eq:rhos}
\end{equation}
The terms quadratic in $F'$ cancel between $\Lambda_{4}$ and the disconnected contribution $-a_{2}^{2}$. Moreover, the terms linear in $F'$ cancel when the two sectors are summed,
\begin{equation}
    \rho_{+} + \rho_{-} = 4 - \frac{4F''}{c} \: .
    \label{eq:rho-sum}
\end{equation}
Using the stress tensor Ward identity result of section \ref{sec:ward}, $ \cD = 15c(\rho_{+} + \rho_{-})/\pi^{4}$,
we arrive at
\begin{equation}
    \boxed{\cD = \frac{60}{\pi^{4}} \left( c-F'' \right) \: ,
    \qquad
    b_{2} = 8c - 8F'' } \: .
    \label{eq:mainagain}
\end{equation}
These relations hold at finite $N$ in our class of boundary conditions. Although the representation-theoretic arguments relating the displacement coefficient to protected operator data do not explicitly require vanishing theta angle, the subsequent identification of these data with real coupling derivatives of the boundary free energy makes use of this restriction. At general complex coupling $\tau$, the relation between holomorphic derivatives of the hemisphere amplitude and the real protected one-point coefficients must be reconsidered.

For explicit calculations it will sometimes be convenient to retain the hemisphere moments in these expressions.
The preceding identities can equivalently be written as
\begin{equation}
    \rho_{+} = \frac{2\beta^{2}}{c} \kappa_{2} \: , \qquad
    \rho_{-} = \rho_{+} + \frac{4F'}{c} \: , \qquad
    \cD = \frac{60}{\pi^{4}} \left( c - \beta m_{1} + \beta^{2} \kappa_{2} \right) \: .
    \label{eq:varianceform}
\end{equation}

Finally, let us clarify the role of supersymmetric counter-terms in these arguments. 
As discussed in \cite{Bason:2023bin}, the sphere and hemisphere partition functions transform under the introduction of supersymmetric counterterms as
\begin{equation}
    Z_{S} \rightarrow  e^{f(\tau) + \bar{f} (\bar{\tau})} Z_{S} \: , \qquad
    Z_{H}^{B} \rightarrow e^{f(\tau)} Z_{H}^{B} \: ,
    \label{eq:scheme}
\end{equation}
with $f(\tau)$ an arbitrary holomorphic function. 
The contributions of $f$ and $\bar{f}$ cancel in the definition of $F$, so that $F$ and its coupling derivatives are invariant under these counterterm transformations. In particular, the final relations \eqref{eq:mainagain}, expressed entirely in terms of $F$, are unaffected by this ambiguity.

By contrast, the intermediate identification of coupling derivatives of $Z_{H}^{B}$ with matrix-model moments relies on the localization prescription specified in section \ref{sec:hemisphere-localization}. A coupling-dependent counterterm factor introduces additional terms involving derivatives of $f$, and can also modify the phase of the hemisphere amplitude. The phase independence \eqref{eq:hemisphere-phase-independence} is therefore a property of our chosen prescription, rather than a scheme-independent statement.

\section{Positivity bounds and saturation} \label{sec:positivity}

The expressions for the protected bulk-boundary couplings derived in section \ref{sec:localization} imply a constraint on the coupling dependence of the boundary free energy. Recall that $\rho_{\pm} = \sum_{A} |\mu_{\pm A}|^{2}$ are sums of squared bulk-boundary coefficients for unit-normalized boundary primaries. Reflection positivity therefore requires $\rho_{+} \geq 0$ and $\rho_{-} \geq 0$ independently.
The two expressions found in \eqref{eq:rhos} can be written as
\begin{equation}
    \rho_{\pm} = \frac{2}{c} \left( c - F'' \mp F' \right) \: , \qquad 
    F' = \frac{dF}{ds} \: , \qquad 
    s = \log g_{\text{YM}}^{2} \: .
\label{eq:positivity-rhos}
\end{equation}
The non-negativity requirement therefore translates to the bound
\begin{equation}
    \boxed{ F'' + | F' | \leq c } \: .
\label{eq:bound}
\end{equation}
This is stronger than the non-negativity of the displacement two-point coefficient $\cD = 60(c-F'') / \pi^{4}$, which requires only $F''\leq c$.

We can further extend this observation by quantifying the difference between the two sides of the bound. The smaller of the two norms in \eqref{eq:positivity-rhos} is $\min(\rho_{+} , \rho_{-} ) = 2( c - F'' - |F'| ) / c$. Consequently,
\begin{equation}
    \begin{split}
        c - F'' - |F'| & = \frac{c}{2} \min(\rho_{+} , \rho_{-}) \: , \\
        \cD - \frac{60}{\pi^{4}} |F'| & = \frac{30c}{\pi^{4}} \min(\rho_{+} , \rho_{-}) \: .
    \end{split}
\label{eq:gap}
\end{equation}
Thus, the inequality is saturated precisely when all bulk-boundary couplings in at least one of the two short multiplet sectors vanish. If $F' > 0$, the smaller norm is $\rho_{+}$, and saturation gives $\rho_{+} = 0$; if $F' < 0$, saturation instead gives $\rho_{-} = 0$. In either case, the displacement operator receives contributions from only one of the two types of short multiplet $(B, \pm)_{2}$. 

There is an additional constraint at a stationary point of the free energy. 
Suppose $F' = 0$ at an interior point of a coupling interval on which $F$ is thrice continuously differentiable.
Saturation would give $\rho_{+} = \rho_{-} = 0$ and $F'' = c$. Since the non-negative functions $\rho_{\pm}$ would both have a minimum there, their first derivatives would vanish. But differentiating
\eqref{eq:positivity-rhos} then gives
\begin{equation}
    F''' + F'' = 0 \: , \qquad F''' - F'' = 0 \: ,
\label{eq:stationary-contradiction}
\end{equation}
which forces $F'' = 0$, contradicting $F'' = c > 0$. 
Hence the bound \eqref{eq:bound} is strict at every such stationary point. The same argument shows that $\cD > 0$ throughout any coupling interval on which $F$ is suitably regular: if $C_D=0$, the bound \eqref{eq:gap} first forces $F'=0$, and the above contradiction follows.

Saturation throughout a connected coupling interval constrains the complete coupling dependence of $F$. By the preceding argument, $F'$ cannot vanish in the interior of such an interval, so the same short multiplet sector must have vanishing bulk-boundary couplings throughout. The condition $\rho_{+} = 0$ implies $F'' + F' = c$, while $\rho_{-} = 0$ implies $F'' - F' = c$.
Integrating these differential equations on an interval gives
\begin{equation}
    \begin{split}
        \rho_{+} = 0 \: : \quad & F(s) = F_{0} + cs - Ae^{-s} \: , \quad \rho_{-} = \frac{4}{c} ( c + A e^{-s} ) \\
        \rho_{-} = 0 \: : \quad & F(s) = F_{0} - cs - Ae^{s} \: , \quad \rho_{+} = \frac{4}{c} (c + A e^{s}) \: .
    \end{split}
\label{eq:saturation}
\end{equation}
If saturation persists for all real $s$, non-negativity of the remaining norm requires $A \geq 0$. In particular, global saturation implies $F'' \leq 0$. On a restricted coupling interval, however, negative values of $A$ may also be compatible with unitarity, and saturation need not fix the sign of $F''$.

\subsubsection*{A strict inequality for Abelian SYM with boundary hypermultiplets}

An instructive family in which both short sectors contribute consists of Neumann $U(1)$ SYM coupled to $n \geq 1$ charged boundary hypermultiplets.  Its hemisphere integral is given by (see e.g. \cite{Raamsdonk:2020tin})
\begin{equation}
    I_{n}(\beta) = \int_{\mathbb{R}} da \: e^{-\beta a^{2}} w_{n}(a) \: , \qquad 
    w_{n}(a) = (2 \cosh \pi a)^{-n} > 0 \: ,
 \label{eq:In}
\end{equation}
so in particular, given that $Z_{S} \propto \beta^{-1/2}$ in this case, 
\begin{equation} \label{eq:Fbeta}
    F(\beta) = - \log I_{n}(\beta) - \frac{1}{4} \log \beta + \text{const} \: .
\end{equation}
We'll denote
\begin{equation} \label{eq:avg}
    \langle f \rangle_{\beta} = \frac{1}{I_{n}(\beta)} \int_{\mathbb{R}} da \: e^{- \beta a^{2}} w_{n}(a) f(a) \: .
\end{equation}
Using $c = 1/4$ for the $U(1)$ theory, the moment formula \eqref{eq:varianceform} immediately gives
\begin{equation}
    \rho_{+} = 8\beta^{2} \text{Var}_{\beta}(a^{2}) > 0 \: ,
\label{eq:positive-plus}
\end{equation}
where $\text{Var}_{\beta}(f) = \langle f^{2} \rangle_{\beta} - \langle f \rangle_{\beta}^{2}$. 
Positivity of $\text{Var}_{\beta}(a^{2})$ is clear since $a^{2}$ is not constant almost everywhere in the given measure. 

To establish the same statement for $\rho_{-}$, we may use a second, Fourier-dual representation of the integral.
With the convention 
\begin{equation}
    \hat{w}_{n}(b) = \int_{\mathbb{R}} da \: e^{2\pi iab} w_{n}(a) \: , 
\end{equation}
one finds explicitly
\begin{equation}
    \hat{w}_{n}(b) = \frac{|\Gamma(n/2+ib)|^{2}}{2\pi\Gamma(n)} > 0 \: .
\label{eq:fourierweight}
\end{equation}
Fourier transformation of the Gaussian then gives
\begin{equation}
    I_{n}(\beta) = \sqrt{\frac{\pi}{\beta}} \tilde{I}_{n}(\beta_{D}) \: , \qquad
    \tilde{I}_{n}(\beta_D) \equiv \int_{\mathbb{R}} db \: e^{-\beta_{D} b^{2}} \hat{w}_{n}(b) \: , \qquad 
    \beta_{D} = \frac{\pi^{2}}{\beta} \: .
\label{eq:fourierduality}
\end{equation}
Both representations have positive weights. Moreover,
the boundary free energy turns out to take a similar form in $\beta$ and its dual variable $\beta_{D}$,  
\begin{equation}
    F = - \log I_{n}(\beta) -\frac{1}{4} \ln \beta + \text{const}
    = - \log \tilde{I}_{n}(\beta_{D}) - \frac{1}{4} \log \beta_{D} + \text{const} \: .
 \label{eq:duality-free-energy}
\end{equation}
Introducing the dual logarithmic coupling $s_{D} = \log(16\pi^{2}) - s$, we have $\partial_{s_{D}} = - \partial_{s}$. Thus, the first derivative of $F$ changes sign when expressed in terms of the dual coupling, while the second derivative is unchanged. Applying the same moment argument to the Fourier dual representation therefore gives a variance expression for $\rho_{-}$ rather than $\rho_{+}$. Denoting normalized averages with respect to the measure $e^{-\beta_{D} b^{2}} \hat{w}_{n}(b) db$ by $\langle \cdot \rangle_{\beta_{D}}$, we obtain
\begin{equation}
    \boxed{ \rho_{+} = 8 \beta^{2} \text{Var}_{\beta}(a^{2}) > 0 \: , \qquad
    \rho_{-} = 8\beta_{D}^{2} \text{Var}_{\beta_{D}}(b^{2}) > 0 } \: .
\label{eq:strict}
\end{equation}
The second variance is strictly positive for exactly the same reason as the first. Hence, $F'' + |F'| < c$ for every finite positive coupling in this family. 
\section{The three-point coefficient}
\label{sec:cubic}

We saw in section \ref{sec:ward} that the dimension-two boundary half-BPS scalar primaries come in two R-symmetry types $(B, \pm)_{2}$, and that for each type, the boundary limit of $\cO_{2, \sigma}$ selects a particular linear combination of primaries in that representation
\begin{equation} \label{eq:B_nohat}
    B_{\sigma}(\bm x, u) \equiv \sum_{A} \mu_{\sigma A} \hat{\mathcal{B}}_{\sigma A}(\bm x, u) \: .
\end{equation}
The two-point coefficients of these operators are precisely the norms $\rho_{\sigma}$ defined in \eqref{eq:rhonorm}, whose sum determines $b_{2}$ through \eqref{eq:ward-CD}. In this section, we will show how the three-point coefficients of $B_{\sigma}$ similarly determine the anomaly coefficient $b_{1}$, which is related to the displacement three-point coefficient $\cDDD$ by \eqref{eq:anomalies}. We first use supersymmetry to relate the three-point coefficient of each $B_{\sigma}$ to that of its scalar top component, fixing the proportionality constants using the free Abelian Neumann and Dirichlet boundary conditions. We then identify the representatives of $B_{\sigma}$ in the protected boundary algebras of \cite{Dedushenko:2020vgd}, allowing us to compute their three-point coefficients using the corresponding hemisphere traces.\footnote{A similar route could have been used to compute $\cD$ from a two-point function of operators in the protected boundary algebra, essentially bypassing a direct invocation of the protected crossing relation. Of course, these approaches are closely related.}

\subsection{Three-point functions of the displacement from protected primaries}

Let us first establish that the three-point function of $B_{\sigma}$ will be sufficient to extract the desired coefficient.
Recall that the scalar primaries $\hat{\cB}_{\sigma A}$ have dimension two and R-symmetry spin two under one of the two $SU(2)$ factors.
Since the product of three spin-two representations contains precisely one singlet, R-symmetry and conformal invariance together fix the three-point function up to an overall coefficient
\begin{equation}
    \langle \hat{\cB}_{\sigma A}(\bm x_{1}, u_{1})
    \hat{\cB}_{\sigma B}(\bm x_{2}, u_{2})
    \hat{\cB}_{\sigma C}(\bm x_{3}, u_{3}) \rangle
    = \lambda_{ABC}^{\sigma}
    \frac{(u_{1} \cdot u_{2})(u_{2} \cdot u_{3})(u_{3} \cdot u_{1})}
    {|\bm x_{12}|^{2} |\bm x_{23}|^{2} |\bm x_{31}|^{2}} \: .
    \label{eq:bottomcubic}
\end{equation}
Here, the $u_{i}$ are the complex null R-symmetry polarizations,
and $\lambda_{ABC}^{\sigma}$ is symmetric in the copy indices.
Meanwhile, a mixed $++-$ bottom correlator (similarly $--+$) vanishes: the minus (plus) sector insertion transforms non-trivially under one of the $SU(2)$ factors, while the other two insertions are singlets under that factor.

To relate this coefficient to the three-point function of the top components, we use the characterization of boundary three-point superconformal structures in section 2.2.1 of \cite{Liendo:2016ymz}.
The basic idea is to use superconformal transformations to bring three generic superspace points to a fixed reference configuration.
Superconformal covariance then determines the correlator at arbitrary points in terms of its value in this configuration.
The latter must, however, be invariant under the subgroup of superconformal transformations that leaves the reference configuration fixed, which is $OSP(2|2)$.

In the superspace formulation of \cite{Liendo:2016ymz}, each superfield is associated with an ``inducing representation'' of $\mathfrak{gl}(2|2)$, which specifies how the superfield transforms in addition to the transformation of its superspace coordinates.\footnote{In ordinary conformal field theory, the role of $\mathfrak{gl}(2|2)$ is played by the subalgebra $\mathfrak{so}(d) \oplus \mathfrak{so}(1, 1)$ whose representations specify the spin and scaling dimension of a conformal primary, while the role of $\mathfrak{osp}(2|2)$ is played by the subalgebra $\mathfrak{so}(d-1)$ preserving a collinear three-point configuration.}
The independent three-point structures then correspond to $\mathfrak{osp}(2|2)$ singlets in the tensor product of the three inducing representations.
The important observation for our purposes is that the inducing representations of the $(B,+)_{k}$ multiplets are one-dimensional (see section 2.2 of \cite{Liendo:2016ymz}).
Their triple tensor product is therefore also one-dimensional, and can contain at most one such singlet.
It follows that the three-point supercorrelator of three $(B,+)_{2}$ multiplets admits at most one independent structure.

That this structure exists and has a non-vanishing bottom component is clear, for instance, from the free Abelian example considered below.
More abstractly, a structure with non-vanishing bottom component can be constructed by taking the product of three pairwise $(B,+)_{1}$ two-point structures: each insertion point appears twice in this product, giving the correct quantum numbers of a $(B,+)_{2}$ superfield at each point.
Of course, analogous statements hold for the $(B,-)_{2}$ multiplets by the mirror automorphism of the superconformal algebra.
Thus, the full same-sector supercorrelator is uniquely determined by its bottom-component coefficient $\lambda_{ABC}^{\sigma}$. 
Furthermore, the superconformal OPE selection rules established in section 2.2.1 of \cite{Liendo:2016ymz} exclude $(B,-)_{2}$ from the OPE of two $(B,+)_{2}$ multiplets, and vice versa.
Consequently, mixed-sector three-point supercorrelators vanish at separated points, including the correlators of their top components. 
The upshot of this discussion is that we may write
\begin{equation}
    \langle \hat{d}_{\sigma A}(\bm x_{1})
    \hat{d}_{\sigma B}(\bm x_{2})
    \hat{d}_{\sigma C}(\bm x_{3}) \rangle
    = \frac{\beta_{ABC}^{\sigma}}
    {|\bm x_{12}|^{4} |\bm x_{23}|^{4} |\bm x_{31}|^{4}} \: ,
    \label{eq:topcubic}
\end{equation}
with $\beta_{ABC}^{\sigma} = r_{\sigma}\lambda_{ABC}^{\sigma}$
(no sum) and $r_{\sigma}$ a universal constant fixed by the
relative normalization of the bottom and top components.

Like $\kappa_{\sigma}$ in section \ref{sec:fixkappa}, the ratio $r_{\sigma}$ can therefore be determined in any convenient realization of the multiplet. We again use the free Abelian Neumann boundary condition, for which $\lambda_{BBB} = 2 \sqrt{2}$ by Wick contractions,\footnote{In the conventions of section \ref{sec:fixkappa}, the Neumann boundary scalars have two-point function $\langle \varphi_{\partial}^{I}(\bm x)
\varphi_{\partial}^{J}(0) \rangle = 2k_{0} \delta^{IJ}/|\bm x|^{2}$, and the unit-normalized boundary primary is $\widehat{\cB}_{+}(u) = : (u \cdot \varphi_{\partial})^{2} :/(2\sqrt{2} k_{0})$.
There are eight Wick contractions in its three-point function, each joining every pair of insertions once, so the coefficient in \eqref{eq:bottomcubic} is $\lambda_{BBB}^{+} = 8 (2k_{0})^{3} / (2\sqrt{2} k_{0})^{3} = 2 \sqrt{2}$.} and $\cD=15/\pi^4$ as mentioned in \eqref{eq:ward-free-norms}. 
The standard free-field anomaly coefficients
\cite{Fursaev:2015wpa,Herzog:2018lqz} are
\begin{equation}
    b_{1}^{\rm scalar (N)} = \frac{2}{45} \: , \qquad
    b_{1}^{\rm scalar (D)} = \frac{2}{35} \: , \qquad
    b_{1}^{\rm Majorana} = \frac{1}{7} \: , \qquad
    b_{1}^{\rm Maxwell} = \frac{16}{35} \: .
\end{equation}
Thus, three Neumann scalars, three Dirichlet scalars, four Majoranas and one Maxwell field give $b_{1} = 4/3$ for the full $\mathcal{N} = 4$ multiplet. 
The relation
\begin{equation}
    b_{1} = \frac{2\pi^{6}}{35} \cDDD
\end{equation}
then gives $\cDDD = 70 / 3 \pi^{6}$. 
Since only a single $(B,+)_{2}$ multiplet contributes in the free Abelian Neumann theory, equations \eqref{eq:ward-D-map} and \eqref{eq:ward-CD} give $D(\bm x) = C_{D}^{1/2} \hat{d}_{+}(\bm x)$, so $\beta_{BBB}^{+} = C_{DDD} / C_{D}^{3/2}$, and the ratio between the three-point coefficient of the top components and the bottom components is
\begin{equation}
    r_{+} = \frac{7}{9 \sqrt{30}} \: .
\end{equation}
We can determine $r_{-}$ independently using the half-BPS Dirichlet boundary condition of the free Abelian theory. Exchanging the two scalar triplets leaves the free field values of $\cD$ and $\cDDD$ unchanged and gives the same bottom component three-point coefficient $\lambda_{BBB}^{-} = 2\sqrt{2}$. With the sign conventions established in section \ref{sec:fixkappa}, we now have $D(\bm x) = \cD^{1/2} \hat{d}_{-}(\bm x)$, and the same calculation therefore gives
\begin{equation}
    r_{+} = r_{-} =\frac{7}{9\sqrt{30}} \: .
\end{equation}

Now, by \eqref{eq:B_nohat} and \eqref{eq:bottomcubic}, we have three-point function
\begin{equation}
    \langle B_{\sigma} (\bm x_{1}, u_{1}) B_{\sigma} (\bm x_{2}, u_{2}) B_{\sigma} (\bm x_{3}, u_{3}) \rangle = \cT_{\sigma} \frac{(u_{1} \cdot u_{2})(u_{2} \cdot u_{3})(u_{3} \cdot u_{1})}{|\bm x_{12}|^{2} |\bm x_{23}|^{2} |\bm x_{31}|^{2}} \: ,
\end{equation}
where we define
\begin{equation}
    \cT_{\sigma} = \sum_{A,B,C} \mu_{\sigma A} \mu_{\sigma B} \mu_{\sigma C} \lambda^{\sigma}_{ABC} \: .
    \label{eq:visiblecubic}
\end{equation}
Combining \eqref{eq:topcubic} with the relation \eqref{eq:ward-D-map} for the displacement operator, and using the absence of mixed-sector three-point functions, gives
\begin{equation}
    \cDDD = \left( \frac{15c}{\pi^{4}} \right)^{3/2} \times \frac{7}{9 \sqrt{30}} \times \sum_{\sigma} \sum_{A, B, C} \mu_{\sigma A} \mu_{\sigma B} \mu_{\sigma C} \lambda_{ABC}^{\sigma} \: ,
\end{equation}
and thus
\begin{equation}
    b_{1} = \frac{\sqrt{2 c^{3}}}{3} (\cT_{+} + \cT_{-}) \: .
    \label{eq:b1traces}
\end{equation}
The remaining task is therefore to compute $\cT_\sigma$.

\subsection{Identifying the protected boundary operators}

Equation \eqref{eq:cO_bdylimit} identifies $B_{\sigma}$ as the boundary limit of the bulk primary $\cO_{2,\sigma}$.
To compute its three-point coefficient $\mathcal{T}_{\sigma}$ by localization, we use the one-dimensional protected sectors of three-dimensional $\mathcal{N} = 4$ superconformal theories \cite{Chester:2014mea, Beem:2016cbd, Dedushenko:2016jxl}, whose construction was extended to half-BPS boundaries of four-dimensional $\mathcal{N}=4$ SYM in \cite{Dedushenko:2020vgd}.
These are the same protected sectors that entered the crossing equation \eqref{eq:crossing-rho}; we will now review some additional aspects of their algebra structure.

Recall (as reviewed in \cite{Dedushenko:2020vgd}) that each protected sector is defined using a pair of nilpotent supercharges $\mathcal{Q}_{\sigma, 1}, \mathcal{Q}_{\sigma, 2}$.
One considers half-BPS primaries supported on a two-dimensional half-plane, parametrized by coordinates $(y, x)$, whose boundary is the line at $y = 0$.
These operators are given position-dependent R-symmetry polarizations such that insertions at different positions are related by twisted translations, combining ordinary translations with R-symmetry transformations.
Since the generators of these twisted translations are exact with respect to the two supercharges, the insertions at different positions lie in the same cohomology class.
Their correlators are therefore independent of the insertion positions, up to the ordering of the boundary insertions.

Adapting the conventions of \cite{Dedushenko:2020vgd}, we write the twisted bulk polarizations in the two sectors as
\begin{equation}
    Y^{(+)}(y,x) = (U(y,x), V(y)) \: , \qquad
    Y^{(-)}(y,x) = (V(y), U(y,x)) \: ,
    \label{eq:protected-bulk-polarization}
\end{equation}
where, in units in which the twisting length scale is set to one,
\begin{equation}
    \begin{split}
        U(y,x) & = \frac{1}{\sqrt{2}} \big(1 + x^{2} + y^{2} , \: i(1 - x^{2} - y^{2}) , \: 2ix \big) \: , \\
        V(y) & = -i \sqrt{2} y \: (1,0,0) \: .
    \end{split}
\end{equation}
Note that $U^{2} = 2y^{2}$ and $V^{2} = - 2y^{2}$, so that the six-dimensional polarizations $Y^{(\sigma)}$ are null.
The corresponding boundary polarization is $u(x) = U(0, x)$. In particular, we have the useful identities
\begin{equation}
    u(x_{i}) \cdot u(x_{j}) = (x_{i} - x_{j})^{2} \: , \qquad
    U(y,x) \cdot u(x') = (x - x')^{2} + y^{2} \: .
    \label{eq:protected-polarization}
\end{equation}

Let $b_{\sigma A}$ denote the element of the protected boundary algebra represented by the polarized insertion of $\hat{\cB}_{\sigma A}$.
Under the conformal map to the hemisphere, the protected line becomes a circle in the boundary $S^{3}$, and ordered correlators are computed by a twisted trace on the boundary algebra \cite{Dedushenko:2020vgd}.
We denote the normalized trace by $\tau_{\sigma}$, with $\tau_{\sigma}(1) = 1$.
In the absence of mass and FI deformations, the trace is cyclic without additional signs on the integer R-spin operators considered here.
With the polarization convention \eqref{eq:protected-polarization}, the R-symmetry and spacetime factors in the two and three-point functions cancel, giving
\begin{equation}
    \tau_{\sigma}(b_{\sigma A}b_{\sigma B})=\delta_{AB}
    \: , \qquad
    \tau_{\sigma}(b_{\sigma A}b_{\sigma B}b_{\sigma C})
    = \lambda^{\sigma}_{ABC} \: .
    \label{eq:protected-pairings}
\end{equation}
Moreover, $\tau_{\sigma}(b_{\sigma A}) = 0$, since these elements represent non-trivial flat-space boundary conformal primaries.

As explained in section 2.3 of \cite{Dedushenko:2020vgd}, taking bulk operators in the protected sectors to the boundary defines algebra homomorphisms from the protected bulk algebras into the centers of the corresponding boundary algebras.
Let $\mathcal{Z}_{\sigma}$ denote the image of the bulk stress tensor primary $\cO_{2}$ under this map.
From \eqref{eq:protected-bulk-polarization}, we have
\begin{equation}
    Y^{(\sigma)} \cdot M \cdot Y^{(\sigma)}
    = 4 \sigma y^{2} \: ,
\end{equation}
recalling the definition of $M$ in \eqref{eq:crossing-M}.
From \eqref{eq:crossing-one-point}, the twisted bulk one-point function is therefore
\begin{equation}
    \langle \cO_{2}(X,Y^{(\sigma)}) \rangle = a_{2} \frac{ Y^{(\sigma)} \cdot M \cdot Y^{(\sigma)}}{(2y)^{2}}
    = \sigma a_{2} \: .
\end{equation}
Thus, an identity contribution can arise in the protected bulk-to-boundary map, even though the boundary operators $B_{\sigma}$ themselves have vanishing one-point functions.

As for other contributions to $\mathcal{Z}_{\sigma}$, the bulk-to-boundary selection rule of \cite{Liendo:2016ymz} requires that a bulk half-BPS primary in $\cB_{[0,p,0]}$ can couple to a boundary half-BPS multiplet $(B,\sigma)_{k}$ only if
\begin{equation}
    p - k \in 2 \mathbb Z_{\geq 0} \: .
\end{equation}
For $p=2$, the only non-identity contributions in the protected boundary algebra are therefore the representatives of the primaries of $(B,\sigma)_{2}$ multiplets. 
The coefficients of these contributions are determined by the mixed bulk-boundary two-point pairing, as described in \cite{Liendo:2016ymz}.
Evaluating the mixed two-point function \eqref{eq:mu} with the twisted polarizations gives
\begin{equation}
    \tau_{\sigma}(\mathcal{Z}_{\sigma} b_{\sigma A})
    = \mu_{\sigma A} \frac{(U(y,x) \cdot u(x'))^{2}}
    {((x-x')^{2}+y^{2})^{2}} = \mu_{\sigma A} \: ,
\end{equation}
where we have used \eqref{eq:protected-polarization}.
Using the orthonormality and vanishing one-point functions of the $b_{\sigma A}$, we thus obtain
\begin{equation}
    \mathcal{Z}_{\sigma} = \tau_{\sigma}(\mathcal{Z}_{\sigma}) \mathds{1}
    +\sum_A\mu_{\sigma A}b_{\sigma A} \: .
    \label{eq:protected-bulk-boundary}
\end{equation}
Subtracting the identity contribution from $\mathcal{Z}_{\sigma}$ therefore isolates the protected representative of $B_{\sigma}$, including when several independent primaries of type $(B,\sigma)_{2}$ are present.

With our R-symmetry conventions, the $+$ sector is the Coulomb sector of \cite{Dedushenko:2020vgd}. Choosing the bases of the two scalar triplets so that $e_{\pm} = (1,0,0)$ in \eqref{eq:localization-complex-scalar}, we find that the twisted bulk polarization at $y = 1$, $x = 0$ is
\begin{equation}
    Y^{(+)}(1,0) = \sqrt{2}(e_{+} - i e_{-}) = 2Y_{0} \: ,
\end{equation}
where $Y_{0}$ is the normalized chiral polarization introduced in \eqref{eq:y0}. Since $\cO_{2}$ is quadratic in its polarization, the twisted insertion at this point is $4 \cO_{2}(X,Y_{0})$. Under the conformal map to the hemisphere, this is precisely the rescaled pole insertion whose matrix-model representative was identified as $A_{2}$ in section~\ref{eq:dim4prod}.

As explained in \cite{Dedushenko:2020vgd}, the protected bulk algebra consists of gauge-invariant polynomials in the twisted adjoint scalar, whose images in the protected boundary algebra are represented in the hemisphere matrix integral by polynomials in the localization variable $a$. Since the bulk-to-boundary map preserves algebra products, products of these operators are represented by ordinary polynomial multiplication. In particular, $\mathcal{Z}_{+}$ is represented by $A_{2}$.

Writing $C_{2}(a) = \text{tr}(a^{2})$, we recall from \eqref{eq:A24} that $A_{2} = \sqrt{2/c}(\beta C_{2} - c)$.
Subtracting the identity contribution in \eqref{eq:protected-bulk-boundary}, we obtain the boundary algebra representative of $B_{+}$
\begin{equation}
    b_{+} = \mathcal{Z}_{+} - \tau_{+}(\mathcal{Z}_{+}) \mathds{1} \: \longleftrightarrow \:
    A_{2} - \langle A_{2} \rangle_{H} = \sqrt{\frac{2}{c}} \beta \left( C_{2} - \langle C_{2} \rangle_{H} \right) \: .
    \label{eq:dictionarycubic}
\end{equation}
We note that the parent-sphere subtraction used to define $A_{2}$ in \eqref{eq:normalorder}, \eqref{eq:A24} cancels upon subtracting the boundary identity contribution, giving us just a difference between $C_{2}$ and its one-point function. 

As a consistency check of this dictionary, the quadratic trace of $b_{+}$ gives
\begin{equation}
    \tau_{+}(b_{+}^{2})
    = \frac{2 \beta^{2}}{c}
    \left(\langle C_{2}^{2} \rangle_{H} - \langle C_{2} \rangle_{H}^{2} \right)
    = \rho_{+} \: ,
\end{equation}
where the final equality follows from \eqref{eq:varianceform}. Thus, the protected algebra construction also reproduces the two-point coefficient obtained from crossing in section~\ref{sec:localization}.

\subsection{Traces from the hemisphere amplitude}

By \eqref{eq:visiblecubic} and \eqref{eq:protected-pairings}, the three-point coefficient $\cT_{\sigma}$ is given by the trace of the cube of the protected representative $b_{\sigma}$ of $B_{\sigma}$,
\begin{equation}
    \cT_{\sigma} = \tau_{\sigma}(b_{\sigma}^{3}) = \tau_{\sigma} \left[ \left( \mathcal{Z}_{\sigma} -\tau_{\sigma}(\mathcal{Z}_{\sigma}) \mathds{1} \right)^{3} \right] \: .
    \label{eq:protected-cubic-trace}
\end{equation}
The cube here is an algebra product, representing three separated insertions (rather than a composite
operator).
Using the localization dictionary \eqref{eq:dictionarycubic}, we immediately obtain
\begin{equation}
    \cT_{+} = \left( \frac{2}{c} \right)^{3/2} \beta^{3} \kappa_{3} \: ,
\end{equation}
where $\kappa_{3}$ is the third cumulant of $C_{2}$ in the hemisphere matrix integral,
\begin{equation}
    \begin{split}
        \kappa_{3} & = \langle \left( C_{2} - \langle C_{2} \rangle_{H} \right)^{3} \rangle_{H} \\
        & = \langle C_{2}^{3} \rangle_{H} - 3 \langle C_{2}^{2} \rangle_{H} \langle C_{2} \rangle_{H} + 2 \langle C_{2} \rangle_{H}^{3} \: .
    \end{split}
\end{equation}

It remains to express this cumulant in terms of derivatives of the boundary free energy. In the localization prescription described in section \ref{sec:hemisphere-localization}, the explicit coupling dependence of the hemisphere amplitude enters only through the Gaussian factor $e^{-\beta C_{2}}$. The cumulants of $C_{2}$ are therefore generated by derivatives of the logarithm of the hemisphere amplitude,
\begin{equation}
    \kappa_{n} = (-1)^{n} \partial_{\beta}^{n} \log Z_{H}^{B} \: .
\end{equation}
As established in section \ref{sec:displacement-identity}, the phase of $Z_{H}^{B}$ is independent of $\beta$ in this prescription, so we may equivalently take derivatives of $\log|Z_{H}^{B}|$.

Writing $m_{1} = \langle C_{2} \rangle_{H}$ and $\kappa_{2} = \langle C_{2}^{2} \rangle_{H} - m_{1}^{2}$, and recalling that $\partial_{s} \beta = - \beta$, we have
\begin{equation}
    \begin{split}
        F' & = c - \beta m_{1} \: , \\
        F'' & = \beta m_{1} - \beta^{2} \kappa_{2} \: , \\
        F''' & = - \beta m_{1} + 3 \beta^{2} \kappa_{2} - \beta^{3} \kappa_{3} \: .
    \end{split}
    \label{eq:cubic-cumulant-derivatives}
\end{equation}
The first two of these relations were obtained in section \ref{sec:localization}, while the third follows by differentiating the second.
Eliminating $m_{1}$ and $\kappa_{2}$ then gives
\begin{equation}
    \beta^{3} \kappa_{3} = 2 c - 2F' - 3F'' - F''' \: .
\end{equation}

To obtain the corresponding result for the $-$ sector, we use S-duality, which exchanges the two preserved R-symmetry factors and hence the Higgs and Coulomb protected sectors \cite{Gaiotto:2008ak, Dedushenko:2020vgd}. The unit-normalized primary of the total bulk stress tensor multiplet maps to its counterpart in the dual theory, with its overall sign fixed by our convention $C_{222} = \sqrt{2/c}$. Consequently, the linear combination of boundary primaries $B_{-}$ selected by its boundary limit maps to the corresponding combination $B_{+}$ in the dual theory, with the two R-symmetry factors exchanged.

Denoting the original and S-dual boundary conditions by $B$ and $B^{S}$, respectively, duality therefore implies
\begin{equation}
    F_{B}(s) = F_{B^{S}}(s_{D}) \: , \qquad
    \cT_{-}^{B}(s) = \cT_{+}^{B^{S}}(s_{D}) \: ,
\end{equation}
where, at vanishing theta angle,
\begin{equation}
    s_{D} = \log(16 \pi^{2}) - s \: .
\end{equation}
Applying the above calculation to the dual boundary condition therefore reverses the signs of the odd coupling derivatives.
Suppressing the boundary condition labels once again, we obtain
\begin{align}
    \cT_{+} & = \left( \frac{2}{c} \right)^{3/2} (2c - 2F' - 3F'' - F''') \: , \\
    \cT_{-} & = \left( \frac{2}{c} \right)^{3/2} (2c + 2F' - 3F'' + F''') \: .
    \label{eq:cubics}
\end{align}

In particular, the odd coupling derivatives cancel in the sum $\cT_{+} + \cT_{-}$ appearing in \eqref{eq:b1traces}.
Substituting into that equation, and using our earlier result for $b_{2}$, we obtain
\begin{equation}
    \begin{split}
        & \boxed{b_{1} = \frac{16c}{3} - 8F'' = b_{2} -\frac{8c}{3}} \: , \\
        & \cDDD = \frac{280c}{3\pi^{6}} - \frac{140F''}{\pi^{6}} = \frac{7}{3\pi^{2}}\cD - \frac{140c}{3\pi^{6}} \: .
    \end{split}
    \label{eq:b1_DDDidentity}
\end{equation}
Equivalently, using \eqref{eq:rho-sum}, we may express the relation between the two boundary Weyl anomaly coefficients entirely in terms of the protected boundary operator data,
\begin{equation}
    \mathcal{T}_{+} + \mathcal{T}_{-} = \sqrt{\frac{2}{c}} \left( 3(\rho_{+} + \rho_{-}) - 4 \right).
\end{equation}
This provides a constraint relating the two and three-point coefficients of the protected boundary operators selected by the BOE of the bulk stress tensor multiplet, which may be useful in boundary bootstrap studies.

In the maximally supersymmetric graphene model of \cite{Herzog:2018lqz}, corresponding to the $U(1)$ theory with Neumann boundary condition and charged boundary hypermultiplets in our language, the one-loop results translate into our conventions as follows:\footnote{In the conventions of that reference, $b_{2} = 2 - g_{\textnormal{ref}}^{2} N_{f}/2 + O(g_{\textnormal{ref}}^{4})$, where $g_{\textnormal{ref}}$ is the coupling of the canonically normalized bulk photon to boundary matter, and $N_{f}$ counts three-dimensional Dirac fermions. In our conventions, canonical normalization of the $U(1)$ gauge kinetic term gives $g_{\text{ref}}^{2} = g_{\text{YM}}^{2} / 2 = h/2$, while each boundary $\mathcal{N} = 4$ hypermultiplet contains two Dirac
fermions. This explains the accounting.} 
\begin{equation}
    b_{1} = \frac{4}{3} - \frac{nh}{2} + O(h^{2}) \: , \qquad
    b_{2} = 2 - \frac{nh}{2} + O(h^{2}) \: .
\end{equation}
The authors observed that the one-loop corrections cancel in $b_{1} - b_{2}$ and asked whether this cancellation persists at higher orders.
Equation \eqref{eq:b1_DDDidentity} provides an affirmative answer: the difference is exactly $-8c/3$, which equals $-2/3$ for this Abelian theory.

\section{Exact boundary data and perturbative limits}
\label{sec:examples}

In the preceding sections, we have expressed the displacement two and three-point coefficients in terms of the coupling dependence of the boundary free energy, obtaining
\begin{equation}
    \cD = \frac{60}{\pi^{4}}(c-F'') \: , \qquad
    \cDDD = \frac{280c}{3\pi^{6}} - \frac{140}{\pi^{6}} F'' \: .
\end{equation}
Equivalently, the boundary Weyl anomaly coefficients satisfy $b_{2} = 8(c-F'')$ and $b_{1} = b_{2} - 8c/3$. 
We now apply these relations to boundary conditions for which boundary $F$ is explicitly known.
Two families will play complementary roles in this analysis: Nahm pole boundary conditions and their S-duals give exact results at finite rank and saturate the positivity bound of section \ref{sec:positivity}, whereas Abelian theories coupled to charged boundary matter have non-zero couplings to both short multiplet sectors.
For the latter family, we compare our predictions with ordinary perturbation theory and obtain independent checks of both displacement identities in a non-trivial large-flavour limit.

\subsection{Nahm pole boundary conditions and their S-duals}

We first consider the family of D5-like boundary conditions specified by Nahm pole data, without additional boundary degrees of freedom. These are labelled by Lie algebra homomorphisms $\rho : \mathfrak{su}(2) \rightarrow \mathfrak{u}(N)$; see \cite{Gaiotto:2008sa} for additional details.
Up to conjugation, such homomorphisms are classified by partitions $\rho = [L_{a}]$ of $N$, corresponding to the decomposition of the fundamental representation into irreducible $\mathfrak{su}(2)$ representations of dimensions $L_{a}$.
If we let $t_{i}$ denote the images of the $\mathfrak{su}(2)$ generators under $\rho$, we may introduce
\begin{equation}
    \mathcal{C}_{\rho} \equiv 12 \: \text{tr}(t_{3}^{2}) = \sum_{a} L_{a}(L_{a}^{2} - 1) \: , \qquad \sum_{a} L_{a} = N \: . 
\label{eq:NahmCasimir}
\end{equation}
Thus, $\mathcal{C}_{\rho} \geq 0$ in general, and the inequality is saturated for the trivial partition $[1^{N}]$.

The exact hemisphere results of \cite{Dedushenko:2020vgd, Raamsdonk:2020tin} give the following coupling dependence of the normalized boundary free energy for the D5-like Nahm pole family and its S-dual NS5-like family:
\begin{equation}
    \begin{split}
        F_{\text{D5}} & = - c \log \left( \frac{4}{h} \right) -\frac{\pi^{2} \mathcal{C}_{\rho}}{3h} + \left( \text{coupling-independent} \right) \: , \\
        F_{\text{NS5}} & = -c \log \left( \frac{h}{4\pi^{2}} \right) -\frac{\mathcal{C}_{\rho} h}{48} + \left( \text{coupling-independent} \right) \: .
    \end{split}
    \label{eq:NahmF}
\end{equation}
Here, recall that $h = g_{\text{YM}}^{2}$ and $c = N^{2}/4$, and we will not require the precise form of the coupling-independent terms, which drop out of all derivatives below.
The two expressions are related by $h \rightarrow h_{D} \equiv 16 \pi^{2}/h$, as expected from S-duality. 

It is already clear that these examples saturate the positivity constraint of section \ref{sec:positivity}. 
Indeed, letting $s = \log h$ gives
\begin{equation}
    F_{\text{D5}} ' = c + \frac{\pi^{2} \mathcal{C}_{\rho}}{3 h} \: , \qquad 
    F_{\text{D5}} '' = -\frac{\pi^{2} \mathcal{C}_{\rho}}{3h} \: , \qquad 
    F_{\text{D5}} ' + F_{\text{D5}} '' = c \: ,
\label{eq:Nahm-derivatives}
\end{equation}
so the formula $\rho_{+} = 2 (c - F'' - F') / c$ gives $\rho_{+}^{\text{D5}} = 0$.
The remaining norm is
\begin{equation}
    \rho_{-}^{\text{D5}} = \frac{2}{c} \left( c - F'' + F' \right) = 4 + \frac{16 \pi^{2} \mathcal{C}_{\rho}}{3 N^{2} h} \: .
\label{eq:Nahm-rhos}
\end{equation}
S-duality exchanges the two sectors, so in particular the NS5-like family has $\rho_{-}^{\text{NS5}} = 0$. Both families therefore saturate the bound $F'' + |F'| \leq c$ of section \ref{sec:positivity}. 
Applying our results for the displacement two and
three-point coefficients, we obtain
\begin{equation}
    b_{2}^{\text{D5}} = 2 N^{2} + \frac{8 \pi^{2} \mathcal{C}_{\rho}}{3h} \: , \qquad b_{2}^{\text{NS5}} = 2 N^{2}+\frac{\mathcal{C}_{\rho} h}{6} \: .
\label{eq:NahmCD}
\end{equation}
and
\begin{equation}
    b_{1}^{\text{D5}} = \frac{4N^{2}}{3} + \frac{8\pi^{2} \mathcal{C}_{\rho}}{3h} \: , \qquad
    b_{1}^{\text{NS5}} = \frac{4N^{2}}{3} + \frac{\mathcal{C}_{\rho} h}{6} \: .
\end{equation}
As expected, these expressions are related by S-duality.

There is an independent perturbative check of our result for $\cD$ at weak coupling. Using \eqref{eq:cTb2}, the D5-like result in \eqref{eq:NahmCD} gives
\begin{equation}
    \cD^{\text{D5}}
    = \frac{15N^{2}}{\pi^{4}}
    + \frac{20 \mathcal{C}_{\rho}}{\pi^{2} h} \: .
\end{equation}
For a D3-D5 domain wall with gauge groups $U(N)$ and $U(N-k)$ on either side of the defect, the direct calculation of \cite{deLeeuw:2023wjq} gives $\cD = 20k(k^{2} - 1)/(\pi^{2} h) + O(h^{0})$. In the one-sided limit $k=N$, corresponding to the irreducible Nahm pole $\rho = [N]$, we have $\mathcal{C}_{\rho} = N(N^{2} - 1)$, and the leading weak-coupling terms agree. The coupling-independent term in our expression is an additional prediction for the $O(h^0)$ contribution.
The authors of \cite{deLeeuw:2023wjq} also raised the question of determining the other boundary anomaly coefficient $b_{1}$. Our result provides an exact prediction for this coefficient in the one-sided limit.

\subsection{Abelian theory with boundary matter at finite coupling}

Next, we return to $U(1)$ SYM with Neumann boundary conditions coupled to $n \geq 1$ charge-one boundary hypermultiplets. Unlike the Nahm pole examples above, this family has strictly positive $\rho_{+}$ and $\rho_{-}$ at every finite positive coupling, as we showed in section \ref{sec:positivity}.

The coupling dependence of the boundary free energy is given by \eqref{eq:Fbeta}, which we reproduce here for convenience:
\begin{equation}
    F = - \log I_{n}(\beta) - \frac{1}{4} \log \beta
    + \left( \text{coupling-independent} \right) \: .
    \label{eq:abelianF}
\end{equation}
Using the normalized expectation values defined in \eqref{eq:avg}, the identities \eqref{eq:Fmoments} become
\begin{equation}
    \begin{split}
        F' & = \frac{1}{4} - \beta \langle a^{2} \rangle_{\beta} \: , \\
        F'' & = \beta \langle a^{2} \rangle_{\beta} -\beta^{2} \text{Var}_{\beta}(a^{2}) \: ,
    \end{split}
\end{equation}
where $\text{Var}_{\beta}(a^{2}) = \langle a^{4} \rangle_{\beta} - \langle a^{2} \rangle_{\beta}^{2}$.
The displacement coefficient identity therefore becomes
\begin{equation}
    \cD = \frac{15}{\pi^{4}} \left[ 1 - 4 \beta \langle a^{2} \rangle_{\beta} + 4 \beta^{2} \text{Var}_{\beta}(a^{2}) \right] \: .
 \label{eq:abelianmoments}
\end{equation}
For convenience, we introduce the ratio $R = \cD/\cD^{\text{free}} = \pi^{4} \cD / 15$, where $\cD^{\text{free}} = 15/\pi^{4}$ is the displacement two-point coefficient of free $U(1)$ SYM. Since $c = 1/4$, our identities also give
\begin{equation}
    b_{2} = 2R \: , \qquad
    b_{1} = 2R - \frac{2}{3} \: , \qquad
    \cDDD = \frac{35}{\pi^{6}} \left( R - \frac{1}{3} \right) \: .
    \label{eq:abelian-R-anomalies}
\end{equation}
The coupling dependence of all these observables is therefore encoded in $R$.
In terms of this ratio, the positivity bound of \eqref{eq:gap} becomes $R\geq 4|F'|$.

\begin{figure}[tb]
\centering
\includegraphics[width=\textwidth]{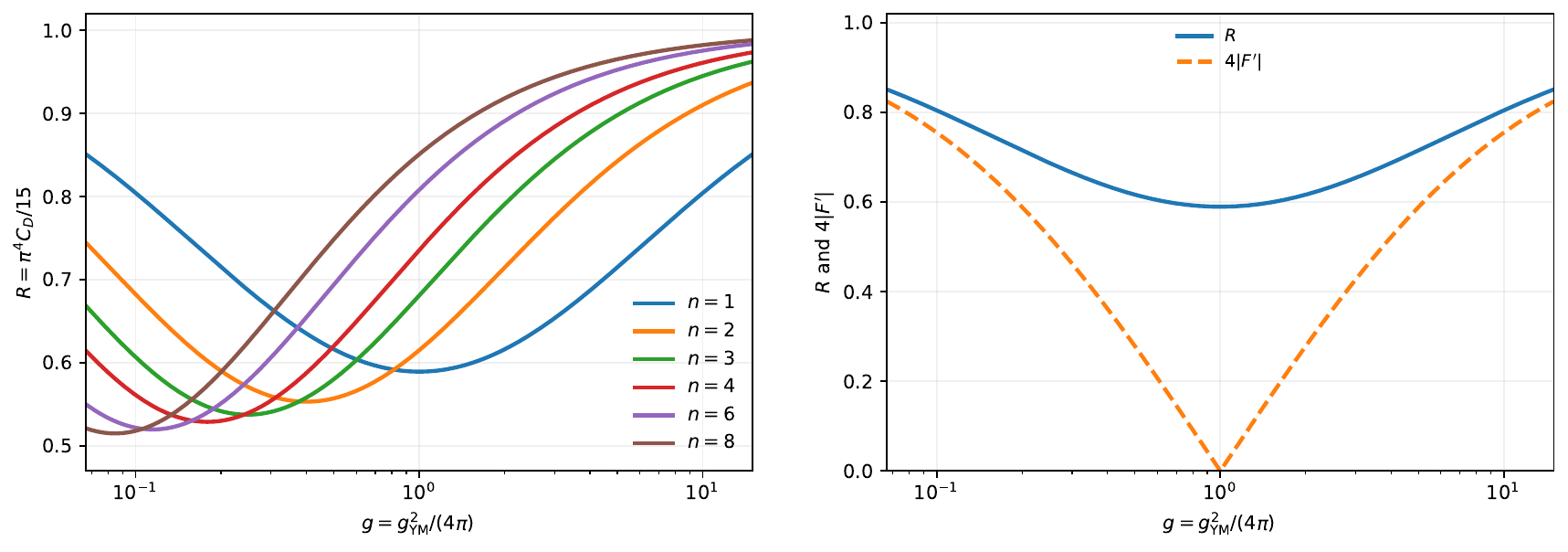}
\caption{Abelian theory with Neumann boundary conditions coupled to $n$ charge-one boundary hypermultiplets.
(Left) The ratio $R = \pi^{4} \cD / 15$, computed from \eqref{eq:abelianmoments}, for various values of $n$.
(Right) The ratio $R$ for $n = 1$ and its lower bound $4|F'|$ from the positivity condition.
The curves in the right panel are invariant under $g \rightarrow 1/g$, as expected from S-duality, with $g = g_{\text{YM}}^{2}/(4\pi)$.}
\label{fig:abelian}
\end{figure}

Figure \ref{fig:abelian} shows the value of the ratio for several flavour numbers $n$, and compares this value with the minimum allowed value as per the positivity bound.
Recall from section \ref{sec:positivity} that the gap $R - 4 |F'| = \frac{1}{2} \min(\rho_{+} , \rho_{-})$ depicted in the right panel of the figure measures the smaller of the two short sector contributions.
For $n = 1$, S-duality exchanges the two sectors under $g \rightarrow 1/g$. The gap vanishes in both the weak and strong coupling limits, where one of the sectors decouples, and appears to reach its maximum at the self-dual point $g = 1$, where $\rho_{+} = \rho_{-}$. 
The left panel shows that, as the number of boundary hypermultiplets increases, the minimum of $R$ shifts toward weaker coupling and approaches $R = 1/2$. This behaviour is consistent with the leading large-flavour result derived in section \ref{sec:largeflavour}, which has a minimum at $u = nh/8 = 1$. The corresponding limiting values of $b_{1}$ and $b_{2}$ are $1/3$ and $1$, respectively.

The Abelian integral also has the advantage that it allows us to compare with ordinary perturbation theory. At fixed $n$ and small coupling $h = g_{\text{YM}}^{2}$, 
the Gaussian measure in the hemisphere integral confines the integration variable to a region $|a| \lesssim \beta^{-1/2}$, where $\beta = 4\pi^{2} / h \rightarrow \infty$.
We can therefore Taylor expand
\begin{equation}
    \log(2 \cosh \pi a) = \log(2) + \frac{\pi^{2} a^{2}}{2} - \frac{\pi^{4} a^{4}}{12} + O(a^{6}) \: ,
\label{eq:weak-logcosh}
\end{equation}
and evaluate the resulting Gaussian moments at each order. This gives expansions
\begin{equation}
    \begin{split}
        F & = F_{0} - \frac{s}{4} + \frac{nh}{16} -\frac{n (n+1) h^{2}}{256} + O(h^{3}) \: , \\
        \cD & = \frac{15}{\pi^{4}} \left[1 -\frac{nh}{4} + \frac{n (n+1) h^{2}}{16} + O(h^{3}) \right] \: , \\
        b_{2} & = 2 - \frac{nh}{2} + \frac{n (n+1) h^{2}}{8} + O(h^{3}) \: , \\
        b_{1} & = \frac{4}{3} - \frac{nh}{2} + \frac{n(n+1)h^{2}}{8} + O(h^{3}) \: .
    \end{split}
\label{eq:weak}
\end{equation}
Here $F_{0}$ is independent of $h$.

At $O(h)$, our results for both boundary Weyl anomaly coefficients agree with the direct one-loop calculation of \cite{Herzog:2018lqz}, upon identifying its boundary coupling $g_{\text{ref}}^{2} = h/2$ and flavour number $N_{f} = 2n$, as discussed at the end of section \ref{sec:cubic}.
Our $O(h^{2})$ coefficients are predictions of the displacement identities.
A direct two-loop calculation of the displacement two and three-point functions at fixed hypermultiplet number $n$ would provide further independent tests of these results.

\subsubsection*{The self-dual theory}

The Abelian theory with one charge-one boundary hypermultiplet is mapped to itself under S-duality (see section 3.1.2 of \cite{Gaiotto:2008ak}), with a self-dual coupling $h = 4\pi$, or equivalently $\beta = \pi$. At this point, the odd derivatives of the boundary free energy with respect to $s$ vanish, so in particular $F' = F''' = 0$. Consequently, by \eqref{eq:rhos} and \eqref{eq:cubics}, the two protected sectors contribute equally to both displacement correlators, i.e. $\rho_{+} = \rho_{-}$ and $\cT_{+} = \cT_{-}$.
Equation \eqref{eq:Fmoments} then gives $\pi \langle a^{2} \rangle_{\beta = \pi} = 1/4$ and
\begin{equation}
    F'' = \frac{1}{4} - \pi^{2} \left( \langle a^{4} \rangle_{\beta = \pi} - \langle a^{2} \rangle_{\beta = \pi}^{2} \right)
    \approx 0.102654443619388\ldots \: ,
\end{equation}
where the moments are evaluated numerically using the normalized measure associated with $e^{-\pi a^{2}}/(2 \cosh \pi a)$ in \eqref{eq:In}.
Our displacement identities therefore give
\begin{equation}
    \begin{split}
        b_{2} & = 2 - 8F'' = 1.178764451045\ldots \: , \\
        b_{1} & = \frac{4}{3} - 8F'' = 0.512097784378\ldots \: , \\
        \cDDD & = \frac{35}{2\pi^{6}} b_{1} = 0.009321626752\ldots \: .
    \end{split}
\end{equation}
Thus, although the odd coupling derivatives of $F$ vanish
at the self-dual point, the displacement three-point
coefficient remains non-zero.
In particular, the two protected sectors make equal,
non-vanishing contributions to the displacement
three-point coefficient at the self-dual point.

\subsection{Displacement correlators in the large-flavour limit}
\label{sec:largeflavour}

We can obtain independent checks of our results for both the two and three-point functions of the displacement operator by considering a tractable limit in which the number $n$ of boundary hypermultiplets becomes large while their individual couplings to the bulk become weak. Specifically, we define
\begin{equation}
    u = \frac{nh}{8} \: ,
    \label{eq:largeflavor-u}
\end{equation}
and take $n \rightarrow \infty$ and $h \rightarrow 0$ with $u$ fixed.
In this limit, the collective effect of the boundary hypermultiplets on the bulk propagators remains finite, while the higher-order interactions between bulk fields induced by the boundary matter are suppressed. The leading displacement correlators can therefore be computed by Wick contractions using the modified bulk propagators.
Our approach follows the strategy employed in large-flavour calculations for non-supersymmetric boundary QED in \cite{DiPietro:2019hqe}, making use of the perturbative results for the bulk propagators and the displacement correlator formulas of \cite{Herzog:2018lqz}.

Let $\Psi$ collectively denote the canonically normalized bulk superfields, and let $H_{i}$ denote the $i$th boundary hypermultiplet.
In the superspace formulation of the theory (see \cite{Erdmenger:2002ex}), the boundary hypermultiplets couple independently to the bulk superfields, so that the action takes the form
\begin{equation}
    S_{\text{tot}}[\Psi, \{ H_{i} \}] = S_{\text{bulk}}[\Psi] + \sum_{i = 1}^{n} S_{\text{hyp}}[H_{i}, g_{\text{ref}} \Psi] \: .
\end{equation}
Defining the effective action $W$ of a single boundary hypermultiplet by
\begin{equation}
    e^{-W[g_{\text{ref}}\Psi]} = \int \mathcal{D} H \: e^{-S_{\text{hyp}}[H, g_{\text{ref}}\Psi]} \: ,
\end{equation}
the integrations over the boundary hypermultiplets factorize at fixed bulk superfields, giving
\begin{equation}
    S_{\text{eff}}[\Psi] = S_{\text{bulk}}[\Psi] + n W [g_{\text{ref}}\Psi] = S_{\text{bulk}}[\Psi] + \sum_{k \geq 1} n g_{\text{ref}}^{k} W_{k}[\Psi] \: ,
\end{equation}
where, in the second equality, we have expanded $W$ in powers of the bulk superfields and dropped a field-independent term.
Here, $W_{k}[\Psi]$ is homogeneous of degree $k$ in the bulk superfields. 
Since $g_{\text{ref}}^{2}=h/2=4u/n$ by definition, the coefficient of
each such term scales as
\begin{equation}
    n g_{\text{ref}}^k \sim n^{1-k/2} \: .
\end{equation}
The linear term vanishes in the conformally invariant vacuum (since it involves one-point functions of boundary operators integrated against the boundary limits of fields $\Psi$), the quadratic term remains finite, and all
higher-order terms are suppressed.
The leading effective theory for the bulk fields is therefore Gaussian, with a quadratic kernel determined by the one-loop boundary self-energies computed in \cite{Herzog:2018lqz}.
Repeated insertions of these self-energies must, however, be resummed in the large-flavour limit.

To determine the modified bulk propagators, we need the quadratic term $n g_{\text{ref}}^{2} W_{2}[\Psi]$ in the effective action.
Consider a single canonically normalized real bulk scalar $\varphi$ belonging to the $\sigma = +$ triplet, which obeys Neumann boundary conditions at $u=0$.
By R-symmetry, all three components of this triplet have identical quadratic effective actions, so it suffices to consider one component.
The quadratic effective action for this scalar consists of the usual bulk kinetic term and a boundary contribution of the form
\begin{equation}
    S_{\partial}^{(2)} = \frac{1}{2} \int \frac{d^{3} \bm p}{(2\pi)^{3}} \: \varphi(0, - \bm p) \Sigma(p) \varphi(0, \bm p) \: , \qquad p = |\bm p| \: .
\end{equation}
The one-loop calculation of \cite{Herzog:2018lqz} gives, in our conventions,
\begin{equation}
    \Sigma(p) = \frac{g_{\text{ref}}^{2} N_{f}}{8} p = up \: , \qquad N_{f} = 2n \: .
\end{equation}
While higher-order corrections to this quadratic term are
suppressed in the large-flavour limit, repeated insertions
of the leading self-energy must be resummed.

In the interior of the half-space, the bulk propagator satisfies the usual Green function equation
\begin{equation}
    \left( - \partial_{y}^{2} + p^{2} \right) G(\bm p; y, y') = \delta(y - y') \: .
\end{equation}
We may therefore write the propagator as the sum of the full-space Green function and a solution of the homogeneous equation, parametrized by a reflection coefficient $\Omega$,
\begin{equation}
    G_{\Omega}(\bm p ; y,y') = \frac{1}{2p} \left[e^{-p|y - y'|} + \Omega e^{-p(y + y')} \right] \: .
    \label{eq:mod_prop}
\end{equation}
The coefficient $\Omega$ is fixed by the boundary condition, with $\Omega = 1$ and $\Omega = -1$ corresponding to Neumann and Dirichlet boundary conditions, respectively. 
The quadratic boundary term modifies the Neumann condition to $\partial_{y} \varphi|_{y = 0} = \Sigma(p) \varphi|_{y = 0}$.
Applying this condition to the propagator gives
\begin{equation}
    p (1 - \Omega) = \Sigma(p) (1 + \Omega) \: ,
\end{equation}
and therefore
\begin{equation}
    \Omega = \frac{p - \Sigma(p)}{p + \Sigma(p)} = \frac{1-u}{1+u} + O(n^{-1}) \: .
    \label{eq:largeflavor-Omega}
\end{equation}
The collective effect of the boundary hypermultiplets is thus visible in the bulk propagator.

The quadratic effective action preserves the boundary supersymmetry, which relates the propagators of the remaining bulk fields (see section 3.4 of \cite{Herzog:2018lqz}). In particular, the two scalar triplets have reflection coefficients $\Omega$ and $-\Omega$, while the reflected contributions to the fermion and Maxwell propagators are controlled by the same parameter $\Omega$.
It therefore suffices to determine this single parameter in order to make use of the displacement correlator formulas of that reference.

\subsubsection*{Displacement correlators from Wick contractions}

\begin{table}[tbp]
    \centering
    \begin{tabular}{lcc}
        \toprule
        Field & $\pi^{4} \cD$ & $\pi^{6} \cDDD$ \\
        \midrule
        Real scalar
        & $(1 + \Omega^{2})/4$
        & $(8 - 3\Omega + 24\Omega^{2} - \Omega^{3})/36$ \\
        Majorana
        & $3(1 + \Omega^{2})/4$
        & $5(1 + 3\Omega^{2})/8$ \\
        Maxwell
        & $3(1 + \Omega^{2})$
        & $2(1 + 3\Omega^{2})$ \\
        \bottomrule
    \end{tabular}
    \caption{Displacement two and three-point coefficients for Gaussian fields with reflection coefficient $\Omega$ entering their propagators. The expressions are taken from equations (3.35) through (3.40) of \cite{Herzog:2018lqz}, translated into our conventions.}
    \label{tab:imagecontractions}
\end{table}

Since the leading theory is Gaussian, we can calculate both the displacement two and three-point functions by Wick
contractions of the normal-normal component of the bulk stress tensor.
The relevant contraction formulas were obtained in \cite{Herzog:2018lqz}, and are reproduced in table \ref{tab:imagecontractions}. 
Summing the contributions of six real scalars, four Majorana fermions and one Maxwell field, we obtain
\begin{equation}
    \begin{split}
        \cD & = \frac{1 + \Omega^{2}}{\pi^{4}} \left( \frac{6}{4} + \frac{4 \times 3}{4} + 3 \right) + O(n^{-1}) \\
        & = \frac{15}{2\pi^{4}}(1 + \Omega^{2}) + O(n^{-1}) \: .
    \end{split}
    \label{eq:largeflavorCD}
\end{equation}
For the three-point function, the terms odd in $\Omega$ cancel between the two scalar triplets, giving
\begin{equation}
    \begin{split}
        \cDDD & = \frac{1}{\pi^{6}} \left[ \frac{6}{36}(8 + 24 \Omega^{2}) + \left( \frac{4 \times 5}{8} + 2 \right) (1 + 3 \Omega^{2}) \right] + O(n^{-1}) \\
        & = \frac{35}{6\pi^{6}}(1 + 3\Omega^{2}) + O(n^{-1}) \: .
    \end{split}
    \label{eq:largecubic}
\end{equation}
The corresponding boundary Weyl anomaly coefficients are
\begin{equation}
    b_{1} = \frac{1}{3} + \Omega^{2} + O(n^{-1}) \: , \qquad
    b_{2} = 1 + \Omega^{2} + O(n^{-1}) \: .
\end{equation}
In particular,
\begin{equation}
    b_{1} - b_{2} = - \frac{2}{3} + O(n^{-1}) \: ,
\end{equation}
in agreement with \eqref{eq:b1_DDDidentity} for $c=1/4$.

These results were obtained directly from the boundary-modified bulk propagators and the stress tensor, without using supersymmetric localization or either of the identities \eqref{eq:mainagain} and \eqref{eq:b1_DDDidentity}. Since the large-flavour calculation resums the leading power of $n$ at each order in $h$, comparison with the localization results provides a check of both identities beyond ordinary one-loop perturbation theory.

\subsubsection*{Displacement correlators from localization}

We now compare both displacement coefficients with the predictions obtained from the boundary free energy.
In the large-flavour limit, the integral $I_{n}(\beta)$ from \eqref{eq:In} is dominated by $a = O(n^{-1/2})$.
Expanding $\log(2\cosh\pi a)$ to quadratic order gives
\begin{equation}
    I_{n}(\beta) = 2^{-n} \sqrt{\frac{\pi}{\beta + \frac{n\pi^{2}}{2}}} \left(1 + O(n^{-1}) \right) \: .
\end{equation}
Using $F = - \log I_{n} - \frac{1}{4} \log \beta + \text{const}$ and $\beta = 4\pi^{2}/h$, we obtain
\begin{equation}
    F = F_{0} - \frac{s}{4} + \frac{1}{2} \log(1 + u) + O(n^{-1}) \: ,
    \label{eq:largeflavorF}
\end{equation}
where $F_{0}$ is independent of $h$.
Coupling derivatives should be taken at fixed $n$ before taking the large-flavour limit; since $\partial_{s} u = u$, this gives
\begin{equation}
    F'' = \frac{u}{2(1 + u)^{2}} + O(n^{-1}) \: .
\end{equation}

Applying our two and three-point identities with $c=1/4$, we find
\begin{equation}
    \begin{split}
        \cD & = \frac{60}{\pi^{4}} \left(\frac{1}{4} - \frac{u}{2(1 + u)^{2}} \right) + O(n^{-1}) \\
        & = \frac{15}{2\pi^{4}} \left[1 + \left(\frac{1-u}{1+u}\right)^{2} \right] + O(n^{-1}) \: , \\
        \cDDD & = \frac{70}{3\pi^{6}} - \frac{70u}{\pi^{6}(1 + u)^{2}} + O(n^{-1}) \\
        & = \frac{35}{6\pi^{6}} \left[1 + 3\left(\frac{1-u}{1+u}\right)^{2} \right] + O(n^{-1}) \: .
    \end{split}
    \label{eq:largeflavor-match}
\end{equation}
Using \eqref{eq:largeflavor-Omega}, these agree precisely with the independent results \eqref{eq:largeflavorCD} and \eqref{eq:largecubic}, respectively.

The agreement holds for arbitrary fixed $u$ at leading order in $1/n$, providing a check of both displacement identities beyond the one-loop approximation.
Expanding at small $u$ reproduces the terms proportional to $nh$ and $n^{2} h^{2}$ in the weak-coupling expansions of the boundary anomaly coefficients.

\section{Holographic displacement correlators}
\label{sec:holography}

Having tested our displacement identities using field theory calculations, we now turn to holography as a complementary approach. We will compute the displacement two-point coefficient in two independent ways: first from the coupling dependence of the holographic boundary free energy, and then directly from the response of the dual geometry to a deformation of the field theory boundary. For concreteness, we consider solutions involving one stack of D5-branes and one stack of NS5-branes.

\subsection{Brane construction and supergravity solutions} \label{sec:holographic-background}

The half-BPS boundaries of four-dimensional $\mathcal{N} = 4$ SYM have a useful realization in type IIB string theory \cite{Gaiotto:2008sa, Gaiotto:2008ak}.
In flat ten-dimensional space, consider $N$ semi-infinite D3-branes along the $0123$ directions, ending on D5-branes along the $012456$ directions and/or NS5-branes along the $012789$ directions, with additional D3-branes stretching between the five-branes. The decoupled low-energy theory on the semi-infinite D3-branes is $U(N)$ SYM on a half-space, while the configuration of five-branes and finite D3-brane segments determines its boundary condition, including possible three-dimensional boundary degrees of freedom.

The discrete data characterizing such configurations consists of the numbers of D5-branes and NS5-branes and their \emph{linking numbers}; see e.g. \cite{Raamsdonk:2020tin} for an explanation.
Roughly, a linking number measures the net D3-brane charge associated with a given five-brane.
More precisely, it includes a shift due to five-branes of the opposite type, so that it remains invariant under Hanany-Witten rearrangements, in which moving a D5 past an NS5 creates or annihilates a D3 segment \cite{Hanany:1996ie}.
In the conventions of \cite{Raamsdonk:2020tin}, letting $\tilde{L}_{A}$ and $K_{B}$ denote the linking numbers associated with stack $A$ of $N_{\text{D5}}^{(A)}$ coincident D5-branes and stack $B$ of $N_{\text{NS5}}^{(B)}$ coincident NS5-branes, one has
\begin{equation}
    N = \sum_{A} N_{\text{D5}}^{(A)} \tilde{L}_{A} + \sum_{B} N_{\text{NS5}}^{(B)} \: K_{B} \: .
\label{eq:brane-linking-rank}
\end{equation}
It is sometimes convenient to use $L_{A} = \tilde{L}_{A} + N_{\text{NS5}}$ instead of $\tilde{L}_{A}$, where $N_{\text{NS5}} = \sum_{B} N_{\text{NS5}}^{(B)}$ is the total number of NS5-branes. S-duality exchanges $\{ L_{A} \}_{A}$ and $\{ K_{B} \}_{B}$, along with the corresponding multiplicities $\{ N_{\text{D5}}^{(A)} \}_{A}$ and $\{ N_{\text{NS5}}^{(B)} \}_{B}$.

In the supergravity regime, the theories of interest admit dual type IIB geometries constructed from two real harmonic functions $h_{1}, h_{2}$ on a Riemann surface $\Sigma$ \cite{DHoker:2007zhm, DHoker:2007hhe, Aharony:2011yc, Assel:2011xz}.
Their ten-dimensional Einstein-frame metric is a
warped product
\begin{equation}
    ds_{10}^{2} = f_{4}^{2} ds_{\text{AdS}_{4}}^{2} + f_{1}^{2} ds_{S_{1}^{2}}^{2} + f_{2}^{2} ds_{S_{2}^{2}}^{2} + 4 \rho^{2} dw d\bar{w} \: ,
\label{eq:brane-warped-metric}
\end{equation}
where the warp factors $f_{1}, f_{2}, f_{4}, \rho$, the dilaton, and fluxes are all determined
by $h_{1}, h_{2}$. 
The metrics on AdS$_{4}$ and the two two-spheres are taken to have unit radius.
It is convenient to choose $\Sigma$ to be the quadrant $\{w=X+iY : X,Y\geq0\}$ of the complex plane. On its two axes, one of the two two-spheres shrinks smoothly, except at isolated logarithmic singularities of the harmonic functions. A singularity of $h_{1}$ at $w = l$ produces a D5-brane throat, while one of $h_{2}$ at $w = ik$ produces an NS5-brane throat.
The limit $|w| \rightarrow \infty$ approaches the conformal boundary of the asymptotically $\text{AdS}_{5} \times S^{5}$ region.

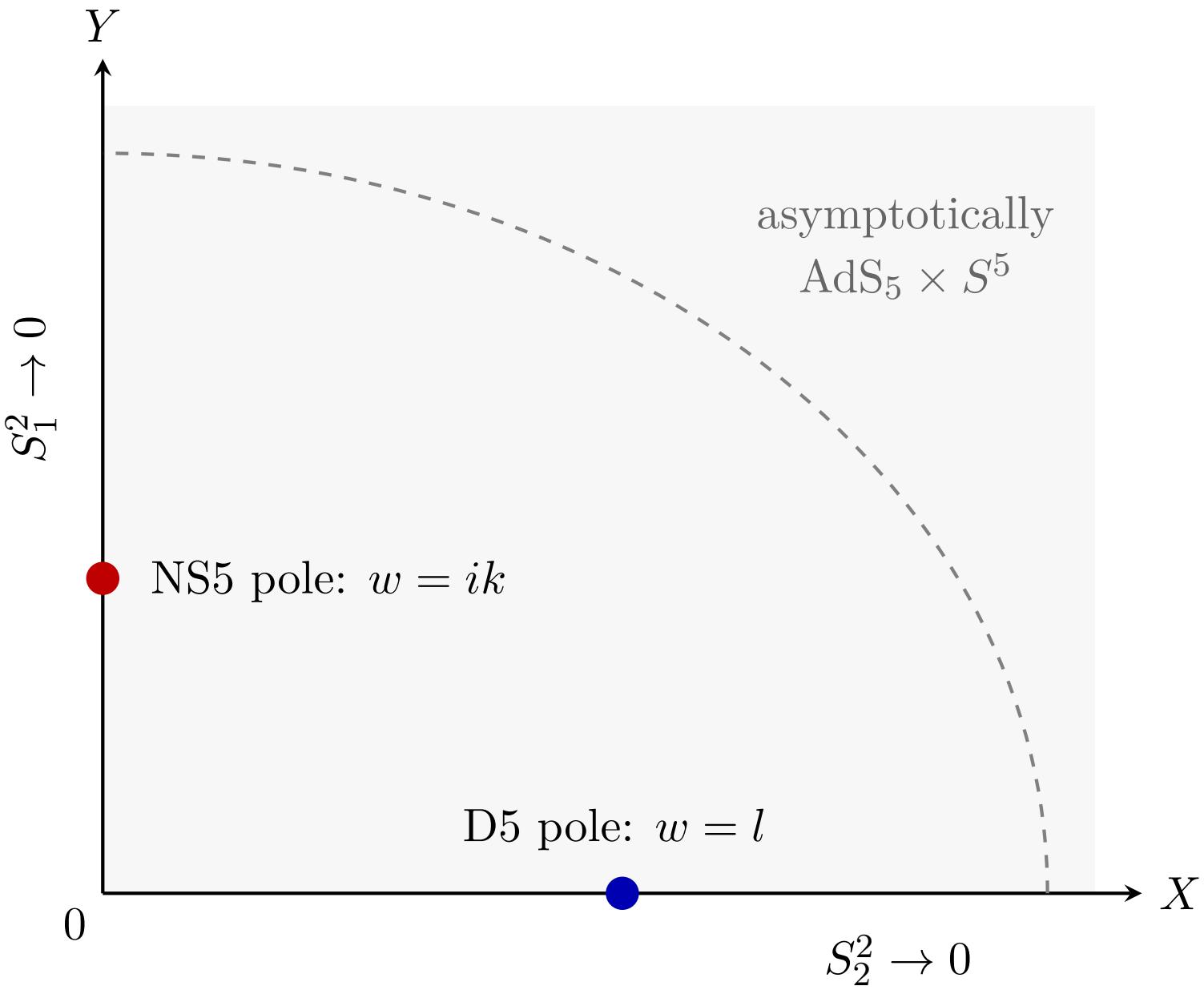
\begin{figure}[ht!]
\centering
\begin{tikzpicture}[scale=1.3,>=stealth]
  \fill[black!3] (0,0) rectangle (6.3,5.0);
  \draw[->,thick] (0,0) -- (6.6,0)
    node[right] {$X$};
  \draw[->,thick] (0,0) -- (0,5.3)
    node[above] {$Y$};
  \node[anchor=north east] at (0,0) {$0$};
  \node[align=center, gray!80!black] at (5.10,4.10) {asymptotically \\$\text{AdS}_{5} \times S^{5}$};

  \draw[gray,dashed,thick]
  (6.0,0) arc[start angle=0,end angle=90,
              x radius=6.0cm,y radius=4.7cm];

  \fill[blue!70!black] (3.3,0) circle (3pt);
  \node[anchor=south,align=center] at (3.3,0.17)
    {D5 pole: $w=l$
    };

  \fill[red!75!black] (0,2.0) circle (3pt);
  \node[anchor=west,align=left] at (0.20,1.98)
    {NS5 pole: $w=ik$
    };

  \node[anchor=north] at (5.05,-0.16)
    {$S_{2}^{2} \rightarrow 0$};
  \node[rotate=90,anchor=south] at (-0.19,3.20)
    {$S_{1}^{2} \rightarrow 0$};
\end{tikzpicture}
\caption{Auxiliary Riemann surface $\Sigma$ for one D5 stack and one NS5 stack. The logarithmic singularities of $h_{1}, h_{2}$ correspond to five-brane throats. The locations of the singularities are related to the integer linking numbers $\tilde{L} , K$.}
\label{fig:one-d5-one-ns5}
\end{figure}

In detail, the general solution may be expressed in terms of harmonic functions
\begin{equation} \label{eq:gensolh1h2}
    \begin{split}
        h_{1} & = \frac{\pi \ell_{s}^{2}}{2} \frac{X}{\sqrt{g}} + \frac{\ell_{s}^{2}}{4} \sum_{A} \frac{c_{A}}{\sqrt{g}} \ln \left( \frac{(X+l_{A})^{2} + Y^{2}}{(X-l_{A})^{2} + Y^{2}} \right) \: , \\
        h_{2} & = \frac{\pi \ell_{s}^{2}}{2} \sqrt{g} \: Y + \frac{\ell_{s}^{2}}{4} \sum_{A} \sqrt{g} d_{A} \ln \left( \frac{X^{2} + (Y + k_{A})^{2}}{X^{2} + (Y - k_{A})^{2}} \right) \: .
    \end{split}
\end{equation}
Here, $\ell_{s}$ is the string length and $g$ is the asymptotic string coupling, identified with $g_{\text{YM}}^{2}/(4\pi)$ in accordance with \eqref{eq:couplings}. 
The coefficients $c_{A}, d_{A}$ are simply related to the number of units of five-brane flux associated with the given throat, via
\begin{equation} \label{eq:five-brane_charges}
    N_{\text{D5}}^{(A)} = \frac{c_{A}}{\sqrt{g}} \: , \qquad 
    N_{\text{NS5}}^{(A)} = \sqrt{g} d_{A} \: .
\end{equation}
On the other hand, the D3-brane fluxes constrain
the positions of the poles, fixed by $\{l_{A}\}_{A}, \{k_{A}\}_{A}$.
Specifically, the relation between the linking numbers and these positions is
\begin{equation}
    \begin{split}
        L_{A} & = \sqrt{g} l_{A} + \frac{2}{\pi} \sum_{B} N_{\text{NS5}}^{(B)} \tan^{-1}(l_{A}/  k_{B}) \: , \\
        K_{B} & = \frac{k_{B}}{\sqrt{g}} + \frac{2}{\pi} \sum_{A} N_{\text{D5}}^{(A)} \tan^{-1}(k_{B} / l_{A}) \: .
    \end{split}
\end{equation} 
In particular, the pole positions are fixed once the integer data and $g$ have been specified. 
With these relations, one obtains the equality
\begin{equation}
    N = \sum_{A} c_{A} l_{A} + \sum_{B} d_{B} k_{B} \: .
\end{equation}
As mentioned above, we will consider the case with one D5-brane stack and one NS5-brane stack in the remainder of this section.

\subsection{Displacement coefficient from boundary \texorpdfstring{$F$}{}}

We will first use the computation of the holographic boundary free energy in \cite{Raamsdonk:2020tin} to predict the displacement two-point coefficient via \eqref{eq:mainagain}. 
For the case with a single D5-brane stack and a single NS5-brane stack, the solution is specified by integers $(N_{\text{D5}}, N_{\text{NS5}}, \tilde{L}, K)$ with $N = N_{\text{D5}} \tilde{L} + N_{\text{NS5}} K$. While this data is fixed in our calculation, the positions $l, k$ of the poles of the harmonic functions depend on the coupling $g$ through the charge relations
\begin{equation} \label{eq:LlKk}
    L = \sqrt{g} l + \frac{2}{\pi} N_{\text{NS5}} \tan^{-1}(l/k) \: , \qquad K = \frac{k}{\sqrt{g}} + \frac{2}{\pi} N_{\text{D5}} \tan^{-1}(k/l) \: .
\end{equation}
In particular, since the general expression for boundary $F$ in \cite{Raamsdonk:2020tin} is given in terms of $(c, d, l, k)$, it will be useful to find the derivatives of these quantities with respect to $s = \log (4 \pi g)$ at fixed integer charges.\footnote{In this subsection, $c$ and $d$ denote the supergravity parameters appearing in \eqref{eq:five-brane_charges}. To avoid confusion, we denote the bulk central charge by $c_{\text{bulk}} = N^{2}/4$.} We have by \eqref{eq:five-brane_charges} the derivatives
\begin{equation}
    c' = \frac{c}{2} \: , \qquad d' = - \frac{d}{2} \: ,
\end{equation}
where a prime denotes differentiation with respect to $s$. 
Moreover, by taking a derivative of \eqref{eq:LlKk} with respect to $s$, 
and then solving for $l', k'$, we obtain
\begin{equation}
    l' = - \frac{l}{2} \left( \frac{R + \Delta}{\mathcal{N}} \right) \: , \qquad k' = \frac{k}{2} \left( \frac{R - \Delta}{\mathcal{N}} \right) \: ,
\end{equation}
where we let 
\begin{equation}
    R = l^{2} + k^{2} \: , \qquad \Delta = \frac{2}{\pi}(cl - dk) \: , \qquad \mathcal{N} = R + \frac{2}{\pi} N \: .
\end{equation}
It will be convenient to note that
\begin{equation}
        \mathcal{N} ' = R ' = \frac{R}{\mathcal{N}} \left( -l^{2} + k^{2} - \Delta \right) \: , \qquad
        \Delta ' = \frac{8 cdlk}{\pi^{2} \mathcal{N}} \: .
\end{equation}

The full expression for $F_{\partial}$ is provided in equation (4.19) of \cite{Raamsdonk:2020tin}. At fixed $N$, its coupling dependence enters entirely through the parameters $(c, d, l, k)$. It involves the single-valued functions
\begin{equation}
    \begin{split}
        D(z) & \equiv \text{Im} \left[ \text{Li}_{2}(z) \right] + \text{arg}(1-z) \log |z| \: , \\
        \mathcal{L}(z) & \equiv \text{Re} \left[ \text{Li}_{3}(z) - \log|z| \text{Li}_{2}(z) + \frac{1}{3} \log^{2}|z| \text{Li}_{1}(z) \right] \: .
    \end{split}
\end{equation}
For our purposes, it will be sufficient to note that the specific functions of a real parameter
\begin{equation}
    \begin{split}
        D_{1}(\Theta) & = D \left( \frac{1 - i \tan \Theta}{2} \right) \: , \\ 
        D_{2}(\Theta) & = D \left( \frac{1 - i \cot \Theta}{2} \right) \: , \\
        G(\Theta) & = \mathcal{L}(e^{-4 i \Theta}) + \mathcal{L}\left( \frac{1 + i \cot 2 \Theta}{2} \right) - \zeta(3) \: ,
    \end{split}
\end{equation}
have derivatives
\begin{equation}
    \frac{d D_{1}}{d \Theta} = - \log(4 \cos^{2} \Theta) \: , \quad
    \frac{d D_{2}}{d \Theta} = \log(4 \sin^{2} \Theta) \: , \quad
    \frac{dG}{d \Theta} = - 4 \left( D_{1}(\Theta) - D_{2}(\Theta) \right) \: .
\end{equation}
The expression for $F_{\partial}$ has terms proportional to $c, d, c^{2}, d^{2}, cd, c^{2} d, c d^{2}$, and $c^{2} d^{2}$; we can treat these one at a time. It will in fact be convenient to evaluate the first derivatives individually, then combine them before taking the second derivative, since the first derivative enjoys significant cancellations. 

\paragraph{Linear terms:} 
The linear terms are
\begin{equation}
    F_{\partial}^{\text{linear}} = - \frac{\pi}{12} c l^{3} - \frac{\pi}{12} d k^{3} \: .
\end{equation}
Thus, the first derivative is
\begin{equation}
    \begin{split}
        \frac{d}{ds} F_{\partial}^{\text{linear}} & = \frac{\pi cl^{3}}{8} \left[ \frac{1}{\mathcal{N}} \left( R + \Delta \right) - \frac{1}{3}  \right] - \frac{\pi dk^{3}}{8} \left[ \frac{1}{\mathcal{N}} \left( R - \Delta \right) - \frac{1}{3}\right] \\
        & = \frac{\pi}{12} (cl^{3} - dk^{3}) -
        \frac{cdlk}{2 \mathcal{N}}(l^{2} - k^{2}) \: .
    \end{split}
\end{equation}

\paragraph{Quadratic terms:} 
The quadratic terms are
\begin{equation}
    F_{\partial}^{\text{quadratic}} = - \frac{1}{4} c^{2} l^{2} \ln(4 l^{2}) - \frac{1}{4} d^{2} k^{2} \ln(4 k^{2}) - \frac{1}{2} cdlk \ln(l^{2} + k^{2}) \: .
\end{equation}
The first derivative is therefore
\begin{multline}
    \frac{d}{ds} F_{\partial}^{\text{quadratic}} = - \frac{c^{2}d l^{2}k}{ \pi \mathcal{N}} \ln(4l^{2}) + \frac{c^{2} l^{2}}{4 \mathcal{N}} (R + \Delta) \\
    + \frac{c d^{2} l k^{2}}{\pi \mathcal{N}} \ln(4k^{2}) - \frac{d^{2} k^{2}}{4 \mathcal{N}}(R - \Delta) \\
    + \frac{cd lk \Delta}{2 \mathcal{N}} \ln(R) - \frac{cdlk}{2 \mathcal{N}} (-l^{2} + k^{2} - \Delta) \: .
\end{multline}

\paragraph{Cubic terms:}
The cubic terms are 
\begin{equation}
    F_{\partial}^{\text{cubic}} = - \frac{c^{2} d l}{\pi} D \left( \frac{l - i k}{2l} \right) - \frac{c d^{2} k}{\pi} D \left( \frac{k - i l}{2k} \right) \: .
\end{equation}
Thus, defining $\Theta = \tan^{-1}(k/l)$, and observing that 
\begin{equation}
    \Theta' = \frac{g}{l^{2} + k^{2}} \left( l \frac{dk}{dg} - k \frac{dl}{dg} \right) = \frac{lk}{\mathcal{N}}  \: ,
\end{equation}
we obtain
\begin{equation}
    \begin{split}
        \frac{d}{ds} D \left( \frac{l - i k}{2l} \right) & = \frac{d \Theta}{ds} \frac{d D_{1}}{d \Theta} = - \frac{lk}{\mathcal{N}} \log \left( \frac{4 l^{2}}{l^{2} + k^{2}} \right) \\
        \frac{d}{ds} D \left( \frac{k - i l}{2k} \right) & = \frac{d \Theta}{ds} \frac{d D_{2}}{d \Theta} = \frac{lk}{\mathcal{N}} \log \left( \frac{4 k^{2}}{l^{2} + k^{2}} \right) \: .
    \end{split}
\end{equation}
We therefore have first derivative
\begin{multline}
    \frac{d}{ds} F_{\partial}^{\text{cubic}} = \frac{c d l k}{\pi \mathcal{N}} \Bigg[ cl \log \left( \frac{4l^{2}}{l^{2} + k^{2}} \right) - \frac{2 c d}{\pi} D \left( \frac{l - i k}{2l} \right) 
    \\
    + \frac{2c d}{\pi} D \left( \frac{k - i l}{2k} \right) - d k \log \left( \frac{4 k^{2}}{l^{2} + k^{2}} \right) \Bigg] \: .
\end{multline}

\paragraph{Quartic terms:}
The quartic terms are
\begin{equation}
    F_{\partial}^{\text{quartic}} = - \frac{c^{2} d^{2}}{2 \pi^{2}} \left[ \mathcal{L} \left( \frac{(k+il)^{2}}{(k-il)^{2}} \right) + \mathcal{L} \left( \frac{(k+il)^{2}}{4 i k l} \right) - \zeta(3) \right] \: .
\end{equation}
Continuing to denote $\Theta = \tan^{-1}(k/l)$, we have that the quantity in brackets is precisely $G(\Theta)$, and therefore
\begin{equation}
    \frac{d}{ds} F_{\partial}^{\text{quartic}} = \frac{2 c^{2} d^{2}}{ \pi^{2}} \frac{lk}{\mathcal{N}} \left[ D \left( \frac{l-ik}{2l} \right) - D \left( \frac{k-il}{2k} \right) \right] \: .
\end{equation}

\paragraph{Full derivative:}
Combining the above contributions, the terms involving logarithms and dilogarithms cancel separately. Using the charge relation $N = cl + dk$, the remaining algebraic terms simplify to
\begin{equation}
    F_{\partial} ' = \frac{\pi}{12} (cl^{3} - dk^{3}) + \frac{\pi N \Delta}{8} \: ,
\end{equation}
and therefore the second derivative
\begin{equation}
    F_{\partial} '' = - \frac{\pi}{12} \left( c l^{3} + dk^{3} \right) + \frac{cdlk}{2} \: .
\end{equation}

We can now apply the displacement identity \eqref{eq:mainagain}, using the bulk central charge $c_{\text{bulk}} = N^{2}/4$ and the charge relation $N = cl + dk$, to obtain the prediction
\begin{equation}
    \boxed{ \cD^{\text{IIB}} = \frac{15}{\pi^{4}} \left[ c^{2} l^{2} + d^{2} k^{2} + \frac{\pi}{3} \left( c l^{3} + dk^{3} \right) \right]} \: .
\label{eq:CDcl}
\end{equation}
The corresponding protected bulk-boundary coupling norms,
obtained from \eqref{eq:rhos}, are
\begin{equation}
    \begin{split}
        \rho_{+}^{\text{IIB}} & = 2 - \frac{2}{c_{\text{bulk}}} (F'' + F') 
        = \frac{4 dk^{2}}{N^{2}} \left( d + \frac{\pi}{3} k \right) \: , \\
        \rho_{-}^{\text{IIB}} & = 2 - \frac{2}{c_{\text{bulk}}} (F'' - F') 
        = \frac{4 c l^{2}}{N^{2}} \left( c + \frac{\pi}{3} l \right) \: .
    \end{split}
\label{eq:rhocl}
\end{equation}
Both are manifestly positive when both five-brane stacks are present.
This contrasts with the pure D5 and NS5 examples of section \ref{sec:examples}, in which one of the two norms vanished. 
As a consistency check, we note that S-duality acts on our data as
\begin{equation}
    (c, d, l, k, g) \longleftrightarrow (d, c, k, l, g^{-1}) \: ,
\label{eq:holographic-S-duality}
\end{equation}
and consequently exchanges $\rho_{+}^{\text{IIB}}$ and $\rho_-^{\text{IIB}}$ while leaving \eqref{eq:CDcl} invariant.

We emphasize that the input in this subsection is the classical supergravity expression for the boundary free energy, rather than an exact finite-rank localization result. The superscript ``$\text{IIB}$'' indicates that these results are obtained within the supergravity approximation, whose regime of validity is discussed in section 4.3 of \cite{Raamsdonk:2020tin}.

\subsection{Displacement coefficient from a shape deformation}
\label{sec:holographic-shape}

We now calculate the displacement two-point coefficient directly in supergravity, without using coupling derivatives of the boundary free energy.
The displacement operator measures the response to a small normal deformation of the field theory boundary, $y = \epsilon f(\bm x)$.
Holographically, such a deformation can be implemented by changing the boundary conditions for the bulk metric.
Our strategy will be to determine the corresponding linearized ten-dimensional supergravity solution, extract the induced stress tensor one-point function by holographic renormalization, and use the displacement Ward identity to determine $\cD$.

\subsubsection*{Boundary deformation and stress tensor response}

To motivate the calculation, let us first describe how the displacement coefficient can be extracted from the stress tensor response.
Starting with the field theory on the half-space with coordinates $(y, \bm x)$, flat metric $\eta$, and boundary $\mathcal{N}_{0}$, we consider a normal deformation of the boundary to a surface $\mathcal{N}_{\epsilon}$.
We choose the deformation $y = \epsilon f(\bm x)$ with
\begin{equation}
    f(\bm x) = \frac{1}{2} \bar{K}_{ab} x^{a} x^{b} \: , \qquad \delta^{ab} \bar{K}_{ab} = 0 \: ,
\end{equation}
so that the boundary has constant, traceless extrinsic curvature $\epsilon \bar{K}_{ab}$ at linear order, in the sign convention of \eqref{eq:Gaussian_coords}.
For such a deformation, at a finite distance $y > 0$ from the boundary, the displacement Ward identity gives (see e.g. \cite{Miao:2018dvm})
\begin{equation}
    \delta_{f} \langle T_{ab} (y,\bm x) \rangle_{B} \equiv
    \frac{d}{d\epsilon} \langle T_{ab}(y,\bm x) \rangle_{B,\eta,\mathcal{N}_{\epsilon}} \Big|_{\epsilon = 0}
    = -\frac{\pi^{2}}{120} \cD \frac{\bar K_{ab}}{y^{3}} \: ,
    \label{eq:shape-ward}
\end{equation}
where $B$ denotes the given boundary condition.
Thus, calculating a single off-diagonal component of the induced
stress tensor is sufficient to determine $\cD$.

For the holographic calculation, it will be convenient to work in coordinates where the boundary is at a fixed coordinate position but the metric is modified, rather than vice versa.
Choosing Gaussian normal coordinates $(s,\bm v)$ centred on the deformed boundary, we may write the flat metric as
\begin{equation}
    ds_{\text{flat}}^{2} = ds^{2} + (\delta_{ab} - 2s \epsilon \bar{K}_{ab}) dv^{a} dv^{b} + O(\epsilon^{2}) \: .
    \label{eq:Gaussian_coords}
\end{equation}
We denote this metric by $\eta_{\epsilon}$.
In these coordinates, the boundary is located at $s = 0$ for all values of $\epsilon$.

Let $F_{\epsilon}$ denote the map from coordinates $(s, \bm v)$ to $(y, \bm x)$, so that $\eta_{\epsilon} = F_{\epsilon}^{*} \eta$.
Covariance of the stress tensor implies
\begin{equation}
    \langle T_{ab}(s,\bm v) \rangle_{B,\eta_{\epsilon},\mathcal{N}_{0}}
    = \left[ F_{\epsilon}^{*} \langle T \rangle_{B,\eta,\mathcal{N}_{\epsilon}} \right]_{ab}(s, \bm v) \: .
\end{equation}
Differentiating with respect to $\epsilon$, we obtain
\begin{equation}
    \frac{d}{d\epsilon} \langle T \rangle_{B,\eta_{\epsilon},\mathcal{N}_{0}} \Big|_{\epsilon=0}
    = \frac{d}{d\epsilon} \langle T \rangle_{B,\eta,\mathcal{N}_{\epsilon}} \Big|_{\epsilon=0} + \mathcal{L}_{\xi} \langle T\rangle_{B,\eta,\mathcal{N}_{0}} \: ,
\end{equation}
where $\mathcal{L}_{\xi}$ is the Lie derivative with respect to $\xi = \partial_{\epsilon} F_{\epsilon} |_{\epsilon = 0}$.
The second term vanishes away from the boundary, since the stress tensor one-point function in the planar BCFT vacuum vanishes.
Consequently, the shape response in \eqref{eq:shape-ward} can be obtained by computing the stress tensor response to the metric deformation in \eqref{eq:Gaussian_coords}, with the boundary held fixed at $s = 0$.

\subsubsection*{Linearized bulk equations and their solution}

We would first like to determine the ten-dimensional metric perturbation induced by the boundary shape deformation.
Let $(u, \bm v)$ denote coordinates on the unit-radius AdS$_{4}$ factor, with metric
\begin{equation}
    ds_{\text{AdS}_{4}}^{2} = \frac{du^{2} + \delta_{ab} dv^{a} dv^{b}}{u^{2}} \: .
\end{equation}
As we approach the asymptotic AdS$_{5}$ boundary, the flat conformal frame of the BCFT is obtained by multiplying this metric by $u^{2}$, and the coordinate $u$ reduces to the field theory coordinate $s$.

Writing $\delta G_{MN} = \partial_{\epsilon} G_{MN} |_{\epsilon  =0}$ for the linearized ten-dimensional metric perturbation, the boundary metric in \eqref{eq:Gaussian_coords} should agree with
\begin{equation}
    g_{(0) \mu \nu} = \lim_{r \rightarrow \infty} \frac{u^{2}}{f_{4}^{2}} \left( G_{\mu \nu}^{(0)} + \epsilon \delta G_{\mu \nu} + O(\epsilon^{2}) \right) \: ,
\end{equation}
where $r = \sqrt{X^{2} + Y^{2}}$ is the radial coordinate on $\Sigma$, and therefore requires
\begin{equation}
    H_{ab} \equiv \lim_{r \rightarrow \infty} \frac{\delta G_{ab}}{f_{4}^{2}} = - \frac{2 \bar{K}_{ab}}{u} \: , \qquad
    H_{u\mu} \equiv \lim_{r \rightarrow \infty} \frac{\delta G_{u\mu}}{f_{4}^{2}} = 0 \: .
\end{equation}
Since $\bar{K}_{ab}$ is constant and traceless, $H_{\mu \nu}$ is transverse and traceless with respect to the AdS$_{4}$ metric.
We therefore consider an ansatz of the form
\begin{equation}
    \delta G_{\mu\nu} = f_{4}^{2}(X,Y) H_{\mu\nu}(u) \psi(X,Y) \: , \qquad
    \lim_{r \rightarrow \infty} \psi = 1 \: .
    \label{eq:limpsi}
\end{equation}

As shown in \cite{Bachas:2011xa}, transverse traceless spin-two perturbations of this form decouple from the other supergravity fields at linear order.
The linearized equations reduce to
\begin{equation}
    \begin{split}
        (\nabla^{2} + 2) H_{\mu\nu} & = m_{2}^{2} H_{\mu\nu} \: , \\
        \frac{2h_{1}h_{2}}{W} \partial_{w} \partial_{\bar{w}}(h_{1} h_{2} \psi) & = (m_{2}^{2} + 2) h_{1} h_{2} \psi \: ,
    \end{split}
\end{equation}
where $m_{2}^{2}$ is a separation of variables constant and $W = \partial_{w} h_{1} \partial_{\bar{w}} h_{2} + \partial_{w} h_{2} \partial_{\bar{w}} h_{1}$.
For the particular perturbation $H_{\mu\nu}$ considered here, one finds $\nabla^{2} H_{\mu\nu} = - 4 H_{\mu\nu}$, so that $m_{2}^{2} = -2$ (see also \cite{Izumi:2022opi}).
The remaining equation therefore simply requires that $U = h_{1} h_{2} \psi$ be harmonic on $\Sigma$.

The harmonic solution satisfying the required boundary and regularity conditions is
\begin{equation}
    U(X,Y) = \frac{\pi^{2} \ell_{s}^{4}}{4} XY \: , \qquad
    \psi(X,Y) = \frac{\pi^{2} \ell_{s}^{4} XY}{4h_{1}h_{2}} \: .
    \label{eq:sol_psi}
\end{equation}
Indeed, from the general solution in \eqref{eq:gensolh1h2}, the asymptotic behaviour of the harmonic functions is
\begin{equation}
    h_{1} h_{2} = \frac{\pi^{2} \ell_{s}^{4}}{4} XY \left[ 1 + O(r^{-2}) \right] \: ,
\end{equation}
so that $\psi \rightarrow 1$ as required.
Moreover, $\psi$ is smooth at regular points of the axes in $\Sigma$ where the internal spheres degenerate, remains finite at the origin, and tends to zero at the five-brane poles, introducing no additional singular source there.
The detailed regularity checks are given in appendix \ref{app:hol-regularity}.

\subsubsection*{Holographic extraction of the displacement coefficient}

Having obtained the ten-dimensional metric perturbation, we must extract the stress tensor one-point function from the five-dimensional Einstein metric in Fefferman-Graham coordinates adapted to $\eta_{\epsilon}$.
We first establish which coefficients of the reduced metric determine the shape response, then show how to obtain them without performing the full non-linear Kaluza-Klein reduction.

In the flat conformal frame, we write the five-dimensional metric as
\begin{equation}
    ds_{5}^{2} = \frac{\lads^{2}}{z^{2}} \left[ dz^{2} + g_{ij}(z,s,\bm v) dx^{i} dx^{j} \right] \: , \qquad x^{i} = (s,\bm v) \: ,
\end{equation}
where the near-boundary expansion takes the form
\begin{equation}
    g_{ij} = g_{(0)ij} + z^{2} g_{(2)ij} + z^{4} g_{(4)ij} + z^{4} \log(z^{2}) h_{(4)ij} + \ldots \: , \qquad
    g_{(0)ij} = (\eta_{\epsilon})_{ij} \: .
\end{equation}
The holographic stress tensor is obtained from the renormalized on-shell action according to
\begin{equation}
    \langle T_{ij} \rangle_{B,g_{(0)}} = \frac{2}{\sqrt{\det g_{(0)}}} \frac{\delta S_{\text{ren}}}{\delta g_{(0)}^{ij}} \: , \qquad
    S_{\text{ren}} = \lim_{z_{c} \rightarrow 0} \left[ S_{\text{bulk}}^{\text{on-shell}} + S_{\text{GH}} + S_{\text{ct}} \right]_{z_{c}} \: .
    \label{eq:disp-action}
\end{equation}
In addition to $g_{(4)ij}$, the stress tensor can receive explicit matter contributions.
A mode dual to an operator of dimension $\Delta$ has normalizable fall-off $O(z^{\Delta})$ in the absence of a source.
Since the five-dimensional Einstein frame matter action starts at quadratic order in fluctuations about the AdS vacuum, explicit quadratic matter contributions to the stress tensor require
\begin{equation}
    \Delta_{1} + \Delta_{2} \leq 4 \: .
    \label{eq:Delta1Delta2}
\end{equation}
The lowest-dimension matter modes in the type IIB Kaluza-Klein spectrum on $S^{5}$ are the dimension-two scalars transforming in the $\mathbf{20}'$ of $SO(6)$, which contains a single singlet of the preserved $SO(3) \times SO(3)$ symmetry.
Thus, the only matter mode whose normalizable profile can contribute explicitly is the singlet scalar $\Phi$, dual to the dimension-two operator $\text{tr}(\varphi \cdot \varphi - \chi \cdot \chi)$ (where $\varphi, \chi$ are the scalar triplets).
We write its profile as $\Phi = z^{2} v_{\Phi} + \ldots$ in the following.

Since $g_{(0)} = \eta_{\epsilon}$ is flat at linear order in $\epsilon$ and the matter sources vanish, the curvature-dependent and source-dependent terms in the holographic stress tensor vanish away from the boundary.
In particular, equation (5.11) of \cite{Skenderis:2006uy} (see also \cite{Bianchi:2001kw}) reduces to
\begin{equation}
    \langle T_{ij} \rangle_{B,g_{(0)}} = \frac{\lads^{3}}{4\pi G_{5}} \left( g_{(4)ij} + \frac{1}{3} v_{\Phi}^{2} g_{(0)ij} \right) \: ,
    \label{eq:_Tij_g4_vg0}
\end{equation}
where we use the scalar normalization of that reference.
Upon raising the first index,
\begin{equation}
    \langle T^{i}{}_{j} \rangle_{B,g_{(0)}} = \frac{\lads^{3}}{4\pi G_{5}} \left( g_{(0)}^{ik} g_{(4)kj} + \frac{1}{3} v_{\Phi}^{2} \delta^{i}{}_{j} \right) \: ,
    \label{eq:_Tij_g4_vg0_ud}
\end{equation}
the explicit scalar contribution vanishes for an off-diagonal component.
Moreover, because the planar BCFT stress tensor vanishes at $s > 0$, 
differentiating the one-point function with lowered indices $\langle T_{ab} \rangle_{\epsilon} = g_{(0)ac}(\epsilon) \langle T^{c}{}_{b} \rangle_{\epsilon}$ with respect to $\epsilon$ gives
\begin{equation}
    \frac{d}{d\epsilon} \langle T_{ab} \rangle_{\epsilon} \Big|_{\epsilon = 0} 
    = \delta_{ac} \frac{d}{d\epsilon} \langle T^{c}{}_{b} \rangle_{\epsilon} \Big|_{\epsilon = 0} \: .
\end{equation}
Recalling the equivalence between the shape response and the metric response established above, we therefore have
\begin{equation}
    \delta_{f} \langle T_{ab} \rangle_{B} = \frac{\lads^{3}}{4\pi G_{5}} \delta_{ac}
    \frac{d}{d\epsilon} \left( g_{(0)}^{ci} g_{(4)ib} \right) \Big|_{\epsilon = 0} \: , \qquad (a \neq b \: , \: s > 0) \: .
    \label{eq:disp-response}
\end{equation}
Thus, we need not determine $v_{\Phi}$, but only the $O(z^{4})$ coefficient in the shape variation of the mixed-index metric $g_{(0)}^{ac} g_{cb}(z,s)$.

Since the ten-dimensional solution is written in AdS$_{4}$ slicing coordinates, it is convenient to retain $(u,\bm v)$ in the KK reduction and introduce a Fefferman-Graham radial coordinate $t$ in the AdS$_{4}$ boundary conformal frame, as an intermediate step before transforming to Fefferman-Graham coordinates for the flat boundary conformal frame.
At $\epsilon = 0$, AdS$_{4}$ invariance requires the reduced metric to be a warped product of AdS$_{4}$ and the radial direction.
At linear order in $\epsilon$, the ten-dimensional perturbation of \eqref{eq:limpsi} is proportional to $\bar{K}_{ab}/u$ in the tangential components of the metric.
We will show that the linearized five-dimensional metric perturbation inherits the tensor structure and $u$-dependence of the ten-dimensional perturbation (through the relevant asymptotic order) upon KK reduction, so introducing a Fefferman-Graham radial coordinate $t$, we may parametrize the reduced metric as
\begin{equation}
    ds_{5}^{2} = \frac{\lads^{2}}{t^{2}} \left[
        dt^{2} + \frac{A(t)}{u^{2}} \left(
            du^{2} + \left( \delta_{ab} - 2 \epsilon u \bar{K}_{ab} P(t) \right) dv^{a} dv^{b}
        \right)
    \right] + O(\epsilon^{2}) \: .
    \label{eq:t_metric}
\end{equation}
Here, $A(t)$ determines the undeformed geometry, while $P(t)$ describes the radial dependence of the shape perturbation.
The boundary conditions require $A(0) = P(0) = 1$.
We will verify this form of the metric in the reduction, but can already determine how $A(t)$ and $P(t)$ enter the shape response.

To transform to Fefferman-Graham coordinates in the flat conformal frame, we take
\begin{equation}
    z = u \zeta(t) \: , \qquad s = u \sigma(t) \: , 
\end{equation}
leaving $\bm v$ unchanged, with
\begin{equation}
    \lim_{t \rightarrow 0} \frac{\zeta(t)}{t} = 1 \: , \qquad \lim_{t \rightarrow 0} \sigma(t) = 1 \: .
\end{equation}
Since the shape perturbation in \eqref{eq:t_metric} affects only the tangential components, the Fefferman-Graham conditions on $G^{zz}$ and $G^{zs}$ determine the coordinate transformation in terms of $A(t)$ alone.
As shown in appendix \ref{app:hol-FG}, the resulting differential equations are
\begin{equation}
    \frac{\zeta'}{\zeta} = \frac{1}{t} \sqrt{1 - \frac{t^{2}}{A(t)}} \: , \qquad
    \frac{\sigma'}{\sigma} = - \frac{t}{\sqrt{A(t)(A(t) - t^{2})}} \: ,
    \label{eq:hol-flat-FG-equations}
\end{equation}
where primes here denote derivatives with respect to $t$.
In the new coordinates, the tangential components of the metric are
\begin{equation}
    g_{ab}(z,s) = \frac{\zeta(t)^{2} A(t)}{t^{2}} \left[ \delta_{ab} - 2 \epsilon u P(t) \bar{K}_{ab} \right] + O(\epsilon^{2}) \: .
\end{equation}
In the boundary limit this gives $g_{(0)ab} = \delta_{ab} - 2 \epsilon s \bar{K}_{ab} + O(\epsilon^{2})$, as required.
Raising the first index with the inverse boundary metric $g_{(0)}^{ac}$ and taking the shape variation at fixed $(z,s,\bm v)$, we obtain
\begin{equation}
    \frac{d}{d\epsilon} \left[ g_{(0)}^{ac} g_{cb}(z,s) \right] \Big|_{\epsilon = 0}
    = - 2 u \frac{\zeta(t)^{2} A(t)}{t^{2}} \left( P(t) - \sigma(t) \right) \bar{K}^{a}{}_{b} \: .
    \label{eq:hol-mixed-metric-response}
\end{equation}
As we will verify below, the reduced metric has expansions of the form
\begin{equation}
    A(t) = 1 + \frac{t^{2}}{2} + O(t^{4}) \: , \qquad
    P(t) = 1 - \frac{t^{2}}{2} + p_{4} t^{4} + o(t^{4}) \: .
    \label{eq:hol-required-expansions}
\end{equation}
With this expansion of $A(t)$, we have $A(t)(A(t) - t^{2}) = 1 + O(t^{4})$.
Thus, the second equation in \eqref{eq:hol-flat-FG-equations} gives $\sigma'/\sigma = -t + O(t^{5})$, and hence
\begin{equation}
    \sigma(t) = 1 - \frac{t^{2}}{2} + \frac{t^{4}}{8} + O(t^{6}) \: .
\end{equation}
In particular, the $O(t^{4})$ coefficient of $A(t)$ is not needed; since $P(t) - \sigma(t) = (p_{4} - 1/8)t^{4} + o(t^{4})$, we need only the leading behaviour of the remaining factors in \eqref{eq:hol-mixed-metric-response}, namely $\zeta^{2} A / t^{2} \rightarrow 1$, $u \rightarrow s$ and $t \sim z/s$ at fixed $s > 0$.
The shape variation is therefore
\begin{equation}
    \frac{d}{d\epsilon} \left[ g_{(0)}^{ac} g_{cb}(z,s) \right] \Big|_{\epsilon = 0}
    = - 2 \left( p_{4} - \frac{1}{8} \right) \frac{z^{4}}{s^{3}} \bar{K}^{a}{}_{b} + o(z^{4}) \: .
\end{equation}
Using $\lads^{3} / (4\pi G_{5}) = N^{2} / (2\pi^{2})$ in \eqref{eq:disp-response} and comparing with the displacement Ward identity \eqref{eq:shape-ward}, we obtain
\begin{equation}
    \cD^{\text{IIB}} = \frac{120 r_{0}^{4}}{\pi^{2}} \left( p_{4} - \frac{1}{8} \right) \: , \qquad r_{0}^{2} = \frac{N}{\pi} \: .
    \label{eq:hol-CD-p4}
\end{equation}
Our remaining task is thus to establish the expansions \eqref{eq:hol-required-expansions} and determine $p_{4}$ from the ten-dimensional solution.

\subsubsection*{Asymptotic Kaluza-Klein reduction}

The Kaluza-Klein reduction prescription of \cite{Skenderis:2006uy} is formulated as an expansion about the AdS$_{5} \times S^{5}$ vacuum.
The five-dimensional fields are constructed from the coefficients in a spherical harmonic expansion of the ten-dimensional field discrepancies from this vacuum, including non-linear combinations of these coefficients.
Although the BCFT solution differs substantially from AdS$_{5} \times S^{5}$ in the interior, we only require an asymptotic reduction, where such an expansion can be controlled.
In counting asymptotic orders of tensorial quantities, we use components in an orthonormal frame of the reference geometry rather than coordinate components.
By a metric discrepancy of ``relative order'' $r^{-n}$, we mean that its components in this orthonormal frame are $O(r^{-n})$.
For example, since the tangential components of the reference metric scale as $r^{2}$ at fixed $u$, a tangential metric discrepancy with coordinate components of order $r^{0}$ is of relative order $r^{-2}$.
When writing tensorial expressions in coordinate components, we use the notation $O(r^{-n})_{\text{orth}}$ and $o(r^{-n})_{\text{orth}}$ to indicate remainders whose orthonormal frame components are $O(r^{-n})$ and $o(r^{-n})$, respectively.
Further details of these conventions are given in appendix \ref{app:hol-KK}. 
Since $t$ is asymptotically proportional to $r^{-1}$, the required profile $P$ involves metric coefficients through relative order $r^{-4}$, whereas we only need to determine the undeformed warp factor $A$ through relative order $r^{-2}$.

The choice of reference geometry is important for this purpose.
If we were to use the undeformed AdS$_{5} \times S^{5}$ solution with the same asymptotic dilaton and five-form flux, the undeformed BCFT solution would differ from it at relative order $r^{-2}$, but the shape perturbation would give a non-decaying discrepancy of order $\epsilon$.
Consequently, even at linear order in $\epsilon$, cubic terms in the reduction map involving one shape perturbation and two undeformed discrepancies could contribute at order $\epsilon r^{-4}$.
We can avoid having to account for such terms by including the shape source in the reference metric itself.
Since $\eta_{\epsilon}$ is flat at linear order in $\epsilon$, we can take as our reference solution locally pure AdS$_{5} \times S^{5}$, with boundary metric $\eta_{\epsilon}$ and the same asymptotic five-form flux and dilaton as the BCFT solution.
In appendix \ref{app:hol-KK}, we construct this solution in the slicing coordinates.
Its tangential metric has the form
\begin{equation}
    \bar{G}_{ab}^{(\epsilon)} = \frac{\bar{f}_{4}^{2}}{u^{2}} (\delta_{ab} - 2 \epsilon u P_{\text{AdS}} \bar{K}_{ab}) + O(\epsilon^{2}) \: ,
\end{equation}
with
\begin{equation}
    \bar{f}_{4}^{2}(r) = \frac{\lads^{2}(r^{2} + r_{0}^{2})^{2}}{4r_{0}^{2}r^{2}} \: , \qquad
    P_{\text{AdS}}(r) = \frac{r^{2} - r_{0}^{2}}{r^{2} + r_{0}^{2}} \: .
\end{equation}
Denoting this reference metric by $\bar{G}_{MN}^{(\epsilon)}$, we will use the metric discrepancy
\begin{equation}
    \begin{split}
        \mathfrak{h}_{MN}^{(\epsilon)} & \equiv G_{MN}^{(\epsilon)} - \bar{G}_{MN}^{(\epsilon)} \\
        & = (G_{MN}^{(0)} - \bar{G}_{MN}^{(0)}) + \epsilon (\delta G_{MN} - \delta \bar{G}_{MN}) + O(\epsilon^{2}) \: ,
    \end{split}
    \label{eq:hol-metric-discrepancy}
\end{equation}
where $\delta \bar{G}_{MN} = \partial_{\epsilon} \bar{G}_{MN}^{(\epsilon)} |_{\epsilon = 0}$.
In what follows, unless otherwise specified, orthonormal components and asymptotic orders are defined with respect to the shape-dependent reference metric $\bar{G}_{MN}^{(\epsilon)}$.
The expansions in appendix \ref{app:hol-KK} establish that the undeformed warp factors differ from their reference values at relative order $r^{-2}$, and that
\begin{equation}
    \psi(r,\theta) = 1 - \frac{2r_{0}^{2}}{r^{2}} + O(r^{-4}) \: , \qquad
    \psi - P_{\text{AdS}} = O(r^{-4}) \: .
    \label{eq:hol-reference-shear-difference}
\end{equation}
All metric discrepancies therefore decay at least as $r^{-2}$, including at linear order in $\epsilon$. Appendix \ref{app:hol-KK} establishes the corresponding fall-offs of the matter discrepancies and shows that covariant derivatives in the reference orthonormal frame do not weaken these fall-offs. Consequently, cubic and higher order terms in the reduction map are suppressed by at least $r^{-6}$, even when they involve covariant derivatives, and a quadratic reduction suffices.

The direct product structure of the reference geometry provides a decomposition into non-compact coordinates $x^{A}$ and internal coordinates $\Omega^{\alpha}$,
which we use to organize the deviations of the BCFT solution from the reference solution.
Writing the internal reference metric as $\bar{G}_{\alpha\beta} = \lads^{2} \bar{g}_{\alpha\beta}$, where $\bar{g}_{\alpha\beta}$ is the metric on the unit five-sphere,
we define the normalized spherical average at fixed non-compact coordinates by
\begin{equation}
    \langle F \rangle_{5}(x) \equiv \frac{1}{\pi^{3}} \int_{S^{5}} d^{5}\Omega \: \sqrt{\det \bar{g}} \: F(x,\Omega) \: .
\end{equation}
In particular, when averaging quantities constructed from the BCFT solution, we use the integration measure of the reference geometry rather than that of the BCFT geometry.
The identification of the coordinates of the two geometries is subject to the Kaluza-Klein gauge choice discussed in appendix~\ref{app:hol-KK}.

At linear order, projecting the non-compact components of the metric discrepancy onto the constant spherical harmonic gives the metric
\begin{equation}
    \gamma_{AB} = \bar{G}_{AB}^{(\epsilon)} + \langle \mathfrak{h}_{AB}^{(\epsilon)} \rangle_{5} \: .
\end{equation}
However, the volume of the internal space in the BCFT geometry,
\begin{equation}
    V(x) = \int_{S^{5}} d^{5}\Omega \: \sqrt{\det G_{\alpha\beta}^{(\epsilon)}(x,\Omega)} \: ,
\end{equation}
generally differs from the corresponding reference volume $\bar{V} = \pi^{3} \lads^{5}$.
Integrating the ten-dimensional Einstein-Hilbert action over the internal directions therefore gives, at linear order, a five-dimensional action containing the term
\begin{equation}
    \frac{1}{16 \pi G_{5}} \int d^{5}x \: \sqrt{\det \gamma} \: \frac{V}{\bar{V}} R[\gamma] \: ,
\end{equation}
where $G_{5} = G_{10}/\bar{V}$.
To remove the field-dependent prefactor of the Ricci scalar and obtain the five-dimensional Einstein frame metric, we must rescale $\gamma_{AB}$ by $(V/\bar{V})^{2/3}$.
Expanding the volume and the rescaled metric to linear order in $\mathfrak{h}^{(\epsilon)}$, we thus obtain
\begin{equation}
    \begin{split}
        \frac{V}{\bar{V}} & = 1 + \frac{1}{2} \langle \bar{G}^{\alpha\beta} \mathfrak{h}_{\alpha\beta}^{(\epsilon)} \rangle_{5} + O((\mathfrak{h}^{(\epsilon)})^{2}) \: , \\
        G_{AB}^{(5)} & = \bar{G}_{AB}^{(\epsilon)} + \langle \mathfrak{h}_{AB}^{(\epsilon)} \rangle_{5}
        + \frac{1}{3} \bar{G}_{AB}^{(\epsilon)} \langle \bar{G}^{\alpha\beta} \mathfrak{h}_{\alpha\beta}^{(\epsilon)} \rangle_{5} + O((\mathfrak{h}^{(\epsilon)})^{2}) \: .
    \end{split}
    \label{eq:lin_met_dev}
\end{equation}
Here, the internal reference metric $\bar{G}_{\alpha\beta}$ is independent of $\epsilon$.

Beyond the linear map \eqref{eq:lin_met_dev}, only quadratic terms involving two leading $O(r^{-2})$ modes can contribute at the required asymptotic order.
We therefore need to identify which Kaluza-Klein modes are present at order $r^{-2}$ in our solution.

\subsubsection*{Simplification of the non-linear reduction}

The non-linear reduction map of \cite{Skenderis:2006uy} simplifies considerably in the internal de Donder-Lorentz gauge,
which we impose at leading asymptotic order as described in appendix~\ref{app:hol-KK}.
This involves a coordinate transformation of the BCFT solution from $(r,\theta)$ to $(R,\vartheta)$,
mixing the radial and angular coordinates.
We then compare the transformed BCFT metric with the reference metric in its standard direct product form,
with $R$ the non-compact radial coordinate and $\vartheta$ the angular coordinate on the five-sphere.
The spherical averages entering the reduction map are therefore taken at fixed $R$, using the sphere measure in $\vartheta$.
The appendix establishes that the only independent Kaluza-Klein mode present at relative order $R^{-2}$ is the dimension-two scalar, which is a particular combination of metric and five-form fluctuations.
Meanwhile, the dilaton and three-form discrepancies decay sufficiently rapidly that they can be neglected in applying the reduction map through order $R^{-4}$.
The construction of the five-dimensional metric in \cite{Skenderis:2006uy} involves additional quadratic terms ensuring that it transforms correctly under ten-dimensional diffeomorphisms.
As explained in appendix \ref{app:hol-KK}, these terms are subleading in our choice of Kaluza-Klein gauge.
The relevant metric reduction therefore takes the form
\begin{equation}
    G_{AB}^{(5)} = \langle G_{AB}^{(\epsilon)} \rangle_{5} + \frac{1}{3} \pi^{(0)} \bar{G}_{AB}^{(\epsilon)} + \mathcal{Q}_{AB} + o(R^{-4})_{\text{orth}} \: ,
    \label{eq:hol-relevant-nonlinear-KK-map}
\end{equation}
where $\pi^{(0)} = \langle \bar{G}^{\alpha\beta} \mathfrak{h}_{\alpha\beta}^{(\epsilon)} \rangle_{5}$ and $\mathcal{Q}_{AB}$ is the term quadratic in the dimension-two scalar.
The leading internal metric trace is proportional to a non-constant spherical harmonic, so $\pi^{(0)} = O(R^{-4})$.
The crucial observation, demonstrated in the appendix using the explicit quadratic reduction formula, is that along the AdS$_{4}$ slices,
\begin{equation}
    \mathcal{Q}_{ij} = \lambda_{\mathcal{Q}}(R) \bar{G}_{ij}^{(\epsilon)} + o(R^{-4})_{\text{orth}} \: , \qquad \lambda_{\mathcal{Q}} = O(R^{-4}) \: .
    \label{eq:hol-slice-quadratic}
\end{equation}
Both corrections to the spherical average therefore have the tensor structure of the reference slice metric, including its shape perturbation.

As also shown in appendix \ref{app:hol-KK}, the quadratic correction to the radial metric component is independent of $\epsilon$ at this order, while the mixed radial slice components vanish. The internal metric trace is likewise independent of the shape deformation. Consequently, through the required asymptotic order, the reduced metric perturbation affects only the tangential components, and the transformation to the radial coordinate $t$ can be determined from the undeformed geometry. This justifies the parametrization \eqref{eq:t_metric} used above.

To see the effect of these corrections, write the ten-dimensional perturbation as $\psi = P_{\text{AdS}} + (\psi - P_{\text{AdS}})$, with $P_{\text{AdS}}$ evaluated at $R$ and $\psi$ expressed in $(R,\vartheta)$.
The first term gives the reference tensor structure, while the second is of relative order $R^{-4}$.
Upon applying \eqref{eq:hol-relevant-nonlinear-KK-map}, we therefore have
\begin{equation}
    \begin{split}
        G_{ab}^{(5)} & = \frac{\mathcal{A}(R)}{u^{2}} (\delta_{ab} - 2 \epsilon u P_{\text{AdS}} \bar{K}_{ab}) \\
        & \quad - \frac{2\epsilon}{u} \langle f_{4}^{2} (\psi - P_{\text{AdS}}) \rangle_{5} \bar{K}_{ab} + o(R^{-4})_{\text{orth}} + O(\epsilon^{2}) \: ,
    \end{split}
\end{equation}
where $\mathcal{A}(R) = \langle f_{4}^{2} \rangle_{5} [1 + O(R^{-4})]$ incorporates both the internal trace and quadratic scalar corrections to the undeformed warp factor.
Defining the perturbation profile $P_{R}(R)$ in these coordinates via $G_{ab}^{(5)} = \frac{\mathcal{A}(R)}{u^{2}} (\delta_{ab} - 2 \epsilon u P_{R} \bar{K}_{ab}) + O(\epsilon^{2})$, we can read off
\begin{equation}
    \begin{split}
        P_{R}(R) - P_{\text{AdS}}(R)
        & = \frac{\langle f_{4}^{2} (\psi - P_{\text{AdS}}) \rangle_{5}}{\mathcal{A}(R)} + o(R^{-4}) \\
        & = \langle \psi - P_{\text{AdS}} \rangle_{5} + o(R^{-4}) \: ,
    \end{split}
\end{equation}
where the second equality follows since $f_{4}^{2}/\mathcal{A}(R) = 1 + O(R^{-2})$ and $\psi - P_{\text{AdS}} = O(R^{-4})$ also in these coordinates.
Since $P_{\text{AdS}}(R)$ is independent of the internal coordinates, we arrive at the simple result
\begin{equation}
    P_{R}(R) = \langle \psi \rangle_{5} + o(R^{-4}) \: .
    \label{eq:hol-profile-average}
\end{equation}
In other words, although the non-linear corrections are important for the five-dimensional Einstein metric itself, they cancel from the normalized shape perturbation profile through the required asymptotic order.

We emphasize that our calculation requires only an asymptotic Kaluza-Klein reduction to the stated order, rather than a consistent truncation of the full ten-dimensional BCFT solution to five-dimensional gauged supergravity.

\subsubsection*{Evaluation of the displacement coefficient}

It remains to evaluate the spherical average and express the result in terms of the Fefferman-Graham radial coordinate $t$.
For our solutions, define
\begin{equation}
    \frac{\pi}{2} \alpha_{\text{D}} = n_{\text{D}} = N_{\text{D5}} \sqrt{g} l \: , \qquad
    \frac{\pi}{2} \alpha_{\text{NS}} = n_{\text{NS}} = N_{\text{NS5}} k/\sqrt{g} \: ,
    \label{eq:hol-alpha-definitions}
\end{equation}
so that $n_{\text{D}} + n_{\text{NS}} = N$ and $S_{\alpha} \equiv \alpha_{\text{D}} + \alpha_{\text{NS}} = 2r_{0}^{2}$.
In the Kaluza-Klein gauge described in appendix \ref{app:hol-KK}, the angular-dependent terms in $\psi$ through order $R^{-4}$ are proportional to the quantity $Y_{2}(\vartheta) = \cos(2 \vartheta)$, whose spherical average vanishes. Using the average computed in \eqref{eq:hol-averaged-psi}, the reduced profile \eqref{eq:hol-profile-average} therefore becomes
\begin{equation}
    P_{R}(R) = 1 - \frac{S_{\alpha}}{R^{2}} + \frac{1}{R^{4}} \left[ S_{\alpha}^{2} - \alpha_{\text{D}} \alpha_{\text{NS}} + \frac{\alpha_{\text{D}} l^{2} + \alpha_{\text{NS}} k^{2}}{3} \right] + o(R^{-4}) \: .
\end{equation}
To obtain $P(t)$ through order $t^{4}$, we must determine $t(R)$ through relative order $R^{-2}$.
Since the relative $O(R^{-2})$ terms in the radial metric and internal trace average to zero, the radial metric after reduction is $G_{RR}^{(5)} = \frac{\lads^{2}}{R^{2}} [1 + O(R^{-4})]$, giving
\begin{equation}
    \frac{dt^{2}}{t^{2}} = \frac{dR^{2}}{R^{2}} \left[ 1 + O(R^{-4}) \right] \: , \qquad
    t = \frac{2r_{0}}{R} \left[ 1 + O(R^{-4}) \right] \: .
\end{equation}
The absence of a relative $R^{-2}$ correction in this relation means that we may simply substitute $R^{-1} = t/(2r_{0})$ in $P_{R}(R)$ through the required order.
Similarly, the $O(R^{-2})$ relative correction to $f_{4}^{2}$ with respect to $\bar{f}_{4}^{2}$ averages to zero in our gauge, so $\mathcal{A}(R) = \bar{f}_{4}^{2}(R)[1 + O(R^{-4})]$.
Using $A(t) = t^{2} \mathcal{A}(R(t))/\lads^{2}$ and $P(t) = P_{R}(R(t))$, we thus find
\begin{equation}
    A(t) = 1 + \frac{t^{2}}{2} + O(t^{4}) \: , \qquad
    P(t) = 1 - \frac{t^{2}}{2} + p_{4} t^{4} + o(t^{4}) \: ,
\end{equation}
with
\begin{equation}
    p_{4} = \frac{1}{16r_{0}^{4}} \left[ (\alpha_{\text{D}} + \alpha_{\text{NS}})^{2} - \alpha_{\text{D}} \alpha_{\text{NS}} + \frac{\alpha_{\text{D}} l^{2} + \alpha_{\text{NS}} k^{2}}{3} \right] \: .
    \label{eq:disp-slice-profile}
\end{equation}
These expansions are precisely of the form \eqref{eq:hol-required-expansions} used to extract the stress tensor response.

As a consistency check, for the pure AdS reference geometry we have $t = 2 r_{0} / r$, so the profile in \eqref{eq:hol-deformed-reference} becomes
\begin{equation}
    P_{\text{AdS}}(t)
    = \frac{1 - t^{2}/4}{1 + t^{2}/4}
    =1 - \frac{t^{2}}{2} + \frac{t^{4}}{8} + O(t^{6}) \: .
\end{equation}
Thus, $p_{4} = 1/8$ in the reference geometry, and the stress tensor response extracted using \eqref{eq:hol-CD-p4} vanishes, as expected for a coordinate deformation of the flat-space vacuum.

Substituting $p_{4}$ from \eqref{eq:disp-slice-profile} into \eqref{eq:hol-CD-p4} and expressing the result in terms of $n_{\text{D}}$ and $n_{\text{NS}}$, we obtain
\begin{equation}
    \boxed{
        \cD^{\text{IIB}} = \frac{15}{\pi^{4}} (n_{\text{D}}^{2} + n_{\text{NS}}^{2}) + \frac{5}{\pi^{3}} (n_{\text{D}} l^{2} + n_{\text{NS}} k^{2})
    } \: .
\end{equation}
This reproduces precisely the result \eqref{eq:CDcl} obtained from the coupling dependence of the holographic boundary free energy, but uses neither its coupling derivatives nor protected crossing.
The agreement therefore provides an independent classical supergravity check of the displacement two-point identity.
\section{Discussion}
\label{sec:discussion}

In this paper, we have established exact relations between
displacement correlators and the normalized hemisphere free
energy of four-dimensional $\mathcal{N}=4$ supersymmetric Yang-Mills theory with half-BPS boundary conditions. Our principal
results are
\begin{equation} \label{eq:summary}
    \cD = \frac{60}{\pi^4}
    \left(c - \partial_{s}^{2} F_{\partial} \right) \: ,
    \qquad
    b_{2} = 8 \left(c - \partial_{s}^{2} F_{\partial} \right) \: ,
    \qquad
    b_{1} = b_{2} - \frac{8c}{3} \: ,
\end{equation}
where $s = \log g_{\text{YM}}^{2}$ and $c = N^{2} / 4$ for $U(N)$ gauge theory. We have established these relations at finite $N$ and arbitrary positive $g_{\text{YM}}^{2}$, working at vanishing theta angle and with mass and Fayet-Iliopoulos deformations set to zero. They relate the response of the boundary theory to geometric deformations to the dependence of the supersymmetric hemisphere partition function on the bulk coupling.

A central ingredient in our derivation of both displacement correlator relations is the protected boundary operator expansion of the bulk stress tensor multiplet. The displacement operator is a linear combination of the scalar top components of boundary half-BPS multiplets of types $(B, +)_{2}$ and $(B, -)_{2}$, with coefficients fixed by the normal translation Ward identity in terms of the bulk-boundary couplings of the stress tensor multiplet primary. Superconformal symmetry then allows us to express the displacement correlators in terms of correlators of the corresponding boundary superconformal primaries. We have exploited two complementary approaches to computing these protected correlators: the two-point calculation uses protected crossing to relate the boundary data to bulk one-point functions, while the three-point calculation uses the algebraic structure of the protected boundary sectors. Supersymmetric localization, supplemented by S-duality in the three-point calculation, allows us to express the relevant protected data in terms of coupling derivatives of the boundary free energy.

An interesting feature of this construction is that the displacement operator itself does not belong to either of the two protected boundary algebras. Nevertheless, its supermultiplet content and the Ward identity allow its correlators to be determined from operators represented in these algebras. This extends the reach of supersymmetric localization to observables governing the response of the theory to deformations of the boundary geometry. Furthermore, although our calculation relies on protected operator data, the correlators are not fixed by superconformal symmetry alone and can depend non-trivially on the exactly marginal bulk coupling. Our results relate this dependence directly to that of the boundary free energy.

The separate contributions of the two short sectors also lead to constraints on the coupling dependence of the boundary free energy. Reflection positivity implies
\begin{equation} \label{eq:disc_reflpositivity}
    \partial_{s}^{2} F_{\partial}
    + \left| \partial_{s} F_{\partial} \right|
    \leq c \: .
\end{equation}
This constraint is stronger than that obtained from the non-negativity of $\cD$ alone, since it follows from the separate non-negativity of the two protected bulk-boundary coupling norms $\rho_{\pm}$. The gap in the inequality is proportional to the smaller of these two norms. Saturation thus has a precise operator-theoretic interpretation: the bulk-boundary couplings of the stress tensor multiplet to all multiplets of one of the two types $(B, \pm)_{2}$ vanish.

The D5-like Nahm pole boundary conditions and their NS5-like S-duals furnish examples of saturation, whereas Abelian theories coupled to charged boundary hypermultiplets have strictly positive contributions from both sectors at every finite positive coupling. We also find strictly positive contributions from both sectors for the mixed D5/NS5 configurations considered in the supergravity approximation. 
We anticipate that boundary conditions that are neither D5-like nor NS5-like will generally not saturate the inequality \eqref{eq:disc_reflpositivity}.

We have tested the relations \eqref{eq:summary} in several regimes. For the Abelian theory coupled to charged boundary hypermultiplets, our results reproduce the known one-loop corrections to both boundary Weyl anomaly coefficients \cite{Herzog:2018lqz}, and agree with an independent calculation of both displacement correlators in a large-flavour limit. Our displacement two-point coefficient for the Nahm pole $\rho = [N]$ also agrees with the leading weak-coupling result for the D3-D5 domain wall in its one-sided limit \cite{deLeeuw:2023wjq}. Finally, for mixed D5/NS5 boundary conditions, we have computed $\cD$ both from the coupling dependence of the holographic boundary free energy of \cite{Raamsdonk:2020tin} and directly from the response of the ten-dimensional geometry to a boundary shape deformation, finding exact agreement within classical supergravity.

One natural question is whether our results admit a generalization to half-BPS boundary conditions at general complex Yang-Mills coupling $\tau$. While much of our representation-theoretic argument should carry over, the relation between protected operator data and coupling derivatives of the boundary free energy must be reconsidered away from the locus of vanishing theta angle. It would be interesting to formulate a generalization of the displacement two-point identity that is compatible with the action of electric-magnetic duality on the coupling and the boundary conditions. In particular, the relation $b_{1} - b_{2} = - 8c/3$, which does not explicitly involve coupling derivatives, may continue to hold in this more general setting.

A natural extension of our analysis would be to half-BPS interfaces in $\mathcal{N} = 4$ super Yang-Mills theory, where the normal translation Ward identity involves the stress tensors on both sides of the interface, and the relevant protected operator expansions involve data from both bulk theories. More broadly, supersymmetry and localization have already proved fruitful in the study of displacement correlators and related observables for line and surface defects in a variety of superconformal field theories \cite{Correa:2012at, Giombi:2018qox, Bianchi:2018zpb, Bianchi:2019sxz, Drukker:2020atp, Guerrini:2023rdw, Bachas:2025brp}. Our analysis illustrates how the coupling of the bulk stress tensor multiplet to protected defect multiplets can be used to identify the displacement operator and determine its correlators from protected data. It would be interesting to investigate to what extent this strategy can be applied to other supersymmetric boundaries and defects, and whether it leads to further exact relations between displacement correlators, defect partition functions and Weyl anomaly coefficients.

\paragraph{AI Contribution Statement.}
We have made use of ChatGPT (GPT-6 Sol and GPT-6 Astra) in many aspects of the development of this work, including for assistance in the derivation of the primary results, proofreading and improving the wording in some sections, and searching the literature.

\appendix
\addtocontents{toc}{\protect\setcounter{tocdepth}{1}}
\section{Details of the displacement BOE}
\label{app:dispBOE}

In this appendix, we will provide details regarding various derivations in section \ref{sec:ward}, included for the sake of completeness. 

\subsection{Protected multiplets in the scalar BOE}
\label{app:protected_scalar_BOE}

We will begin with the claims concerning the form of the BOE of operators $\cO_{2, \sigma}(X, u)$, focusing on $\sigma = +$ for concreteness. 

Consider a boundary conformal primary $\hat{\cO}$ which is a Lorentz scalar and transforms in the $(\mathbf{5}, \mathbf{1})$ of R-symmetry, and is highest weight with respect to the R-symmetry subalgebra $\mathfrak{su}(2)_{+}$. On symmetry grounds, these are precisely the primaries permitted in the BOE for $\cO_{2, +}(u)$, provided $u$ is chosen to select the highest weight component. We will use $(\mathsf{D}, J_{3}, R_{3}^{+}, R_{3}^{-})$ to denote the dilatation generator, the Cartan of the $\mathfrak{so}(3)$ Lorentz rotation algebra, and the Cartan elements of the two $\mathfrak{su}(2)$ R-symmetry subalgebras. Thus, we take $\hat{\cO}$ to satisfy
\begin{equation}
    \mathsf{D} | \hat{\cO} \rangle = \hat{\Delta} | \hat{\cO} \rangle \: , \quad J_{3} | \hat{\cO} \rangle = 0 \: , \quad R_{3}^{+} | \hat{\cO} \rangle = 2 | \hat{\cO} \rangle \: , \quad R_{3}^{-} | \hat{\cO} \rangle = 0 \: .
\end{equation}
We also have the primary condition $K_{i} | \hat{\cO} \rangle = 0$, where $K_{i}$ are the special conformal transformations.

In radial quantization, the authors of \cite{Beem:2016cbd} identify a supercharge $q$ and its conformal adjoint satisfying
\begin{equation}
    \{ q, q^{\dagger} \} = 2 (\mathsf{D} + J_{3} - R_{3}^{+} - R_{3}^{-}) \: ,
\end{equation}
and therefore, given the quantum numbers of $\hat{\cO}$, 
\begin{equation} \label{eq:shortening}
    \| q | \hat{\cO} \rangle \|^{2} + \| q^{\dagger} | \hat{\cO} \rangle \|^{2} = 2 (\hat{\Delta} - 2) \| | \hat{\cO} \rangle \|^{2} \: .
\end{equation}
In their notation, these are the supercharges
\begin{equation}
    q = Q_{+}^{1 \tilde{1}} \: , \qquad q^{\dagger} = S^{+}_{1 \tilde{1}} \: ,
\end{equation}
of the superconformal algebra; 
see in particular their equation (2.15). Positivity of the left side of \eqref{eq:shortening} evidently implies $\hat{\Delta} \geq 2$; we may now focus on the case $\hat{\Delta}=2$. 

For $\hat{\Delta} = 2$, both norms on the lefthand side of \eqref{eq:shortening} must vanish. In particular, $q |\hat{\cO} \rangle = 0$. Since $| \hat{\cO} \rangle$ is a singlet under Lorentz rotations and $\mathfrak{su}(2)_{-}$, acting with these symmetries generates three additional annihilating supercharges, so that
\begin{equation}
    Q_{s}^{1 \tilde{b}} | \hat{\cO} \rangle=0 \: , \qquad 
    s = \pm \quad \tilde{b} = 1, 2 \: .
\end{equation}

To establish that $\hat{\cO}$ is a superconformal primary, we must also show that it is annihilated by all conformal supercharges. Positivity of the anticommutator used in \eqref{eq:shortening}, together with its images under Lorentz and R-symmetry rotations, implies that any state of dimension $\Delta$ and R-symmetry weights $(m_{+}, m_{-})$ must satisfy
\begin{equation}
    \Delta \geq |m_{+}| + |m_{-}| \: .
\end{equation}
Acting with any conformal supercharge on $| \hat{\cO} \rangle$ would produce a state of dimension $3/2$ with $m_{+} \in \{3/2, 5/2\}$ and $|m_{-}| = 1/2$. Such a state would violate this bound and must therefore vanish.

We conclude that $\hat{\cO}$ is the highest-weight component of a half-BPS superconformal primary in a $(B,+)_{2}$ multiplet, in the notation of \cite{Liendo:2016ymz}. Thus, the BOE of $\cO_{2,+}$ receives contributions only from boundary conformal primaries of dimension $\hat{\Delta} \geq 2$, with all contributions at $\hat{\Delta} = 2$ coming from superconformal primaries of $(B, +)_{2}$ multiplets. The analogous statement for $\cO_{2,-}$ follows by exchanging the two R-symmetry factors.

\subsection{Superconformal symmetry constraints on the displacement operator} \label{app:disp}

Having identified the protected boundary primaries that occur in the BOE of $\cO_{2,\sigma}$, we next ask how they are related to the physical displacement operator $D$. While $D$ is not itself one of the superconformal primaries $\hat{\cB}_{\sigma A}$ introduced in the preceding subsection, we will see that it is a linear combination of particular superdescendants of these primaries.

\subsubsection*{Elementary properties of the displacement}

Recall that the displacement operator describes the response to a change in the boundary position. Working on the half-space $y \geq 0$, we fix its sign and normalization by defining the response to a deformation of the boundary to $y=\epsilon h(\bm x)$ as
\cite{Billo:2016cpy}
\begin{equation}
    \frac{d}{d\epsilon}
    \langle \mathcal{X} \rangle_{\epsilon h} \Big|_{\epsilon = 0} 
    = - \int d^{3} \bm x \: h(\bm x) \langle D(\bm x) \mathcal{X} \rangle_{0} \: ,
\label{eq:displacement-shape-response}
\end{equation}
where $\mathcal{X}$ denotes bulk insertions held fixed away from the boundary.

Let $T_{\mu\nu}^{\text{bulk}}$ denote the physical bulk stress tensor, defined for $y > 0$, and let $T^{\mu\nu}$ denote the full stress tensor distribution obtained by varying the background metric, including boundary-supported contributions. These agree in the interior of the half-space. Diffeomorphism invariance then implies the local Ward identity for broken normal translations \cite{Billo:2016cpy}, which in our sign conventions reads
\begin{equation}
    \partial_{\mu} T^{\mu y}(\bm x,y) = \delta(y) D(\bm x) \: .
\label{eq:displacement-local-ward}
\end{equation}
This is a distributional operator identity, with the usual additional contact terms when inserted into correlators.
Integrating the identity across a thin layer containing the boundary gives \cite{Herzog:2017xha,Herzog:2017kkj}
\begin{equation}
    D(\bm x) = \lim_{y \rightarrow 0^{+}} T_{yy}^{\text{bulk}}(\bm x, y) \: ,
\label{eq:displacement-stress-boundary}
\end{equation}
where the limit is understood inside renormalized correlation functions, with all other insertions separated from the boundary point.
Consequently, the displacement is a scalar under rotations parallel to the boundary, and a singlet under the preserved $SU(2)_{+} \times SU(2)_{-}$ R-symmetry. 
The Ward identity also fixes the scaling dimension of $D$ exactly.
The stress tensor distribution has overall scaling dimension four, so its divergence has dimension five, implying $\hat{\Delta}_{D} = 4$.
Because this follows from a Ward identity for renormalized operators, the dimension cannot receive anomalous corrections.

\subsubsection*{Action of supersymmetry on the displacement}

Supersymmetry places an additional constraint on the displacement operator: its variation under every preserved Poincar{\'e} supercharge is a tangential total derivative. To establish this local statement, we use the supersymmetry transformation of the bulk stress tensor, and the relations between this stress tensor and the displacement discussed above. 

First choose an $\mathcal{N} = 1$ subalgebra of the bulk $\mathcal{N} = 4$ supersymmetry algebra, for example the one generated by $\mathsf{Q}_{\alpha}^{4}$ and $\widetilde{\mathsf{Q}}_{4 \dot{\alpha}}$.\footnote{Here, we distinguish the bulk Poincar{\'e} supercharges $\mathsf{Q}_{\alpha}^{A}$ and $\widetilde{\mathsf{Q}}_{A\dot{\alpha}}$, where $A = 1, \ldots, 4$ is an $SU(4)_{R}$ index, from the eight preserved supercharges $Q_{s}^{a \tilde{b}}$ of the boundary superconformal algebra, appearing e.g. in the analysis of appendix \ref{app:dispBOE}.
Here $\alpha, \dot{\alpha}$ are four-dimensional spinor indices, while $s = \pm$ is a three-dimensional spinor index and $a,\tilde{b} = 1,2$ are doublet indices for the two preserved $SU(2)$ R-symmetry factors. In the following, an unindexed $Q$ denotes any one of the preserved generators $Q_{s}^{a\tilde{b}}$.}
For this subalgebra, the conformal stress tensor belongs to the $\mathcal{N} = 1$ superconformal current multiplet, which is a special case of the $\mathcal{R}$-multiplet \cite{Dumitrescu:2011iu}.
Let $\mathcal{S}_{\mu\alpha}$ and $\widetilde{\mathcal{S}}_{\mu\dot{\alpha}}$ denote the corresponding bulk supercurrents. 
The supersymmetry transformation of the stress tensor is given by equation (B.5) of \cite{Dumitrescu:2012ha}, which reads, with spinor contractions implicit,
\begin{equation}
  \delta T_{\mu\nu}^{\text{bulk}}
  = \frac{1}{2} \zeta \sigma_{\mu\rho} \partial^{\rho} \mathcal{S}_{\nu} + 
  \frac{1}{2} \widetilde{\zeta} \widetilde{\sigma}_{\mu\rho} \partial^{\rho} \widetilde{\mathcal{S}}_{\nu} + (\mu \leftrightarrow \nu) \: .
  \label{eq:stress-susy-variation}
\end{equation}
Here $\zeta$ and $\widetilde{\zeta}$ are constant supersymmetry parameters, and $\sigma_{\mu\rho}$ and $\widetilde{\sigma}_{\mu\rho}$ are anti-symmetric Lorentz spin matrices. This is a local bulk operator identity for $y > 0$. 
In particular, anti-symmetry implies $\sigma_{yy} = \widetilde{\sigma}_{yy} = 0$, so the normal-normal
component satisfies
\begin{equation}
    \delta T_{yy}^{\text{bulk}}
    = \partial_{i} \left( \zeta \sigma_{yi} \mathcal{S}_{y} + \widetilde{\zeta} \widetilde{\sigma}_{yi} \widetilde{\mathcal{S}}_{y} \right) \: ,
  \label{eq:stress-susy-normal}
\end{equation}
where $i$ runs over the three tangential directions.
Since $\zeta, \widetilde{\zeta}$ were arbitrary, the commutator of $T_{yy}^{\text{bulk}}$ with each supercharge in this $\mathcal{N} = 1$ subalgebra is a tangential total derivative.

The same conclusion holds for all bulk $\mathcal{N} = 4$ Poincar{\'e} supercharges. Indeed, the parent theory's $SU(4)_{R}$ symmetry rotates $\mathsf{Q}_{\alpha}^{4}$ into the other $\mathsf{Q}_{\alpha}^{A}$, while leaving the conformal stress tensor invariant. Conjugating the preceding local identity by such a rotation therefore gives the corresponding identity for $\mathsf{Q}_{\alpha}^{A}$; the opposite chirality supercharges are treated identically. On bulk operators, each preserved generator $Q_{s}^{a\tilde{b}}$ acts as a fixed linear combination of these four-dimensional supersymmetry transformations.
Consequently, every preserved $Q$ satisfies
\begin{equation}
    [Q, T_{yy}^{\text{bulk}}(\bm x, y)] =
    \partial_{i} \mathcal{U}_{Q}^{i}(\bm x, y) \: ,
\label{eq:stress-susy-tangential}
\end{equation}
for a local fermionic combination $\mathcal{U}_{Q}^{i}$ of bulk supercurrents. 

We now use \eqref{eq:displacement-stress-boundary} to obtain the corresponding boundary relation.
For a bulk operator $\mathcal{A}$, denote by $[\mathcal{A}]_{y^{0}}$ the coefficient of $y^{0}$ in its BOE, including any boundary conformal descendants contributing at that power. In particular, we have $[T_{yy}^{\text{bulk}}]_{y^{0}} = D$.
Since the preserved Poincar{\'e} supercharges act on the boundary operators in the BOE without acting on the normal coordinate $y$, their action commutes with extracting the coefficient of $y^{0}$. Tangential derivatives likewise commute with this operation. Taking the $y^{0}$ coefficient of \eqref{eq:stress-susy-tangential} therefore gives
\begin{equation}
    [Q, D(\bm x)]
    = \partial_{i} \Xi_{Q}^{i}(\bm x) \: , \qquad
    \Xi_{Q}^{i}(\bm x) \equiv [\mathcal{U}_{Q}^{i}(\bm x,y)]_{y^{0}} \: .
\label{eq:displacement-top-condition}
\end{equation}
This establishes the supersymmetric top-component condition for $D$ for all eight preserved Poincar{\'e} supercharges, in the sense of \cite{Cordova:2016xhm}. This condition was also identified in section 2.2.2 of \cite{Liendo:2016ymz} in their analysis of the displacement supermultiplets.

\subsubsection*{Supermultiplet content of the displacement operator}

As discussed in section 2.2.2 of \cite{Liendo:2016ymz}, the classification of supersymmetric deformations of three-dimensional $\mathcal{N} = 4$ superconformal theories determines which multiplets can contribute to the displacement operator. Imposing the requirements that $D$ is a scalar conformal primary of dimension four, is an R-symmetry singlet, and satisfies \eqref{eq:displacement-top-condition}, the classification in table 10 of \cite{Cordova:2016xhm} leaves only the half-BPS multiplets $(B, +)_{2}$ and $(B, -)_{2}$. 
These correspond to the two generalized F-term deformations in that table, whose superconformal primaries have R-symmetry Dynkin labels $(4;0)$ and $(0;4)$, respectively, or equivalently R-symmetry spins $(2,0)$ and $(0,2)$ in our conventions.

For each copy $A$ of either multiplet, let $\widetilde{d}_{\sigma A}$ denote the dimension-four scalar R-symmetry singlet obtained by acting with four Poincar{\'e} supercharges on the superconformal primary $\hat{\cB}_{\sigma A}$,
\begin{equation}
    \begin{aligned}
        \underbrace{\hat{\cB}_{+A}}_{(B,+)_{2}}
        &\ \xrightarrow{\ Q^{4}\ }\ \widetilde{d}_{+A} \: , \\
        \underbrace{\hat{\cB}_{-A}}_{(B,-)_{2}}
        &\ \xrightarrow{\ Q^{4}\ }\ \widetilde{d}_{-A} \: .
    \end{aligned}
    \label{eq:app-displacement-CDI}
\end{equation}
We can verify directly from the multiplet content in table \ref{tab:multiplet} that these operators are conformal primaries and satisfy \eqref{eq:displacement-top-condition}.

First, acting with a special conformal generator $K_{i}$ on $\widetilde{d}_{\sigma A}$ would give a state of dimension three, Lorentz spin one, and R-symmetry spins $(0, 0)$. For the $(B,+)_{2}$ multiplet, the conformal primaries at dimension three have R-symmetry spins $(1, 0)$ and $(1, 1)$, while the conformal descendants at this dimension are first derivatives of the superconformal primary and have R-symmetry spins $(2, 0)$. There is therefore no dimension-three R-singlet state into which $K_{i}$ could map $\widetilde{d}_{+A}$, and hence $K_{i} \widetilde{d}_{+A} = 0$. The same argument applies to the $(B,-)_{2}$ multiplet upon exchanging the two R-symmetry factors.

Second, acting with a further Poincar{\'e} supercharge on $\widetilde{d}_{\sigma A}$ gives a state of dimension $9/2$. Since these multiplets contain no conformal primaries above $Q$-level four, the resulting state must be a linear combination of conformal descendants. The supersymmetry variation of $\widetilde{d}_{\sigma A}$ is therefore a tangential total derivative, as required by \eqref{eq:displacement-top-condition}.

We now normalize these operators. Let $\mathcal{Q}_{\sigma}$ denote a fixed combination of four Poincar{\'e} supercharges, with the appropriate index contractions to select the scalar R-singlet in the corresponding multiplet. We choose the phase of this operation so that $\widetilde{d}_{\sigma A}$ is Hermitian, and define
\begin{equation}
    \begin{aligned}
        | \widetilde{d}_{\sigma A} \rangle
        & = \mathcal{Q}_{\sigma} | \hat{\cB}_{\sigma A} \rangle \: , \\
        \mathcal{N}_{\sigma}
        & \equiv \langle \widetilde{d}_{\sigma A} |
        \widetilde{d}_{\sigma A} \rangle \: , \\
        \hat{d}_{\sigma A}
        & \equiv \mathcal{N}_{\sigma}^{-1/2} \widetilde{d}_{\sigma A} \: .
    \end{aligned}
    \label{eq:app-displacement-def-top}
\end{equation}
Since $Q^{\dagger} = S$ in radial quantization, the norm $\mathcal{N}_{\sigma}$ is fixed by the superconformal algebra and the unit normalization of the superconformal primary. It is strictly positive for the non-zero top component and independent of the copy label $A$. The remaining overall sign ambiguity in $\hat{d}_{\sigma A}$ is fixed in section \ref{sec:stward}.

The orthonormality of the superconformal primaries then implies
\begin{equation}
    \langle \hat{d}_{\sigma A}(\bm x)
    \hat{d}_{\tau B}(0) \rangle
    = \frac{\delta_{\sigma\tau} \delta_{AB}}{|\bm x|^{8}} \: .
    \label{eq:app-displacement-top-norm}
\end{equation}
In particular, although the top components of the $(B, +)_{2}$ and $(B, -)_{2}$ multiplets have identical bosonic quantum numbers, they are orthogonal because they belong to inequivalent representations of the full superconformal algebra.

We thus conclude that the displacement operator takes the form
\begin{equation}
    D(\bm x) = \sum_{\sigma = \pm} \sum_{A}
    \gamma_{\sigma A} \hat{d}_{\sigma A}(\bm x) \: ,
\end{equation}
where the sum includes all copies of the two types of multiplet, including any whose bulk-boundary couplings vanish. While the above representation-theoretic arguments identify the operators that can contribute to $D$, they do not determine their coefficients $\gamma_{\sigma A}$. These coefficients are fixed in section \ref{sec:ward} using the normal translation Ward identity, which relates them to the bulk-boundary couplings $\mu_{\sigma A}$ of the stress tensor multiplet primary.
\section{Details of the holographic calculation}
\label{app:holographic}

In this appendix, we provide further details of the supergravity calculation of the displacement two-point coefficient in section \ref{sec:holographic-shape}.
We first establish the regularity and uniqueness of the linearized solution \eqref{eq:sol_psi}.
We then give the details of the asymptotic Kaluza-Klein reduction, in particular the choice of gauge, the identification of the leading Kaluza-Klein modes and the quadratic correction to the metric reduction map.
Finally, we derive the coordinate transformation from the AdS$_{4}$ conformal frame to the flat conformal frame used in the main text.

\subsection{Regularity and uniqueness of the linearized solution}
\label{app:hol-regularity}

The linearized equations in section \ref{sec:holographic-shape} require that $U = h_{1} h_{2} \psi$ be harmonic on the quadrant $\Sigma$.
In that section, we identify the solution
\begin{equation}
    U(X,Y) = \frac{\pi^{2} \ell_{s}^{4}}{4} XY \: , \qquad
    \psi(X,Y) = \frac{\pi^{2} \ell_{s}^{4} XY}{4 h_{1} h_{2}} \: .
\end{equation}
We will verify that this solution has the required regularity properties in the interior of the geometry.

Away from the five-brane singularities, regularity where either internal sphere degenerates requires the profile $\psi$ to approach the corresponding axis smoothly.
In particular, we require
\begin{equation}
    \partial_{X} \psi |_{X=0} = 0 \: , \qquad
    \partial_{Y} \psi |_{Y=0} = 0 \: .
\end{equation}
Near a regular point on $X = 0$, the harmonic function $h_{1}$ vanishes linearly in $X$, while $h_{2}$ is even in $X$.
More explicitly, we have expansions of the form
\begin{equation}
    h_{1} = X a_{1}(Y) + O(X^{3}) \: , \qquad
    h_{2} = a_{2}(Y) + O(X^{2}) \: .
\end{equation}
Consequently, the factor of $X$ in the numerator of $\psi$ cancels the zero of $h_{1}$, giving
\begin{equation}
    \psi = \frac{\pi^{2} \ell_{s}^{4} Y}{4 a_{1}(Y) a_{2}(Y)} + O(X^{2}) \: ,
\end{equation}
which is finite and has vanishing first derivative with respect to $X$ at $X = 0$.
The analogous argument applies at $Y = 0$, with the roles of $h_{1}$ and $h_{2}$ exchanged.

The perturbation must also be regular at the origin, where both internal spheres degenerate. Near the origin, the harmonic functions are respectively odd in $X$ and even in $Y$, and even in $X$ and odd in $Y$. Expanding \eqref{eq:gensolh1h2} gives
\begin{equation}
    \begin{split}
        h_{1} & =
        \frac{\ell_{s}^{2}}{\sqrt{g}} X \left( \frac{\pi}{2} + \frac{c}{l} \right) + O(r^{3}) \: , \\
        h_{2} & =
        \ell_{s}^{2} \sqrt{g} Y \left( \frac{\pi}{2} + \frac{d}{k} \right) + O(r^{3}) \: .
    \end{split}
\end{equation}
It follows that
\begin{equation}
    \lim_{r \rightarrow 0} \psi = \frac{\pi^{2} / 4}{\left( \frac{\pi}{2} + \frac{c}{l} \right) \left( \frac{\pi}{2} + \frac{d}{k} \right)} \: .
\end{equation}
The factors of $X$ and $Y$ in $h_1h_2$ cancel those in the numerator of $\psi$, leaving a smooth function of $X^2$ and $Y^2$ near the origin. In particular, $\psi$ differs from the above limiting value by $O(r^2)$.

Finally, we require that the perturbation introduce no additional singular source at either five-brane location.
Defining
\begin{equation}
    \rho_{\text{D}}^{2} = (X-l)^{2} + Y^{2} \: , \qquad
    \rho_{\text{NS}}^{2} = X^{2} + (Y-k)^{2} \: ,
\end{equation}
the background harmonic functions have logarithmic singularities,
\begin{equation}
    h_{1} \sim\frac{c \ell_{s}^{2}}{4 \sqrt{g}} \log \left( \frac{4l^{2}}{\rho_{\text{D}}^{2}} \right) \: , \qquad
    h_{2} \sim \frac{d \ell_{s}^{2} \sqrt{g}}{4} \log \left( \frac{4k^{2}}{\rho_{\text{NS}}^{2}} \right) \: ,
\end{equation}
near the D5-brane and NS5-brane poles, respectively.
In each case, the other harmonic function vanishes linearly in the coordinate normal to the corresponding axis.
Consequently,
\begin{equation}
    \psi = O\left( \frac{1}{|\log \rho_{\text{D}}|} \right)
    \quad (\rho_{\text{D}} \rightarrow 0)
    \: , \qquad
    \psi = O\left( \frac{1}{|\log\rho_{\text{NS}}|} \right)
    \quad (\rho_{\text{NS}} \rightarrow 0) \: .
\end{equation}
In particular, the relative metric perturbation tends to zero
at both five-brane poles. Moreover, the harmonic variable $U = h_{1} h_{2} \psi$ extends smoothly to both pole locations, so the linearized harmonic equation acquires no additional distributional source there.

We can also establish uniqueness within the class of solutions with the stated regularity and asymptotic properties.
Suppose that $\psi_{1}$ and $\psi_{2}$ are two such solutions, and define
\begin{equation}
    \delta U = h_{1} h_{2} (\psi_{1} - \psi_{2}) \: .
\end{equation}
Then $\delta U$ is harmonic in the quadrant, vanishes on both axes, and is bounded at the five-brane locations.
The common asymptotic boundary condition $\psi_{i} \rightarrow 1$, taken uniformly in the angular coordinate, implies that $\delta U = o(r^{2})$ at infinity.
By odd reflection across both axes, $\delta U$ can be extended to a harmonic function on the plane, with the possible bounded singularities at the reflected five-brane locations being removable.
An entire harmonic function with sub-quadratic growth is at most linear, while oddness under both reflections excludes any non-zero linear function.
Thus $\delta U = 0$, establishing uniqueness within this class of solutions.

\subsection{Asymptotic Kaluza-Klein reduction}
\label{app:hol-KK}

In this subsection, we establish the asymptotic reduction prescription used in section \ref{sec:holographic-shape} and determine the functions $A(t)$ and $P(t)$ of \eqref{eq:t_metric} through orders $t^{2}$ and $t^{4}$, respectively.
We first construct the reference geometry of \eqref{eq:hol-deformed-reference} and verify the asymptotic fall-offs of the discrepancies from this solution.
We then impose the leading Kaluza-Klein gauge conditions and identify the independent modes that can contribute to the quadratic reduction map.
Having established the tensor structure of the quadratic correction, we can apply the simplified prescription \eqref{eq:hol-profile-average} for the shape perturbation profile and determine the relation between $R$ and $t$.
Throughout, the shape deformation is treated to linear order in $\epsilon$, and asymptotic expansions are taken at fixed $u > 0$.

\subsubsection*{Reference geometry and asymptotic orders}

As explained in the main text, we expand about pure AdS$_{5} \times S^{5}$ with the same boundary metric $\eta_{\epsilon}$, asymptotic dilaton and five-form flux as the BCFT solution.
At $\epsilon = 0$, the reference solution is given by the harmonic functions \cite{Raamsdonk:2020tin}
\begin{equation}
    h_{1}^{\text{AdS}} = \frac{\pi \ell_{s}^{2}}{2 \sqrt{g}} X \left( 1 + \frac{r_{0}^{2}}{r^{2}} \right) \: , \qquad
    h_{2}^{\text{AdS}} = \frac{\pi \ell_{s}^{2} \sqrt{g}}{2} Y \left( 1 + \frac{r_{0}^{2}}{r^{2}} \right) \: .
    \label{eq:h1h2AdS}
\end{equation}
Here, $r_{0}^{2} = N/\pi$, and the common radius of the AdS$_{5}$ and $S^{5}$ factors in Einstein frame satisfies $\lads^{4} = 4 \pi N \ell_{s}^{4}$.
The corresponding Einstein frame metric is
\begin{equation}
    d\bar{s}_{10,0}^{2} = \lads^{2} \left[ \frac{dr^{2}}{r^{2}} + \frac{(r^{2} + r_{0}^{2})^{2}}{4r_{0}^{2} r^{2}} ds_{\text{AdS}_{4}}^{2} + ds_{S^{5}}^{2} \right] \: .
\end{equation}
The transformation from these slicing coordinates to the flat Fefferman-Graham coordinates of pure AdS$_{5}$ is
\begin{equation}
    z = \frac{2ur_{0}r}{r^{2} + r_{0}^{2}} \: , \qquad
    s = u \left( \frac{r^{2} - r_{0}^{2}}{r^{2} + r_{0}^{2}} \right) \: .
\end{equation}
We can incorporate the shape source into the reference solution by writing the four-dimensional flat metric in Gaussian normal coordinates as in \eqref{eq:Gaussian_coords}, keeping $z$ and the internal coordinates unchanged.
The resulting reference metric in the flat conformal frame is
\begin{equation}
    d\bar{s}_{10,\epsilon}^{2} = \frac{\lads^{2}}{z^{2}} \left[ dz^{2} + ds^{2} + (\delta_{ab} - 2 \epsilon s \bar{K}_{ab}) dv^{a} dv^{b} \right]
    + \lads^{2} ds_{S^{5}}^{2} + O(\epsilon^{2}) \: .
\end{equation}
Applying the preceding coordinate transformation gives the reference metric in the slicing coordinates,
\begin{equation}
    \begin{split}
        d\bar{s}_{10,\epsilon}^{2}
        & = \lads^{2} \frac{dr^{2}}{r^{2}} + \frac{\bar{f}_{4}^{2}}{u^{2}}
        \left[ du^{2} + (\delta_{ab} - 2 \epsilon u P_{\text{AdS}} \bar{K}_{ab}) dv^{a} dv^{b} \right]
        + \lads^{2} ds_{S^{5}}^{2} + O(\epsilon^{2}) \: , \\
        \bar{f}_{4}^{2} & = \frac{\lads^{2}(r^{2} + r_{0}^{2})^{2}}{4r_{0}^{2} r^{2}} \: , \qquad
        P_{\text{AdS}}(r) = \frac{r^{2} - r_{0}^{2}}{r^{2} + r_{0}^{2}} \: ,
    \end{split}
    \label{eq:hol-deformed-reference}
\end{equation}
where, writing $X = r \cos\theta$ and $Y = r \sin\theta$, the unit-radius $S^{5}$ metric is
\begin{equation}
    ds_{S^{5}}^{2} = d\theta^{2} + \cos^{2}\theta \: ds_{S_{1}^{2}}^{2} + \sin^{2}\theta \: ds_{S_{2}^{2}}^{2} \: .
\end{equation}
In particular, the factor $s/u$ multiplying the shape perturbation is precisely $P_{\text{AdS}}(r)$.
This reference geometry differs from the undeformed reference only by a change of non-compact coordinates at linear order in $\epsilon$, so it is compatible with the reduction map of \cite{Skenderis:2006uy}, which is covariant under such changes.
The reference dilaton is constant and the reference three-forms vanish; the reference five-form is unchanged by the deformation at linear order, since the volume element of the external metric is unchanged.

We use the metric discrepancy $\mathfrak{h}_{MN}^{(\epsilon)}$ defined in \eqref{eq:hol-metric-discrepancy} throughout,
with the conventions for asymptotic orders introduced in section \ref{sec:holographic-shape}.
Let $\bar{e}_{\hat{A}}^{(\epsilon)} = \bar{e}_{\hat{A}}^{(\epsilon)M} \partial_{M}$ denote a set of basis vectors which are orthonormal with respect to the reference metric,
\begin{equation}
    \bar{G}_{MN}^{(\epsilon)} \bar{e}_{\hat{A}}^{(\epsilon)M} \bar{e}_{\hat{B}}^{(\epsilon)N} = \delta_{\hat{A}\hat{B}} \: .
\end{equation}
The components of the metric discrepancy in this basis are
\begin{equation}
    \mathfrak{h}_{\hat{A}\hat{B}}^{(\epsilon)} = \bar{e}_{\hat{A}}^{(\epsilon)M} \bar{e}_{\hat{B}}^{(\epsilon)N} \mathfrak{h}_{MN}^{(\epsilon)} \: ,
\end{equation}
so a metric discrepancy of relative order $r^{-n}$ means that $\mathfrak{h}_{\hat{A}\hat{B}}^{(\epsilon)} = O(r^{-n})$.
We treat form-field discrepancies in the same way.

Since the non-linear reduction map involves covariant derivatives of the field discrepancies as well as products of the discrepancies themselves,
we must establish whether taking derivatives can weaken their asymptotic falloffs.
Consider first the directional derivative of a scalar function $F$ along an orthonormal basis vector,
\begin{equation}
    \partial_{\hat{A}} F \equiv \bar{e}_{\hat{A}}^{(\epsilon)M} \partial_{M} F \: .
\end{equation}
From the reference metric \eqref{eq:hol-deformed-reference}, the derivatives along the radial and AdS$_{4}$ directions are
\begin{equation}
    \begin{split}
        \partial_{\hat{r}} & = \frac{r}{\lads} \partial_{r} \: , \\
        \partial_{\hat{u}} & = \frac{u}{\bar{f}_{4}} \partial_{u} \: , \\
        \partial_{\hat{a}} & = \frac{u}{\bar{f}_{4}} \left( \delta_{a}{}^{b} + \epsilon u P_{\text{AdS}} \bar{K}_{a}{}^{b} \right) \partial_{v^{b}} + O(\epsilon^{2}) \: .
    \end{split}
\end{equation}
The radial derivative preserves the asymptotic order of a power of $r$, since $r \partial_{r} r^{-n} = -n r^{-n}$.
Meanwhile, since $\bar{f}_{4} \sim r$, the derivatives along the AdS$_{4}$ directions introduce a factor of $r^{-1}$ at fixed $u$.
The internal reference metric is that of a sphere of fixed radius $\lads$,
so derivatives along its orthonormal basis vectors introduce no additional powers of $r$.
Thus, for functions admitting smooth asymptotic expansions in inverse powers of $r$, none of these directional derivatives weakens the asymptotic falloff.

When taking covariant derivatives of a tensor, we must also account for the variation of the basis vectors themselves.
Writing $\omega_{\hat{A}\hat{B}}{}^{\hat{C}}$ for the connection coefficients in the orthonormal basis, defined by
\begin{equation}
    \bar{\nabla}_{\bar{e}_{\hat{A}}^{(\epsilon)}} \bar{e}_{\hat{B}}^{(\epsilon)}
    = \omega_{\hat{A}\hat{B}}{}^{\hat{C}} \bar{e}_{\hat{C}}^{(\epsilon)} \: ,
\end{equation}
we have, for example,
\begin{equation}
    (\bar{\nabla}_{\hat{A}} \mathfrak{h}^{(\epsilon)})_{\hat{B}\hat{C}}
    = \partial_{\hat{A}} \mathfrak{h}_{\hat{B}\hat{C}}^{(\epsilon)}
    - \omega_{\hat{A}\hat{B}}{}^{\hat{D}} \mathfrak{h}_{\hat{D}\hat{C}}^{(\epsilon)}
    - \omega_{\hat{A}\hat{C}}{}^{\hat{D}} \mathfrak{h}_{\hat{B}\hat{D}}^{(\epsilon)} \: .
\end{equation}
The connection coefficients of the reference metric in the above orthonormal basis (and a regular orthonormal basis on $S^{5}$) remain bounded as $r \rightarrow \infty$.
Consequently, the connection terms do not weaken the asymptotic falloff either.

We can therefore count the asymptotic orders of terms in the reduction map without assigning additional powers of $r$ to covariant derivatives.
In particular, a term involving a product of two discrepancies of relative order $r^{-2}$ is at most of relative order $r^{-4}$, irrespective of the number of covariant derivatives acting on them.

\subsubsection*{Asymptotic expansion of the ten-dimensional solution}

Recalling the definitions of $\alpha_{\text{D}}$, $\alpha_{\text{NS}}$ and $r_{0}$ in the main text, we introduce the combinations
\begin{equation}
    S_{\alpha} = \alpha_{\text{D}} + \alpha_{\text{NS}} = 2 r_{0}^{2} \: , \qquad
    \Delta_{\alpha} = \alpha_{\text{NS}} - \alpha_{\text{D}} \: , \qquad
    J_{\alpha} = \alpha_{\text{D}} l^{2} - \alpha_{\text{NS}} k^{2} \: .
\end{equation}
It is also convenient to define
\begin{equation}
    q_{1} = \frac{\pi \ell_{s}^{2}}{2\sqrt{g}} \: , \qquad
    q_{2} = \frac{\pi \ell_{s}^{2} \sqrt{g}}{2} \: , \qquad
    Y_{2}(\theta) = \cos(2\theta) \: .
\end{equation}

Writing $X = r \cos\theta$ and $Y = r \sin\theta$, the large $r$ expansions of the harmonic functions in \eqref{eq:gensolh1h2} are
\begin{equation}
    \begin{split}
        h_{1} & = q_{1} X \left[ 1 + \frac{\alpha_{\text{D}}}{r^{2}} + \frac{\alpha_{\text{D}} l^{2}}{3r^{4}} (2Y_{2} - 1) + O(r^{-6}) \right] \: , \\
        h_{2} & = q_{2} Y \left[ 1 + \frac{\alpha_{\text{NS}}}{r^{2}} -\frac{\alpha_{\text{NS}} k^{2}}{3r^{4}} (2Y_{2} + 1) + O(r^{-6}) \right] \: .
    \end{split}
\end{equation}
Consequently, their product satisfies
\begin{equation}
    \begin{split}
        \frac{h_{1} h_{2}}{q_{1} q_{2} XY}
        & = 1 + \frac{S_{\alpha}}{r^{2}} + \frac{M(\theta)}{r^{4}} + O(r^{-6}) \: , \\
        M(\theta) 
        & = \alpha_{\text{D}} \alpha_{\text{NS}} - \frac{\alpha_{\text{D}} l^{2} + \alpha_{\text{NS}} k^{2}}{3} + \frac{2}{3} J_{\alpha} Y_{2}(\theta) \: .
    \end{split}
\end{equation}
Using \eqref{eq:sol_psi}, we obtain
\begin{equation}
    \psi(r,\theta) = 1 - \frac{S_{\alpha}}{r^{2}} + \frac{S_{\alpha}^{2} - M(\theta)}{r^{4}} + O(r^{-6}) \: .
    \label{eq:disp-profile}
\end{equation}

We also require the leading corrections to the warp factors.
Recall the definitions
\begin{equation}
    W = \partial_{w} h_{1} \partial_{\bar{w}} h_{2} + \partial_{w} h_{2} \partial_{\bar{w}} h_{1} \: , \qquad
    N_{i} = 2h_{1} h_{2} |\partial_{w} h_{i}|^{2} - h_{i}^{2} W \: .
\end{equation}
The harmonic function expansions give
\begin{equation}
    \begin{split}
        W & = - q_{1} q_{2} S_{\alpha} \frac{XY}{r^{4}} \left[ 1 + \frac{2J_{\alpha}}{S_{\alpha} r^{2}} Y_{2} + O(r^{-4}) \right] \: , \\
        N_{i} & = \frac{q_{i}^{2} q_{1} q_{2}}{2} XY \left[ 1 + \frac{2S_{\alpha} + \Delta_{\alpha} Y_{2}}{r^{2}} + O(r^{-4}) \right] \: .
    \end{split}
\end{equation}
In particular, the dilaton, determined by the ratio $N_{2}/N_{1}$, receives no $O(r^{-2})$ correction.
Substituting into the Einstein frame warp factor formulas of \cite{Raamsdonk:2020tin}, we obtain
\begin{equation}
    \frac{4\rho^{2} r^{2}}{\lads^{2}} = 1 + \frac{1}{r^{2}} \left( \frac{J_{\alpha}}{S_{\alpha}} + \frac{\Delta_{\alpha}}{2} \right) Y_{2} + O(r^{-4}) \: ,
    \label{eq:hol-radial-expansion}
\end{equation}
\begin{equation}
    \begin{split}
        \frac{f_{1}^{2}}{\lads^{2} \cos^{2} \theta}
        & = 1 + \frac{1}{r^{2}} \left[ -\Delta_{\alpha} + \left( \frac{J_{\alpha}}{S_{\alpha}} - \frac{\Delta_{\alpha}}{2} \right) Y_{2} \right] + O(r^{-4}) \: , \\
        \frac{f_{2}^{2}}{\lads^{2} \sin^{2}\theta}
        & = 1 + \frac{1}{r^{2}}\left[ \Delta_{\alpha} + \left( \frac{J_{\alpha}}{S_{\alpha}} - \frac{\Delta_{\alpha}}{2} \right) Y_{2} \right] + O(r^{-4}) \: ,
    \end{split}
    \label{eq:hol-sphere-expansion}
\end{equation}
and
\begin{equation}
    f_{4}^{2} = \frac{\lads^{2} r^{2}}{4r_{0}^{2}} \left[ 1 + \frac{1}{r^{2}} \left( S_{\alpha} + \left(\frac{\Delta_{\alpha}}{2} - \frac{J_{\alpha}}{S_{\alpha}} \right) Y_{2} \right) + O(r^{-4}) \right] \: .
    \label{eq:hol-f4-expansion}
\end{equation}

Comparing \eqref{eq:disp-profile} with the large $r$ expansion of the reference profile in \eqref{eq:hol-deformed-reference},
\begin{equation}
    P_{\text{AdS}}(r) = 1 - \frac{S_{\alpha}}{r^{2}} + \frac{2r_{0}^{4}}{r^{4}} + O(r^{-6}) \: ,
\end{equation}
we obtain $\psi - P_{\text{AdS}} = O(r^{-4})$, as stated in \eqref{eq:hol-reference-shear-difference}.
Together with the warp factor expansions above, this establishes that $\mathfrak{h}_{MN}^{(\epsilon)} = O(r^{-2})_{\text{orth}}$, including at linear order in $\epsilon$.
In particular, the order $\epsilon$ discrepancy that would have been present had we used the undeformed reference geometry is absent.

\subsubsection*{Kaluza-Klein gauge}

The reduction map involves a harmonic expansion on the five-sphere of the reference geometry at fixed non-compact coordinates.
We denote its unit-radius metric by $\bar{g}_{\alpha\beta}$.
For functions $F(\theta)$ independent of the two-sphere coordinates, the normalized average is
\begin{equation}
    \langle F \rangle_{5} = \frac{16}{\pi} \int_{0}^{\pi/2} d\theta \: \sin^{2} \theta \cos^{2} \theta \: F \: , \qquad
    \langle 1 \rangle_{5} = 1 \: , \qquad 
    \langle Y_{2} \rangle_{5} = 0 \: .
    \label{eq:hol-round-average}
\end{equation}

In applying the reduction map of \cite{Skenderis:2006uy} through quadratic order, it is convenient to fix the internal de Donder-Lorentz gauge at leading order. The conditions on the metric discrepancy in this gauge are
\begin{equation}
    \bar{\nabla}^{\alpha} \mathfrak{h}^{(\epsilon)}_{(\alpha\beta)} = 0 \: , \qquad
    \bar{\nabla}^{\alpha} \mathfrak{h}^{(\epsilon)}_{\alpha A} = 0 \: ,
\end{equation}
where parentheses on internal indices in this equation
indicate the symmetric traceless part.

The gauge conditions can be imposed at leading order by the coordinate transformation
\begin{equation}
    \begin{split}
        r & = R + \frac{\Delta_{\alpha}}{2R} Y_{2}(\vartheta) + O(R^{-3}) \: , \\
        \theta & = \vartheta + \frac{\Delta_{\alpha}}{4R^{2}} \partial_{\vartheta} Y_{2}(\vartheta) + O(R^{-4}) \: .
    \end{split}
    \label{eq:hol-KK-gauge-change}
\end{equation}
The angular transformation removes the traceless part of the leading internal metric discrepancy, while the radial transformation ensures that no mixed radial-angular metric component is introduced at this order. The gauge conditions involve only the internal and mixed internal-external components of the metric discrepancy,
which are unaffected by the shape perturbation at linear order in $\epsilon$.
We can therefore use the same coordinate transformation as for the undeformed solution.

We compare the BCFT metric transformed according to \eqref{eq:hol-KK-gauge-change} with the reference metric \eqref{eq:hol-deformed-reference} written with coordinates $(R, \vartheta)$ in place of $(r, \theta)$.
In particular, the reference metric is still a direct product with a round $S^{5}$, and hence the average \eqref{eq:hol-round-average} is now taken over $\vartheta$ at fixed $R$. Defining
\begin{equation} \label{eq:Bq}
    B_{\alpha} \equiv \frac{J_{\alpha}}{S_{\alpha}} - \frac{3}{2} \Delta_{\alpha} \: , \qquad
    q(R) = \frac{B_{\alpha}}{R^{2}} \: ,
\end{equation}
the warp factor expansions \eqref{eq:hol-radial-expansion} to \eqref{eq:hol-f4-expansion} give
\begin{equation}
    \begin{split}
        G_{RR}^{(\epsilon)}
        & = \frac{\lads^{2}}{R^{2}} \left[ 1 + qY_{2} + O(R^{-4}) \right] \: , \\
        G_{\alpha\beta}^{(\epsilon)}
        & = \lads^{2} \left[(1 + qY_{2}) \bar{g}_{\alpha\beta} + O(R^{-4}) \right] \: , \\
        G_{ij}^{(\epsilon)}
        & = (1 - qY_{2}) \bar{G}_{ij}^{(\epsilon)} + O(R^{-4})_{\text{orth}}
        \: , \qquad i,j\in\{u,\bm v\}\: .
    \end{split}
    \label{eq:hol-leading-KK-gauge-metric}
\end{equation}
In these and subsequent formulas, $Y_{2} = Y_{2}(\vartheta)$.
The last line uses the fact that $\psi$ agrees with $P_{\text{AdS}}$ through order $R^{-2}$. 
At order $R^{-2}$, the internal metric discrepancy is therefore pure trace, and the mixed internal-external metric components vanish, so that both gauge conditions are satisfied. Moreover, the external metric discrepancy has no singlet part at this order, since its angular dependence is entirely proportional to $Y_{2}$.

For our purposes, it suffices to impose the gauge conditions at this leading order.
To see why, consider first the terms quadratic in the metric discrepancy in equation (3.30) of \cite{Skenderis:2006uy}.
Each of these terms involves at least one harmonic coefficient of either the traceless internal metric discrepancy or the mixed internal-external metric components, or a derivative of such a coefficient.
Since these components are of relative order $R^{-4}$ or smaller in our chosen coordinates, while the leading field discrepancies are of relative order $R^{-2}$,
the quadratic terms in equation (3.30) are suppressed by at least $R^{-6}$.

We must also check that imposing the gauge conditions at higher asymptotic orders would not affect the linear reduction map \eqref{eq:lin_met_dev}.
A further gauge transformation at relative order $R^{-4}$, generated by a vector field $\xi^{M}$, changes the metric discrepancy according to
\begin{equation}
    \delta_{\xi} \mathfrak{h}_{MN}^{(\epsilon)}
    = \bar{\nabla}_{M} \xi_{N} + \bar{\nabla}_{N} \xi_{M} + O(R^{-6})_{\text{orth}} \: .
\end{equation}
Since the reference geometry is a direct product, the corresponding changes in the spherical averages entering the linear reduction map are
\begin{equation}
    \begin{split}
        \delta_{\xi} \langle \mathfrak{h}_{AB}^{(\epsilon)} \rangle_{5}
        & = \bar{\nabla}_{A} \langle \xi_{B} \rangle_{5} + \bar{\nabla}_{B} \langle \xi_{A} \rangle_{5} + O(R^{-6})_{\text{orth}} \: , \\
        \delta_{\xi} \langle \bar{G}^{\alpha\beta} \mathfrak{h}_{\alpha\beta}^{(\epsilon)} \rangle_{5}
        & = 2 \langle \bar{\nabla}_{\alpha} \xi^{\alpha} \rangle_{5} + O(R^{-6}) \: .
    \end{split}
\end{equation}
Since the reference geometry is a direct product,
the non-compact components $\xi_{A}$ enter the transformations of the internal and mixed metric components only through $\partial_{\alpha}\xi_{A}$.
Their singlet parts therefore play no role in imposing the internal gauge conditions at this order,
and we may take $\langle \xi_{A} \rangle_{5} = 0$.
Moreover, the integral of a divergence over the five-sphere vanishes.
Thus, further gauge fixing does not affect either of the spherical averages through the required asymptotic order,
and we need not determine the corresponding coordinate transformation explicitly.

\subsubsection*{Dilaton and three-form discrepancies}

The reduction map of \cite{Skenderis:2006uy} was derived in the metric and five-form sector of type IIB supergravity.
We must therefore establish whether the additional supergravity fields are relevant to this map through order $R^{-4}$. The axion vanishes in the solutions considered here, and the expansion of $N_{2}/N_{1}$ given above implies that the dilaton fluctuation is $O(r^{-4})$. For the three-form fields, we use the conventions of appendix B of \cite{Raamsdonk:2020tin}, writing
\begin{equation}
    H_{3} = \omega_{1} \wedge db_{1} \: , \qquad
    F_{3} = \omega_{2} \wedge db_{2} \: ,
\end{equation}
where $\omega_{i}$ are the unit two-sphere volume forms and
\begin{equation}
    b_{1} = 2h_{2}^{\text{D}} + \frac{2 h_{1}^{2} h_{2} \mathcal{X}}{N_{1}} \: , \qquad
    b_{2} = - 2 h_{1}^{\text{D}} + \frac{2 h_{1} h_{2}^{2} \mathcal{X}}{N_{2}} \: , \qquad
    \mathcal{X} = i (\partial_{w} h_{1} \partial_{\bar{w}} h_{2} - \partial_{w} h_{2} \partial_{\bar{w}} h_{1}) \: .
\end{equation}
Here $h_{i}^{\text{D}}$ are harmonic duals, defined so that $\mathcal{A}_{1} = (h_{1}^{\text{D}} + i h_{1})/2$ and $\mathcal{A}_{2} = (h_{2} - i h_{2}^{\text{D}})/2$ are holomorphic.
With a convenient choice of the additive constants in the harmonic duals, the asymptotic expansions are
\begin{equation}
    \begin{split}
        h_{1}^{\text{D}} & = - q_{1} Y \left(1 - \frac{\alpha_{\text{D}}}{r^{2}} + O(r^{-4}) \right) \: , \\
        h_{2}^{\text{D}} & = q_{2} X \left(1 - \frac{\alpha_{\text{NS}}}{r^{2}} + O(r^{-4}) \right) \: , \\
        \mathcal{X} & = - \frac{q_{1} q_{2}}{2} \left(1 + \frac{\Delta_{\alpha} Y_{2}}{r^{2}} + O(r^{-4}) \right) \: .
    \end{split}
\end{equation}
Using the expansions of $h_{i}$ and $N_{i}$, it follows that
\begin{equation}
    \begin{split}
        \frac{2 h_{1}^{2} h_{2} \mathcal{X}}{N_{1}}
        & = - 2 q_{2} X \left(1 - \frac{\alpha_{\text{NS}}}{r^{2}} + O(r^{-4}) \right) \: , \\
        \frac{2 h_{1} h_{2}^{2} \mathcal{X}}{N_{2}}
        & = - 2 q_{1} Y \left(1 - \frac{\alpha_{\text{D}}}{r^{2}} + O(r^{-4}) \right) \: .
    \end{split}
\end{equation}
The $O(r)$ and $O(r^{-1})$ terms in $b_{1}, b_{2}$ thus
cancel, leaving
\begin{equation}
    b_{1}, \: b_{2} = O(r^{-3}) \: , \qquad
    H_{3} , \: F_{3} = O(r^{-3})_{\text{orth}} \: .
\end{equation}
These estimates extend to the loci where the two-spheres shrink: near $X = 0$ and $Y = 0$ respectively, $b_{1}$ and $b_{2}$ vanish cubically in the normal coordinate.

The map of \cite{Skenderis:2006uy} is obtained by reducing the ten-dimensional equations and performing field redefinitions to bring the resulting five-dimensional equations into canonical form.
We must check both that the additional fields do not modify the equations used in this derivation at the relevant order and that they do not contribute explicitly to the metric map.

Consider first the ten-dimensional Einstein equation and five-form Bianchi identity, which take the schematic form
\begin{equation}
    \begin{split}
        R_{MN} & \sim (F_{5}^{2})_{MN} + \partial_{M} \phi \partial_{N} \phi
        + e^{-\phi} (H_{3}^{2})_{MN} + e^{\phi}(F_{3}^{2})_{MN} \: , \\
        dF_{5} &\sim H_{3} \wedge F_{3} \: ,
    \end{split}
\end{equation}
where all fields are those of the BCFT solution, and we have suppressed numerical coefficients and trace subtractions. Each of the additional terms is quadratic in the three-form field strengths or the dilaton gradient. Since the AdS$_{5} \times S^{5}$ reference solution satisfies
\begin{equation}
    \bar{H}_{3} = \bar{F}_{3} = 0 \: , \qquad d\bar{\phi} = 0 \: ,
\end{equation}
the three-form field strengths coincide with their discrepancies from the reference solution, while $d\phi = d\varphi$, where $\varphi \equiv \phi-\bar{\phi}$. The asymptotic falloffs established above therefore imply
\begin{equation}
    \begin{split}
        (H_{3}^{2})_{MN} \:, \: (F_{3}^{2})_{MN} \:, \: H_{3} \wedge F_{3} = O(R^{-6})_{\text{orth}} \: , \qquad
       \partial_{M} \varphi \partial_{N} \varphi & = O(R^{-8})_{\text{orth}} \: .
    \end{split}
\end{equation}
Thus, through the asymptotic order $R^{-4}$ of interest here, the metric and five-form of the BCFT solution satisfy the same ten-dimensional equations as those used to derive the reduction map of \cite{Skenderis:2006uy}.

It remains to exclude possible additional terms in the reduction map itself. Schematically, writing $\Delta \mathcal{X}$ for the collection of ten-dimensional field discrepancies from the reference solution, the full reduction map takes the form
\begin{equation}
    G^{(5)}_{AB} = \bar{G}_{AB}^{(\epsilon)} + \mathcal{L}_{AB}[\mathfrak{h}^{(\epsilon)}] + \mathcal{Q}_{AB}[\Delta\mathcal{X},\Delta\mathcal{X}] + \ldots \: .
\end{equation}
The linear term $\mathcal{L}_{AB}[\mathfrak{h}^{(\epsilon)}]$ depends only on the metric discrepancy, as in \eqref{eq:lin_met_dev}, so any explicit dependence on the three-form fields or dilaton must arise through quadratic or higher order terms. The metric discrepancies are of order $R^{-2}$ or smaller, and we will show below that the same is true of the five-form discrepancies.
Since the three-form and dilaton discrepancies are of order $R^{-3}$ and $R^{-4}$ respectively, even mixed quadratic terms involving these fields can contribute only at orders
\begin{equation}
    \begin{split}
        O(R^{-3}) \times O(R^{-2}) & = O(R^{-5}) \: , \\
        O(R^{-4}) \times O(R^{-2}) & = O(R^{-6}) \: ,
    \end{split}
\end{equation}
respectively, or at more suppressed orders, since covariant derivatives do not weaken the asymptotic fall-offs in the reference orthonormal frame. 
Combining these observations, we may apply the reduction map of \cite{Skenderis:2006uy} through order $R^{-4}$, retaining only the metric and five-form discrepancies. 
The effects of the additional fields on the ten-dimensional background are already incorporated in the solution to which we apply this map.

\subsubsection*{Five-form discrepancy and identification of the leading Kaluza-Klein mode}

To identify the independent Kaluza-Klein modes at order $R^{-2}$, we must supplement the metric expansion \eqref{eq:hol-leading-KK-gauge-metric} with the corresponding five-form expansion.
For the five-form we again use appendix B of \cite{Raamsdonk:2020tin}, in which the component with four indices in AdS$_{4}$ and one in $\Sigma$ is expressed in terms of a function $j_{1}$ as\footnote{We use the Lorentzian type IIB form-field conventions of \cite{Raamsdonk:2020tin}, with the Euclidean solution understood by analytic continuation. The corresponding continuation factors cancel in the ratios of five-form components considered below.}
\begin{equation}
    F_{5} \big|_{\text{AdS}_{4} \times \Sigma} = - 4 \omega_{\text{AdS}_{4}} \wedge dj_{1} \: , \qquad
    j_{1} = 3 \mathcal{C} + 3 \bar{\mathcal{C}} - 3 \mathcal{D} + \frac{h_{1} h_{2} \mathcal{X}}{W} \: ,
\end{equation}
where
\begin{equation}
    \partial_{w} \mathcal{C} = \mathcal{A}_{1} \partial_{w} \mathcal{A}_{2} - \mathcal{A}_{2} \partial_{w} \mathcal{A}_{1} \: , \qquad
    \mathcal{D} = \bar{\mathcal{A}}_{1} \mathcal{A}_{2} + \mathcal{A}_{1} \bar{\mathcal{A}}_{2} \: .
\end{equation}
The shape perturbation leaves the form fields unchanged at linear order. One can verify that the Hodge dual of the five-form depends on the slice metric from the AdS-slicing only through the slice volume form. The tracelessness of the metric perturbation ensures that this volume form is unchanged at linear order, and hence that the five-form self-duality condition remains satisfied without perturbing $F_{5}$.

The asymptotic expansions of the holomorphic functions are
\begin{equation}
    \mathcal{A}_{1} = \frac{i q_{1}}{2} \left( w + \frac{\alpha_{\text{D}}}{w} + O(w^{-3}) \right) \: , \qquad
    \mathcal{A}_{2} = - \frac{i q_{2}}{2} \left(w - \frac{\alpha_{\text{NS}}}{w} + O(w^{-3}) \right) \: .
\end{equation}
Substituting these expansions into the defining equation for $\mathcal{C}$ gives
\begin{equation}
    \partial_{w} \mathcal{C}
    = \frac{q_{1} q_{2} S_{\alpha}}{2w} + O(w^{-3}) \: ,
\end{equation}
and hence
\begin{equation}
    \mathcal{C} + \bar{\mathcal{C}}
    = q_{1} q_{2} S_{\alpha} \log(r) + O(1) \: .
\end{equation}
The logarithmic term is independent of the angular coordinate. Meanwhile, $\mathcal{D} = - q_{1} q_{2} r^{2} / 2 + O(1)$, and
\begin{equation}
    \frac{h_{1} h_{2} \mathcal{X}}{W}
    = \frac{q_{1} q_{2}}{2 S_{\alpha}} \left[ r^{4} + r^{2} \left( S_{\alpha} + \left( \Delta_{\alpha} - \frac{2J_{\alpha}}{S_{\alpha}} \right) Y_{2} \right) + O(1) \right] \: .
\end{equation}
Thus
\begin{equation}
    j_{1} = \frac{q_{1} q_{2}}{2 S_{\alpha}} \left[ r^{4} + r^{2} \left( 4 S_{\alpha} + \left( \Delta_{\alpha} - \frac{2 J_{\alpha}}{S_{\alpha}} \right) Y_{2} \right) + O(\log(r)) \right] \: .
\end{equation}
Applying coordinate transformation \eqref{eq:hol-KK-gauge-change} gives
\begin{equation} \label{eq:j1}
    j_{1} = \frac{q_{1} q_{2}}{2 S_{\alpha}} \left[ R^{4} + R^{2} (4 S_{\alpha} - 2 B_{\alpha} Y_{2}) + O(\log(R)) \right] \: .
\end{equation}

Let $e_{\hat{A}}$ and $\bar{e}_{\hat{A}}$ denote orthonormal basis vectors with respect to the full BCFT metric and the reference metric, respectively. We define the corresponding five-form components with four indices along the AdS$_{4}$ slices and one along the radial direction by
\begin{equation}
    \begin{split}
        \mathcal{F} & \equiv F_{5}(e_{\hat{u}}, e_{\hat{v}^{1}}, e_{\hat{v}^{2}}, e_{\hat{v}^{3}}, e_{\hat{R}}) \: , \\
        \bar{\mathcal{F}} & \equiv \bar{F}_{5}(\bar{e}_{\hat{u}}, \bar{e}_{\hat{v}^{1}}, \bar{e}_{\hat{v}^{2}}, \bar{e}_{\hat{v}^{3}}, \bar{e}_{\hat{R}}) \: .
    \end{split}
\end{equation}
Evaluating $F_{5} |_{\text{AdS}_{4} \times \Sigma} = - 4 \omega_{\text{AdS}_{4}} \wedge dj_{1}$ on the orthonormal basis vectors introduces a factor of $f_{4}^{-1}$ for each slice index and a factor of $(G_{RR}^{(\epsilon)})^{-1/2}$ for the radial index. Recall that the shape perturbation leaves the slice volume form unchanged at linear order. Thus, to the required order, we have
\begin{equation}
    \mathcal{F} = - \frac{4 \partial_{R} j_{1}}{f_{4}^{4} \sqrt{G_{RR}^{(\epsilon)}}} \: , \qquad
    \bar{\mathcal{F}} = - \frac{4 \partial_{R} \bar{j}_{1}}{\bar{f}_{4}^{4} \sqrt{\bar{G}_{RR}^{(\epsilon)}}} \: .
\end{equation}

Differentiating the asymptotic expansion of $j_{1}$ at fixed $\vartheta$, and recalling that $q = B_{\alpha} / R^{2}$, gives
\begin{equation}
    \partial_{R} j_{1} = \frac{2 q_{1} q_{2}}{S_{\alpha}} R^{3} \left[ 1 + \frac{2 S_{\alpha}}{R^{2}} - q Y_{2} + O(R^{-4}) \right] \: .
\end{equation}
For the reference solution, evaluating $\bar{j}_{1}$ using the harmonic functions \eqref{eq:h1h2AdS} amounts to setting $\Delta_{\alpha} = J_{\alpha} = 0$ in the asymptotic expansion \eqref{eq:j1}, with $S_{\alpha} = 2 r_{0}^{2}$ unchanged. Thus,
\begin{equation}
    \bar{j}_{1} = \frac{q_{1} q_{2}}{2 S_{\alpha}} \left[ R^{4} + 4 S_{\alpha} R^{2} + O(\log(R)) \right] \: ,
\end{equation}
and hence
\begin{equation}
    \partial_{R} \bar{j}_{1} = \frac{2 q_{1} q_{2}}{S_{\alpha}} R^{3} \left[ 1 + \frac{2 S_{\alpha}}{R^{2}} + O(R^{-4}) \right] \: .
\end{equation}
Taking the ratio of these expressions, we obtain
\begin{equation}
    \frac{\partial_{R} j_{1}}{\partial_{R} \bar{j}_{1}} = 1 - q Y_{2} + O(R^{-4}) \: .
\end{equation}
Meanwhile, the metric expansion \eqref{eq:hol-leading-KK-gauge-metric} gives
\begin{equation}
    \frac{f_{4}^{4} \sqrt{G_{RR}^{(\epsilon)}}}
    {\bar{f}_{4}^{4} \sqrt{\bar{G}_{RR}^{(\epsilon)}}}
    = (1 - q Y_{2})^{2} (1 + q Y_{2})^{1/2} + O(R^{-4})
    = 1 - \frac{3}{2} q Y_{2} + O(R^{-4}) \: .
\end{equation}
Combining these results, we find
\begin{equation}
    \begin{split}
        \frac{\mathcal{F}}{\bar{\mathcal{F}}}
        & = \frac{\partial_{R} j_{1}}{\partial_{R} \bar{j}_{1}} \frac{\bar{f}_{4}^{4} \sqrt{\bar{G}_{RR}^{(\epsilon)}}}
        {f_{4}^{4} \sqrt{G_{RR}^{(\epsilon)}}} \\
        & = \frac{1 - q Y_{2} + O(R^{-4})}{1 - \frac{3}{2} q Y_{2} + O(R^{-4})}
        = 1 + \frac{1}{2} q Y_{2} + O(R^{-4}) \: .
    \end{split}
\end{equation}

By self-duality, this is also the ratio of the coefficients of the internal five-forms when expressed in terms of their respective metric volume forms. To express both five-forms in terms of the reference volume form, we must additionally account for the ratio of the volume forms on $S^{5}$ at fixed $R$. From \eqref{eq:hol-leading-KK-gauge-metric}, this ratio is $(1 + q Y_{2})^{5/2} + O(R^{-4}) = 1 + 5 q Y_{2} / 2 + O(R^{-4})$. We therefore obtain
\begin{equation}
    F_{5} \big|_{S^{5}}
        = \frac{\mathcal{F}}{\bar{\mathcal{F}}}
        \left[1 + \frac{5}{2} q Y_{2} + O(R^{-4}) \right] \bar{F}_{5} \big|_{S^{5}} = \left[ 1 + 3 q Y_{2} + O(R^{-4}) \right] \bar{F}_{5} \big|_{S^{5}} \: .
    \label{eq:hol-leading-KK-fiveform}
\end{equation}

Having determined the purely external and purely internal components of the five-form, we now consider those with both AdS$_{5}$ and $S^{5}$ indices. The component with four external indices and one internal index is
\begin{equation}
    - 4 \omega_{\text{AdS}_{4}} \wedge d_{S^{5}} j_{1} \: , \qquad
    d_{S^{5}} j_{1} = - \frac{q_{1} q_{2} B_{\alpha}}{S_{\alpha}} R^{2} dY_{2} + \ldots \: ,
\end{equation}
where $d_{S^{5}}$ denotes the exterior derivative along the five-sphere at fixed $R$. The angular dependence is thus entirely given by the gradient of the scalar harmonic $Y_{2}$. Moreover, its coefficient is fixed by the same quantity $B_{\alpha}$ that determines the purely external and internal components at this order. The remaining mixed component, with one external and four internal indices, is fixed by self-duality and has angular dependence given by the Hodge dual of $dY_{2}$ on the round five-sphere. In the reference orthonormal frame, the four slice indices in this expression supply a factor $O(R^{-4})$, while the internal frame has fixed radius, so the mixed five-form discrepancy is of order $R^{-2}$.
The mixed components therefore introduce no additional independent Kaluza-Klein modes at this order.
Together with the purely external and purely internal components above, this also establishes the required falloff of the five-form discrepancy.

We can now identify the leading physical Kaluza-Klein mode
using \cite{Skenderis:2006uy} (see equations (3.4), (3.5), and (4.1) through (4.4)).
For this purpose set $\lads = 1$ and use their five-form convention, in which the background internal five-form is the unit sphere volume form. 
At leading order in our Kaluza-Klein gauge, the variables $\hat{\pi}^{(2)}$ and $\hat{b}^{(2)}$ of \cite{Skenderis:2006uy} are defined by expanding the internal metric trace and the internal five-form discrepancy in terms of $Y_{2}$ and its Laplacian, respectively:
\begin{equation}
    \begin{split}
        \bar{G}^{\alpha\beta} \mathfrak{h}_{\alpha\beta}^{(\epsilon)}
        & = \hat{\pi}^{(2)} Y_{2} + O(R^{-4}) \: , \\
        F_{5} \big|_{S^{5}} - \bar{F}_{5} \big|_{S^{5}}
        & = \left[ \hat{b}^{(2)} \bar{\nabla}^{2} Y_{2} + O(R^{-4}) \right] \bar{F}_{5} \big|_{S^{5}} \: .
    \end{split}
\end{equation}
Here $\bar{\nabla}^{2}$ is the Laplacian on the round unit five-sphere.

Since $\bar{\nabla}^{2} Y_{2} = - 12 Y_{2}$, equations \eqref{eq:hol-leading-KK-gauge-metric} and \eqref{eq:hol-leading-KK-fiveform} give
\begin{equation}
    \hat{\pi}^{(2)} = 5q + O(R^{-4}) \: , \qquad
    \hat{b}^{(2)} = - \frac{q}{4} + O(R^{-4}) \: .
\end{equation}
The hatted quantities defined in equations (3.11) and (3.14) of \cite{Skenderis:2006uy} are gauge-invariant combinations of the coefficients in the harmonic expansion of the ten-dimensional fields. Since the internal metric discrepancy is pure trace at order $R^{-2}$ in our chosen gauge, the additional terms in these combinations vanish at this order. The scalar combinations of equation (4.2) of \cite{Skenderis:2006uy} are therefore
\begin{equation}
    \hat{s}^{(2)}
    = \frac{\hat{\pi}^{(2)} - 60\hat{b}^{(2)}}{80}
    = \frac{q}{4} + O(R^{-4}) \: , \qquad
    \hat{t}^{(2)}
    = \frac{\hat{\pi}^{(2)} + 20 \hat{b}^{(2)}}{80}
    = O(R^{-4}) \: .
    \label{eq:hol-leading-scalar-mode}
\end{equation}

To establish that $\hat{s}^{(2)}$ is the only independent mode present at order $R^{-2}$, we must also consider the massive graviton defined in equation (4.3) of \cite{Skenderis:2006uy}. Let $n_{A}$ be the outward-pointing unit radial covector of the reference metric and $\bar{D}$ its covariant derivative. Using \eqref{eq:hol-leading-KK-gauge-metric} and $q \propto R^{-2}$, we have, in units $\lads = 1$,
\begin{equation} \label{eq:rad_Hess}
    \begin{split}
        \hat{h}^{(2)}_{AB}
        & = q (2 n_{A} n_{B} - \bar{G}_{AB}^{(\epsilon)}) + O(R^{-4})_{\text{orth}} \: , \\
        \bar{D}_{A} \bar{D}_{B} q
        & = q (6 n_{A} n_{B} - 2 \bar{G}_{AB}^{(\epsilon)}) + O(R^{-4})_{\text{orth}} \: .
    \end{split}
\end{equation}
Since $\frac{2}{5} \hat{\pi}^{(2)} - 12\hat{b}^{(2)} = 5q + O(R^{-4})$, the traceless massive graviton combination in equation (4.3) of \cite{Skenderis:2006uy} is proportional to
\begin{equation}
    \hat{h}^{(2)}_{(AB)} - \frac{1}{3} \bar{D}_{(A} \bar{D}_{B)} q = O(R^{-4})_{\text{orth}} \: ,
\end{equation}
where parentheses denote the symmetric traceless part. Thus the massive graviton vanishes at order $R^{-2}$. Furthermore, the internal metric is pure trace, the mixed metric components vanish, and the remaining five-form components are fixed as described above. Hence the dimension-two scalar $\hat{s}^{(2)}$ is the only independent Kaluza-Klein mode that can be non-zero at order $R^{-2}$. Moreover, its asymptotic expansion contains no $R^{-2} \log R$ term, so the scalar is in its normalizable branch, with vanishing source for the corresponding dimension-two bulk operator.

\subsubsection*{Quadratic correction to the metric reduction}

The preceding analysis shows that the dimension-two scalar is the only independent Kaluza-Klein mode that can enter the metric reduction map at quadratic order through relative order $R^{-4}$.
Moreover, in our leading Kaluza-Klein gauge the quadratic gauge-completion terms in equation (3.30) of \cite{Skenderis:2006uy} are subleading.
Combining equations (3.30) and (4.15) of that reference thus gives \eqref{eq:hol-relevant-nonlinear-KK-map}, with the linear part given by \eqref{eq:lin_met_dev} and the remaining correction quadratic in the dimension-two scalar.
Since the leading internal metric trace is proportional to $Y_{2}$, its singlet part $\pi^{(0)}$ is $O(R^{-4})$.
We now establish that the quadratic correction has the same tensor structure as the reference metric for indices along the slices.

Write $\mathcal{S}$ for the leading dimension-two scalar in the harmonic normalization of \cite{Skenderis:2006uy}. Our harmonic satisfies $\langle Y_{2}^{2} \rangle_{5} = 1/4$, whereas the degree-two harmonics of that reference have squared norm $1/24$ with respect to the normalized sphere measure (see their equation (B.10)). Thus, the corresponding normalized harmonic is $Y_{2} / \sqrt{6}$, and
\begin{equation}
    \mathcal{S} = \frac{\sqrt{6}}{4} q + O(R^{-4}) \: .
\end{equation}
In units $\lads = 1$, equation (4.15) of \cite{Skenderis:2006uy} then gives the quadratic metric correction
\begin{equation}
    \mathcal{Q}_{AB} = 
    - \frac{1}{12} \bigg[ \frac{2}{9} \bar{D}_{A} \bar{D}^{C} \mathcal{S} \bar{D}_{B} \bar{D}_{C} \mathcal{S} - \frac{10}{3} \mathcal{S} \bar{D}_{A} \bar{D}_{B} \mathcal{S} + \left( \frac{10}{9} (\bar{D} \mathcal{S})^{2} - \frac{32}{9} \mathcal{S}^{2} \right) \bar{G}_{AB}^{(\epsilon)} \bigg] \: .
    \label{eq:hol-quadratic-graviton-map}
\end{equation}
Since $\mathcal{S} \propto R^{-2}$ at leading order, \eqref{eq:rad_Hess} gives
\begin{equation}
    \begin{split}
        \bar{D}_{A} \bar{D}_{B} \mathcal{S}
        & = \mathcal{S}(6n_{A} n_{B} - 2 \bar{G}_{AB}^{(\epsilon)})
        + O(R^{-4})_{\text{orth}} \: , \\
        \bar{D}_{A} \bar{D}^{C} \mathcal{S} 
        \bar{D}_{B} \bar{D}_{C} \mathcal{S}
        & = \mathcal{S}^{2}(12n_{A} n_{B} + 4 \bar{G}_{AB}^{(\epsilon)})
        + O(R^{-6})_{\text{orth}} \: , \\
        (\bar{D} \mathcal{S})^{2}
        & = 4 \mathcal{S}^{2} + O(R^{-6}) \: .
    \end{split}
\end{equation}
Substituting into \eqref{eq:hol-quadratic-graviton-map}, we obtain
\begin{equation}
    \mathcal{Q}_{AB}
    = \mathcal{S}^{2}
    \left( \frac{13}{9} n_{A} n_{B} -\frac{19}{27} \bar{G}_{AB}^{(\epsilon)} \right)
    + O(R^{-6})_{\text{orth}} \: .
\end{equation}
In particular, for indices along the AdS$_{4}$ slices, this gives
\begin{equation}
    \mathcal{Q}_{ij}
    = - \frac{19}{27} \mathcal{S}^{2} \bar{G}_{ij}^{(\epsilon)} + O(R^{-6})_{\text{orth}} \: ,
\end{equation}
establishing the tensor structure asserted in \eqref{eq:hol-slice-quadratic}. Moreover, the radial correction is independent of $\epsilon$, since both $\mathcal{S}$ and the radial component of the reference metric are independent of the shape deformation at this order, while the mixed components $\mathcal{Q}r_{Ri}$ vanish through relative order $R^{-4}$.

As a consequence of this tensor structure, the normalized shape perturbation profile obeys \eqref{eq:hol-profile-average}, as derived in the main text.
Neither $\pi^{(0)}$ nor the coefficient $\lambda_{\mathcal{Q}}$ needs to be determined explicitly.
The matter falloffs established above are also consistent with the use of \eqref{eq:_Tij_g4_vg0} for the holographic stress tensor: only the dimension-two scalar can contribute explicitly at the required order, and this contribution drops out of \eqref{eq:disp-response}.

\subsubsection*{Reduced metric coefficients}

To evaluate the average in \eqref{eq:hol-profile-average}, we must express $\psi$ in the coordinates $(R,\vartheta)$ used for the harmonic decomposition.
Under the coordinate transformation \eqref{eq:hol-KK-gauge-change}, \eqref{eq:disp-profile} becomes
\begin{equation}
    \psi = 1 - \frac{S_{\alpha}}{R^{2}} + \frac{S_{\alpha}^{2} - M(\vartheta) + S_{\alpha} \Delta_{\alpha} Y_{2}(\vartheta)}{R^{4}} + O(R^{-6}) \: .
\end{equation}
The additional term has vanishing spherical average. Hence,
\begin{equation}
    \langle M \rangle_{5} = \alpha_{\text{D}} \alpha_{\text{NS}} - \frac{\alpha_{\text{D}} l^{2} + \alpha_{\text{NS}} k^{2}}{3} \: , \qquad
    \langle \psi \rangle_{5} = 1 - \frac{S_{\alpha}}{R^{2}} + \frac{S_{\alpha}^{2} - \langle M \rangle_{5}}{R^{4}} + O(R^{-6}) \: ,
    \label{eq:hol-averaged-psi}
\end{equation}
and the reduced profile is
\begin{equation}
    P_{R}(R) = 1 - \frac{S_{\alpha}}{R^{2}} + \frac{S_{\alpha}^{2} - \langle M \rangle_{5}}{R^{4}} + o(R^{-4}) \: .
    \label{eq:hol-reduced-profile}
\end{equation}

To express the reduced profile in terms of the Fefferman-Graham radial coordinate $t$, we need the relation between $t$ and $R$ through relative order $R^{-2}$.

From \eqref{eq:hol-leading-KK-gauge-metric}, the spherical average of the radial component of the ten-dimensional metric is
\begin{equation}
    \langle G_{RR}^{(\epsilon)} \rangle_{5}
    = \frac{\lads^{2}}{R^{2}} \left[ 1 + O(R^{-4}) \right] \: ,
\end{equation}
since $\langle Y_{2} \rangle_{5} = 0$. Moreover, both the internal trace contribution and the quadratic scalar correction in \eqref{eq:hol-relevant-nonlinear-KK-map} are of relative order $R^{-4}$. Consequently, the radial component of the reduced metric satisfies
\begin{equation}
    G_{RR}^{(5)} = \frac{\lads^{2}}{R^{2}} \left[ 1 + O(R^{-4}) \right] \: .
\end{equation}
The shape perturbation affects only the tangential components of the ten-dimensional metric, while the internal metric trace is independent of $\epsilon$. The explicit tensor structure of $\mathcal{Q}_{AB}$ established above therefore shows that the same is true of the reduced metric through the required asymptotic order. In particular, the radial and $uu$ components are independent of $\epsilon$, and the mixed radial-slice components vanish to this order. The undeformed AdS$_{4}$ symmetry gives the common warp factor $\mathcal{A}(R)$ for the $uu$ and tangential components, establishing the parametrization \eqref{eq:t_metric} after introducing the radial coordinate $t$.

Comparing the radial component with that in \eqref{eq:t_metric}, we require
\begin{equation}
    \frac{dt^{2}}{t^{2}} = \frac{dR^{2}}{R^{2}} \left[ 1 + O(R^{-4}) \right] \: .
\end{equation}
The leading behavior of the warp factor is $\mathcal{A}(R) \sim \lads^{2}R^{2}/(4r_{0}^{2})$. Thus, requiring $A(t) \to 1$ as $t \to 0$ fixes the normalization of $t$ to be $t \sim 2r_{0}/R$. Integrating the above relation with this normalization gives
\begin{equation}
    t = \frac{2r_{0}}{R} \left[ 1 + O(R^{-4}) \right] \: , \qquad
    R^{-1} = \frac{t}{2r_{0}} + O(t^{5}) \: .
\end{equation}
In particular,
\begin{equation}
    R^{-2} = \frac{t^{2}}{4r_{0}^{2}} + O(t^{6}) \: , \qquad
    R^{-4} = \frac{t^{4}}{16r_{0}^{4}} + O(t^{8}) \: .
\end{equation}
The absence of a relative order $R^{-2}$ correction in the relation between $t$ and $R$ means that the subleading terms in this coordinate transformation do not affect the coefficient of $t^{4}$ in the shape perturbation profile.

Comparing our parametrization of the reduced metric with \eqref{eq:t_metric}, we identify
\begin{equation}
    P(t) = P_{R}(R(t)) \: , \qquad
    A(t) = \frac{t^{2}}{\lads^{2}} \mathcal{A}(R(t)) \: .
\end{equation}
Substituting the above expressions for $R^{-2}$ and $R^{-4}$ into \eqref{eq:hol-reduced-profile}, we obtain
\begin{equation}
    P(t) = 1 - \frac{S_{\alpha}}{4r_{0}^{2}} t^{2}
    + \frac{S_{\alpha}^{2} - \langle M \rangle_{5}}{16r_{0}^{4}} t^{4}
    + o(t^{4}) \: .
\end{equation}
Using $S_{\alpha} = 2r_{0}^{2}$ and the expression for $\langle M \rangle_{5}$ in \eqref{eq:hol-averaged-psi}, we recover the coefficient $p_{4}$ in \eqref{eq:disp-slice-profile}.

Finally, to determine $A(t)$ through order $t^{2}$, we only need $\mathcal{A}(R)$ through relative order $R^{-2}$. Recall that $\mathcal{A}(R) = \langle f_{4}^{2} \rangle_{5}[1 + O(R^{-4})]$. From \eqref{eq:hol-leading-KK-gauge-metric} and $\langle Y_{2} \rangle_{5} = 0$, we therefore have
\begin{equation}
    \mathcal{A}(R) = \bar{f}_{4}^{2}(R) \left[ 1 + O(R^{-4}) \right]
    = \frac{\lads^{2}R^{2}}{4r_{0}^{2}} \left[ 1 + \frac{S_{\alpha}}{R^{2}} + O(R^{-4}) \right] \: .
\end{equation}
It follows that
\begin{equation}
    A(t) = \frac{t^{2}}{\lads^{2}} \mathcal{A}(R(t))
    = 1 + \frac{t^{2}}{2} + O(t^{4}) \: .
\end{equation}
As a consistency check, this agrees with the standard Fefferman-Graham relation \cite{deHaro:2000vlm}
\begin{equation}
    g_{(2)ij} = - \frac{1}{2} \left(
        R_{ij}[g_{(0)}] - \frac{1}{6} R[g_{(0)}] g_{(0)ij}
    \right) = \frac{1}{2} g_{(0)ij} \: ,
\end{equation}
where the last equality uses the unit-radius AdS$_{4}$ boundary metric at $\epsilon = 0$. This completes the determination of the five-dimensional metric to the asymptotic order required in section~\ref{sec:holographic-shape}.

\subsection{Transformation to the flat conformal frame}
\label{app:hol-FG}

Here we derive the coordinate transformation used in the first part of the holographic extraction in section \ref{sec:holographic-shape}.
Starting from the reduced metric \eqref{eq:t_metric} with unspecified functions $A(t)$ and $P(t)$, we can determine the transformation to Fefferman-Graham coordinates in the flat conformal frame in terms of $A(t)$ alone.
We take the coordinate transformation to be of the form
\begin{equation}
    z = u \zeta(t) \: , \qquad
    s = u \sigma(t) \: ,
\end{equation}
leaving the tangential coordinates $v^{a}$ unchanged. We impose the asymptotic conditions
\begin{equation}
    \lim_{t \rightarrow 0} \frac{\zeta(t)}{t} = 1 \: , \qquad
    \sigma(0) = 1 \: ,
\end{equation}
so that near the boundary we have $z \sim ut$ and $s \sim u$, as required to recover the flat conformal frame. The shape perturbation in \eqref{eq:t_metric} affects only the tangential components, as verified by the reduction in the previous subsection.
The coordinate transformation can therefore be determined from the undeformed metric.

From \eqref{eq:t_metric}, the relevant components of the inverse five-dimensional metric are
\begin{equation}
    G^{tt} = \frac{t^{2}}{\lads^{2}} \: , \qquad
    G^{uu} = \frac{t^{2} u^{2}}{\lads^{2} A(t)} \: , \qquad
    G^{tu} = 0 \: .
\end{equation}
Under the coordinate transformation, these give
\begin{equation}
    \begin{split}
        G^{zz}
        & = \frac{t^{2} u^{2}}{\lads^{2}}
        \left( (\zeta')^{2} + \frac{\zeta^{2}}{A(t)} \right) \: , \\
        G^{zs}
        & = \frac{t^{2} u^{2}}{\lads^{2}}
        \left( \zeta' \sigma' + \frac{\zeta\sigma}{A(t)} \right) \: ,
    \end{split}
\end{equation}
where primes denote derivatives with respect to $t$.
Since the coordinate transformation does not introduce any mixed components involving the tangential directions, it remains to impose the Fefferman-Graham conditions
\begin{equation}
    G^{zz} = \frac{z^{2}}{\lads^{2}} \: , \qquad
    G^{zs} = 0 \: .
\end{equation}
Substituting the expressions above and choosing the branch compatible with $\zeta(t) \sim t$, we obtain \eqref{eq:hol-flat-FG-equations}, namely
\begin{equation}
    \frac{\zeta'}{\zeta}
    = \frac{1}{t} \sqrt{1 - \frac{t^{2}}{A(t)}} \: , \qquad
    \frac{\sigma'}{\sigma}
    = - \frac{t}{\sqrt{A(t)(A(t) - t^{2})}} \: .
\end{equation}

Using the expansion of $A(t)$ in \eqref{eq:hol-required-expansions}, the first differential equation gives $\zeta'/\zeta = 1/t - t/2 + O(t^{3})$.
The second gives $\sigma'/\sigma = -t + O(t^{5})$, as discussed in the main text.
Integrating with the prescribed asymptotic conditions yields
\begin{equation}
    \zeta(t) = t \left( 1 - \frac{t^{2}}{4} + O(t^{4}) \right) \: , \qquad
    \sigma(t) = 1 - \frac{t^{2}}{2} + \frac{t^{4}}{8} + O(t^{6}) \: .
\end{equation}

Finally, we verify that the resulting Fefferman-Graham metric has the required boundary metric. Writing the reduced metric in the form
\begin{equation}
    ds_{5}^{2}
    = \frac{\lads^{2}}{z^{2}}
    \left[ dz^{2} + g_{ij}(z,s) dx^{i} dx^{j} \right] \: ,
    \qquad x^{i} = (s,\bm v) \: ,
\end{equation}
we define the boundary metric by $g_{(0)ij} = \lim_{z \rightarrow 0} g_{ij}(z,s)$ at fixed $s > 0$.

Since the coordinate transformation leaves the tangential coordinates unchanged, comparison with \eqref{eq:t_metric} gives
\begin{equation}
    g_{ab}(z,s)
    = \frac{\zeta(t)^{2} A(t)}{t^{2}}
    \left[ \delta_{ab} - 2 \epsilon u P(t) \bar{K}_{ab} \right] + O(\epsilon^{2}) \: ,
\end{equation}
where $t$ and $u$ are understood as functions of $z$ and $s$. In the boundary limit at fixed $s > 0$, we have
\begin{equation}
    t \rightarrow 0 \: , \qquad
    u \rightarrow s \: , \qquad
    \frac{\zeta(t)^{2} A(t)}{t^{2}} \rightarrow 1 \: , \qquad
    P(t) \rightarrow 1 \: .
\end{equation}
Thus, the tangential components of the boundary metric are
\begin{equation}
    g_{(0)ab}
    = \delta_{ab} - 2 \epsilon s \bar{K}_{ab} + O(\epsilon^{2}) \: .
\end{equation}

For the normal component, applying the coordinate transformation to the inverse metric gives
\begin{equation}
    g^{ss}(z,s)
    = \frac{\lads^{2}}{z^{2}} G^{ss}
    = \frac{t^{2}}{\zeta(t)^{2}}
    \left( (\sigma')^{2}+\frac{\sigma^{2}}{A(t)} \right) \rightarrow 1 \qquad (t \rightarrow 0) \: .
\end{equation}
Since there are no mixed $sa$ components, we obtain $g_{(0)ss} = 1$ and $g_{(0)sa} = 0$. The boundary metric therefore agrees with $\eta_{\epsilon}$ in \eqref{eq:Gaussian_coords} through linear order in $\epsilon$, as required.

\bibliographystyle{JHEP}
\bibliography{references}

@article{Gaiotto:2008sa,
    author = "Gaiotto, Davide and Witten, Edward",
    title = "{Supersymmetric Boundary Conditions in N=4 Super Yang-Mills Theory}",
    eprint = "0804.2902",
    archivePrefix = "arXiv",
    primaryClass = "hep-th",
    doi = "10.1007/s10955-009-9687-3",
    journal = "J. Statist. Phys.",
    volume = "135",
    pages = "789--855",
    year = "2009"
}

@article{Billo:2016cpy,
    author = "Bill{\`o}, Marco and Gon{\c{c}}alves, Vasco and Lauria, Edoardo and Meineri, Marco",
    title = "{Defects in conformal field theory}",
    eprint = "1601.02883",
    archivePrefix = "arXiv",
    primaryClass = "hep-th",
    doi = "10.1007/JHEP04(2016)091",
    journal = "JHEP",
    volume = "04",
    pages = "091",
    year = "2016"
}

@article{Dumitrescu:2011iu,
    author = "Dumitrescu, Thomas T. and Seiberg, Nathan",
    title = "{Supercurrents and Brane Currents in Diverse Dimensions}",
    eprint = "1106.0031",
    archivePrefix = "arXiv",
    primaryClass = "hep-th",
    reportNumber = "PUPT-2372",
    doi = "10.1007/JHEP07(2011)095",
    journal = "JHEP",
    volume = "07",
    pages = "095",
    year = "2011"
}

@article{Dumitrescu:2012ha,
    author = "Dumitrescu, Thomas T. and Festuccia, Guido and Seiberg, Nathan",
    title = "{Exploring Curved Superspace}",
    eprint = "1205.1115",
    archivePrefix = "arXiv",
    primaryClass = "hep-th",
    reportNumber = "PUPT-2414",
    doi = "10.1007/JHEP08(2012)141",
    journal = "JHEP",
    volume = "08",
    pages = "141",
    year = "2012"
}

@article{Gaiotto:2008ak,
    author = "Gaiotto, Davide and Witten, Edward",
    title = "{S-Duality of Boundary Conditions In N=4 Super Yang-Mills Theory}",
    eprint = "0807.3720",
    archivePrefix = "arXiv",
    primaryClass = "hep-th",
    doi = "10.4310/ATMP.2009.v13.n3.a5",
    journal = "Adv. Theor. Math. Phys.",
    volume = "13",
    number = "3",
    pages = "721--896",
    year = "2009"
}

@article{Cordova:2016xhm,
    author = "Cordova, Clay and Dumitrescu, Thomas T. and Intriligator, Kenneth",
    title = "{Deformations of Superconformal Theories}",
    eprint = "1602.01217",
    archivePrefix = "arXiv",
    primaryClass = "hep-th",
    doi = "10.1007/JHEP11(2016)135",
    journal = "JHEP",
    volume = "11",
    pages = "135",
    year = "2016"
}

@article{Beem:2016cbd,
    author = "Beem, Christopher and Peelaers, Wolfger and Rastelli, Leonardo",
    title = "{Deformation quantization and superconformal symmetry in three dimensions}",
    eprint = "1601.05378",
    archivePrefix = "arXiv",
    primaryClass = "hep-th",
    doi = "10.1007/s00220-017-2845-6",
    journal = "Commun. Math. Phys.",
    volume = "354",
    number = "1",
    pages = "345--392",
    year = "2017"
}

@article{Liendo:2016ymz,
    author = "Liendo, Pedro and Meneghelli, Carlo",
    title = "{Bootstrap equations for $ \mathcal{N} $ = 4 SYM with defects}",
    eprint = "1608.05126",
    archivePrefix = "arXiv",
    primaryClass = "hep-th",
    doi = "10.1007/JHEP01(2017)122",
    journal = "JHEP",
    volume = "01",
    pages = "122",
    year = "2017"
}

@article{Gerchkovitz:2016gxx,
    author = "Gerchkovitz, Efrat and Gomis, Jaume and Ishtiaque, Nafiz and Karasik, Avner and Komargodski, Zohar and Pufu, Silviu S.",
    title = "{Correlation Functions of Coulomb Branch Operators}",
    eprint = "1602.05971",
    archivePrefix = "arXiv",
    primaryClass = "hep-th",
    reportNumber = "PUPT-2500",
    doi = "10.1007/JHEP01(2017)103",
    journal = "JHEP",
    volume = "01",
    pages = "103",
    year = "2017"
}

@article{Bason:2023bin,
    author = "Bason, Davide and Di Pietro, Lorenzo and Valandro, Roberto and van Muiden, Jesse",
    title = "{BCFT One-point Functions of Coulomb Branch Operators}",
    eprint = "2311.17888",
    archivePrefix = "arXiv",
    primaryClass = "hep-th",
    doi = "10.1007/JHEP08(2024)210",
    journal = "JHEP",
    volume = "08",
    pages = "210",
    year = "2024"
}

@article{Gava:2016oep,
    author = "Gava, Edi and Narain, K. S. and Muteeb, M. Nouman and Giraldo-Rivera, V. I.",
    title = "{$N = 2$ gauge theories on the hemisphere $HS^4$}",
    eprint = "1611.04804",
    archivePrefix = "arXiv",
    primaryClass = "hep-th",
    doi = "10.1016/j.nuclphysb.2017.04.007",
    journal = "Nucl. Phys. B",
    volume = "920",
    pages = "256--297",
    year = "2017"
}

@article{Raamsdonk:2020tin,
    author = "Van Raamsdonk, Mark and Waddell, Chris",
    title = "{Holographic and localization calculations of boundary F for $ \mathcal{N} $ = 4 SUSY Yang-Mills theory}",
    eprint = "2010.14520",
    archivePrefix = "arXiv",
    primaryClass = "hep-th",
    doi = "10.1007/JHEP02(2021)222",
    journal = "JHEP",
    volume = "02",
    pages = "222",
    year = "2021"
}

@article{Dedushenko:2018tgx,
    author = "Dedushenko, Mykola",
    title = "{Gluing II: boundary localization and gluing formulas}",
    eprint = "1807.04278",
    archivePrefix = "arXiv",
    primaryClass = "hep-th",
    reportNumber = "CALT-TH 2018-025, CALT-TH-2018-025",
    doi = "10.1007/s11005-021-01355-8",
    journal = "Lett. Math. Phys.",
    volume = "111",
    number = "1",
    pages = "18",
    year = "2021"
}

@article{He:2024djr,
    author = "He, Dongming and Uhlemann, Christoph F.",
    title = "{Solving $ \mathcal{N} $ = 4 SYM BCFT matrix models at large N}",
    eprint = "2409.13016",
    archivePrefix = "arXiv",
    primaryClass = "hep-th",
    doi = "10.1007/JHEP12(2024)164",
    journal = "JHEP",
    volume = "12",
    pages = "164",
    year = "2024"
}

@article{Herzog:2017xha,
    author = "Herzog, Christopher P. and Huang, Kuo-Wei",
    title = "{Boundary Conformal Field Theory and a Boundary Central Charge}",
    eprint = "1707.06224",
    archivePrefix = "arXiv",
    primaryClass = "hep-th",
    doi = "10.1007/JHEP10(2017)189",
    journal = "JHEP",
    volume = "10",
    pages = "189",
    year = "2017"
}

@article{Herzog:2017kkj,
    author = "Herzog, Christopher and Huang, Kuo-Wei and Jensen, Kristan",
    title = "{Displacement Operators and Constraints on Boundary Central Charges}",
    eprint = "1709.07431",
    archivePrefix = "arXiv",
    primaryClass = "hep-th",
    doi = "10.1103/PhysRevLett.120.021601",
    journal = "Phys. Rev. Lett.",
    volume = "120",
    number = "2",
    pages = "021601",
    year = "2018"
}

@article{Herzog:2018lqz,
    author = "Herzog, Christopher P. and Huang, Kuo-Wei and Shamir, Itamar and Virrueta, Julio",
    title = "{Superconformal Models for Graphene and Boundary Central Charges}",
    eprint = "1807.01700",
    archivePrefix = "arXiv",
    primaryClass = "hep-th",
    doi = "10.1007/JHEP09(2018)161",
    journal = "JHEP",
    volume = "09",
    pages = "161",
    year = "2018"
}

@article{Dedushenko:2020vgd,
    author = "Dedushenko, Mykola and Gaiotto, Davide",
    title = "{Algebras, traces, and boundary correlators in $ \mathcal{N} $ = 4 SYM}",
    eprint = "2009.11197",
    archivePrefix = "arXiv",
    primaryClass = "hep-th",
    doi = "10.1007/JHEP12(2021)050",
    journal = "JHEP",
    volume = "12",
    pages = "050",
    year = "2021"
}

@article{Okuda:2010ke,
    author = "Okuda, Takuya and Pestun, Vasily",
    title = "{On the instantons and the hypermultiplet mass of N=2* super Yang-Mills on $S^{4}$}",
    eprint = "1004.1222",
    archivePrefix = "arXiv",
    primaryClass = "hep-th",
    reportNumber = "ITEP-TH-04-10",
    doi = "10.1007/JHEP03(2012)017",
    journal = "JHEP",
    volume = "03",
    pages = "017",
    year = "2012"
}

@article{deLeeuw:2023wjq,
    author = "de Leeuw, Marius and Kristjansen, Charlotte and Linardopoulos, Georgios and Volk, Matthias",
    title = "{B-type anomaly coefficients for the D3-D5 domain wall}",
    eprint = "2307.10946",
    archivePrefix = "arXiv",
    primaryClass = "hep-th",
    doi = "10.1016/j.physletb.2023.138235",
    journal = "Phys. Lett. B",
    volume = "846",
    pages = "138235",
    year = "2023"
}

@article{Hanany:1996ie,
    author = "Hanany, Amihay and Witten, Edward",
    title = "{Type IIB superstrings, BPS monopoles, and three-dimensional gauge dynamics}",
    eprint = "hep-th/9611230",
    archivePrefix = "arXiv",
    reportNumber = "IASSNS-HEP-96-121",
    doi = "10.1016/S0550-3213(97)00157-0",
    journal = "Nucl. Phys. B",
    volume = "492",
    pages = "152--190",
    year = "1997"
}

@article{DHoker:2007zhm,
    author = "D'Hoker, Eric and Estes, John and Gutperle, Michael",
    title = "{Exact half-BPS Type IIB interface solutions. I. Local solution and supersymmetric Janus}",
    eprint = "0705.0022",
    archivePrefix = "arXiv",
    primaryClass = "hep-th",
    reportNumber = "UCLA-07-TEP-09",
    doi = "10.1088/1126-6708/2007/06/021",
    journal = "JHEP",
    volume = "06",
    pages = "021",
    year = "2007"
}

@article{DHoker:2007hhe,
    author = "D'Hoker, Eric and Estes, John and Gutperle, Michael",
    title = "{Exact half-BPS Type IIB interface solutions. II. Flux solutions and multi-Janus}",
    eprint = "0705.0024",
    archivePrefix = "arXiv",
    primaryClass = "hep-th",
    reportNumber = "UCLA-07-TEP-10",
    doi = "10.1088/1126-6708/2007/06/022",
    journal = "JHEP",
    volume = "06",
    pages = "022",
    year = "2007"
}

@article{Aharony:2011yc,
    author = "Aharony, Ofer and Berdichevsky, Leon and Berkooz, Micha and Shamir, Itamar",
    title = "{Near-horizon solutions for D3-branes ending on 5-branes}",
    eprint = "1106.1870",
    archivePrefix = "arXiv",
    primaryClass = "hep-th",
    reportNumber = "WIS-5-11-MAY-DPPA",
    doi = "10.1103/PhysRevD.84.126003",
    journal = "Phys. Rev. D",
    volume = "84",
    pages = "126003",
    year = "2011"
}

@article{Assel:2011xz,
    author = "Assel, Benjamin and Bachas, Costas and Estes, John and Gomis, Jaume",
    title = "{Holographic Duals of D=3 N=4 Superconformal Field Theories}",
    eprint = "1106.4253",
    archivePrefix = "arXiv",
    primaryClass = "hep-th",
    doi = "10.1007/JHEP08(2011)087",
    journal = "JHEP",
    volume = "08",
    pages = "087",
    year = "2011"
}

@article{Bachas:2011xa,
    author = "Bachas, Constantin and Estes, John",
    title = "{Spin-2 spectrum of defect theories}",
    eprint = "1103.2800",
    archivePrefix = "arXiv",
    primaryClass = "hep-th",
    reportNumber = "LPTENS-11-08",
    doi = "10.1007/JHEP06(2011)005",
    journal = "JHEP",
    volume = "06",
    pages = "005",
    year = "2011"
}

@article{He:2025due,
    author = "He, Dongming and Uhlemann, Christoph F.",
    title = "{One-point functions for doubly-holographic BCFTs and backreacting defects}",
    eprint = "2501.07630",
    archivePrefix = "arXiv",
    primaryClass = "hep-th",
    doi = "10.1007/jhep05(2025)227",
    journal = "JHEP",
    volume = "25",
    number = "5",
    pages = "227",
    year = "2025"
}

@article{He:2026qnv,
    author = "He, Dongming and Uhlemann, Christoph F. and Vallarino, Paolo",
    title = "{One-point functions of the Lagrangian in $\mathcal{N}=4$ SYM with boundaries, defects and interfaces}",
    eprint = "2609.09303",
    archivePrefix = "arXiv",
    primaryClass = "hep-th",
    month = "9",
    year = "2026"
}

@article{Miao:2018dvm,
    author = "Miao, Rong-Xin",
    title = "{Casimir Effect, Weyl Anomaly and Displacement Operator in Boundary Conformal Field Theory}",
    eprint = "1808.05783",
    archivePrefix = "arXiv",
    primaryClass = "hep-th",
    doi = "10.1007/JHEP07(2019)098",
    journal = "JHEP",
    volume = "07",
    pages = "098",
    year = "2019"
}

@article{Izumi:2022opi,
    author = "Izumi, Keisuke and Shiromizu, Tetsuya and Suzuki, Kenta and Takayanagi, Tadashi and Tanahashi, Norihiro",
    title = "{Brane dynamics of holographic BCFTs}",
    eprint = "2205.15500",
    archivePrefix = "arXiv",
    primaryClass = "hep-th",
    reportNumber = "YITP-22-56, IPMU22-0032",
    doi = "10.1007/JHEP10(2022)050",
    journal = "JHEP",
    volume = "10",
    pages = "050",
    year = "2022"
}

@article{Skenderis:2006uy,
    author = "Skenderis, Kostas and Taylor, Marika",
    title = "{Kaluza-Klein holography}",
    eprint = "hep-th/0603016",
    archivePrefix = "arXiv",
    reportNumber = "ITFA-2006-04",
    doi = "10.1088/1126-6708/2006/05/057",
    journal = "JHEP",
    volume = "05",
    pages = "057",
    year = "2006"
}

@article{Bianchi:2001kw,
    author = "Bianchi, Massimo and Freedman, Daniel Z. and Skenderis, Kostas",
    title = "{Holographic renormalization}",
    eprint = "hep-th/0112119",
    archivePrefix = "arXiv",
    reportNumber = "MIT-CTP-3166, PUTP-1999, DAMTP-2001-63, ROM2F-2001-30",
    doi = "10.1016/S0550-3213(02)00179-7",
    journal = "Nucl. Phys. B",
    volume = "631",
    pages = "159--194",
    year = "2002"
}

@article{deHaro:2000vlm,
    author = "de Haro, Sebastian and Solodukhin, Sergey N. and Skenderis, Kostas",
    title = "{Holographic reconstruction of space-time and renormalization in the AdS / CFT correspondence}",
    eprint = "hep-th/0002230",
    archivePrefix = "arXiv",
    reportNumber = "SPIN-2000-05, ITP-UU-00-03, PUTP-1921",
    doi = "10.1007/s002200100381",
    journal = "Commun. Math. Phys.",
    volume = "217",
    pages = "595--622",
    year = "2001"
}

@article{Fursaev:2015wpa,
    author = "Fursaev, Dmitri",
    title = "{Conformal anomalies of CFT{\textquoteright}s with boundaries}",
    eprint = "1510.01427",
    archivePrefix = "arXiv",
    primaryClass = "hep-th",
    doi = "10.1007/JHEP12(2015)112",
    journal = "JHEP",
    volume = "12",
    pages = "112",
    year = "2015"
}

@article{Chester:2014mea,
    author = "Chester, Shai M. and Lee, Jaehoon and Pufu, Silviu S. and Yacoby, Ran",
    title = "{Exact Correlators of BPS Operators from the 3d Superconformal Bootstrap}",
    eprint = "1412.0334",
    archivePrefix = "arXiv",
    primaryClass = "hep-th",
    reportNumber = "PUPT-2476, MIT-CTP-4614",
    doi = "10.1007/JHEP03(2015)130",
    journal = "JHEP",
    volume = "03",
    pages = "130",
    year = "2015"
}

@article{Dedushenko:2016jxl,
    author = "Dedushenko, Mykola and Pufu, Silviu S. and Yacoby, Ran",
    title = "{A one-dimensional theory for Higgs branch operators}",
    eprint = "1610.00740",
    archivePrefix = "arXiv",
    primaryClass = "hep-th",
    reportNumber = "CALT-TH-2016-029, PUPT-2509",
    doi = "10.1007/JHEP03(2018)138",
    journal = "JHEP",
    volume = "03",
    pages = "138",
    year = "2018"
}

@article{DiPietro:2019hqe,
    author = "Di Pietro, Lorenzo and Gaiotto, Davide and Lauria, Edoardo and Wu, Jingxiang",
    title = "{3d Abelian Gauge Theories at the Boundary}",
    eprint = "1902.09567",
    archivePrefix = "arXiv",
    primaryClass = "hep-th",
    doi = "10.1007/JHEP05(2019)091",
    journal = "JHEP",
    volume = "05",
    pages = "091",
    year = "2019"
}

@article{Erdmenger:2002ex,
    author = "Erdmenger, Johanna and Guralnik, Zachary and Kirsch, Ingo",
    title = "{Four-dimensional superconformal theories with interacting boundaries or defects}",
    eprint = "hep-th/0203020",
    archivePrefix = "arXiv",
    reportNumber = "HU-EP-02-07",
    doi = "10.1103/PhysRevD.66.025020",
    journal = "Phys. Rev. D",
    volume = "66",
    pages = "025020",
    year = "2002"
}

@article{Correa:2012at,
    author = "Correa, Diego and Henn, Johannes and Maldacena, Juan and Sever, Amit",
    title = "{An exact formula for the radiation of a moving quark in N=4 super Yang Mills}",
    eprint = "1202.4455",
    archivePrefix = "arXiv",
    primaryClass = "hep-th",
    doi = "10.1007/JHEP06(2012)048",
    journal = "JHEP",
    volume = "06",
    pages = "048",
    year = "2012"
}

@article{Giombi:2018qox,
    author = "Giombi, Simone and Komatsu, Shota",
    title = "{Exact Correlators on the Wilson Loop in $\mathcal{N}=4$ SYM: Localization, Defect CFT, and Integrability}",
    eprint = "1802.05201",
    archivePrefix = "arXiv",
    primaryClass = "hep-th",
    reportNumber = "PUTP-2549",
    doi = "10.1007/JHEP05(2018)109",
    journal = "JHEP",
    volume = "05",
    pages = "109",
    year = "2018",
    note = "[Erratum: JHEP 11, 123 (2018)]"
}

@article{Bianchi:2018zpb,
    author = "Bianchi, Lorenzo and Lemos, Madalena and Meineri, Marco",
    title = "{Line Defects and Radiation in $\mathcal{N}=2$ Conformal Theories}",
    eprint = "1805.04111",
    archivePrefix = "arXiv",
    primaryClass = "hep-th",
    reportNumber = "DESY-18-071",
    doi = "10.1103/PhysRevLett.121.141601",
    journal = "Phys. Rev. Lett.",
    volume = "121",
    number = "14",
    pages = "141601",
    year = "2018"
}

@article{Bianchi:2019sxz,
    author = "Bianchi, Lorenzo and Lemos, Madalena",
    title = "{Superconformal surfaces in four dimensions}",
    eprint = "1911.05082",
    archivePrefix = "arXiv",
    primaryClass = "hep-th",
    reportNumber = "CERN-TH-2019-190",
    doi = "10.1007/JHEP06(2020)056",
    journal = "JHEP",
    volume = "06",
    pages = "056",
    year = "2020"
}

@article{Drukker:2020atp,
    author = "Drukker, Nadav and Probst, Malte and Tr{\'e}panier, Maxime",
    title = "{Defect CFT techniques in the 6d $\mathcal{N} = (2,0)$ theory}",
    eprint = "2009.10732",
    archivePrefix = "arXiv",
    primaryClass = "hep-th",
    doi = "10.1007/JHEP03(2021)261",
    journal = "JHEP",
    volume = "03",
    pages = "261",
    year = "2021"
}

@article{Guerrini:2023rdw,
    author = "Guerrini, Luigi",
    title = "{On protected defect correlators in 3d $ \mathcal{N} ${\ensuremath{\geq}} 4 theories}",
    eprint = "2301.07035",
    archivePrefix = "arXiv",
    primaryClass = "hep-th",
    doi = "10.1007/JHEP10(2023)100",
    journal = "JHEP",
    volume = "10",
    pages = "100",
    year = "2023"
}

@article{Bachas:2025brp,
    author = "Bachas, Constantin and Bianchi, Lorenzo and Chen, Zhongwu",
    title = "{An unusual BPS equation}",
    eprint = "2501.13197",
    archivePrefix = "arXiv",
    primaryClass = "hep-th",
    doi = "10.1007/JHEP04(2025)082",
    journal = "JHEP",
    volume = "04",
    pages = "082",
    year = "2025"
}

@article{Herzog:2021spv,
    author = "Herzog, Christopher P. and Schaub, Vladimir",
    title = "{A sum rule for boundary contributions to the trace anomaly}",
    eprint = "2107.11604",
    archivePrefix = "arXiv",
    primaryClass = "hep-th",
    doi = "10.1007/JHEP01(2022)121",
    journal = "JHEP",
    volume = "01",
    pages = "121",
    year = "2022"
}
\end{document}